\documentclass[aps,prd,preprint,groupedaddress,nofootinbib]{revtex4-1}

\usepackage{amsmath,amssymb,mathtools}
\usepackage{graphicx,subcaption,adjustbox}
\usepackage{slashed}
\usepackage[pdfborder={0 0 0}]{hyperref}

\newcommand{\ma}{\mathrm}
\newcommand{\ml}{\mathcal}
\DeclarePairedDelimiter{\abs}{\lvert}{\rvert}

\newcommand{\ud}{\ma{d}}
\newcommand{\dilepton}{\ell^+ \ell^-}
\newcommand{\alphaem}{\alpha_{\text{EM}}}
\newcommand{\alphas}{\alpha_{\text{s}}}
\newcommand{\mlo}{\mathcal{M}_{\ma{LO}}}
\newcommand{\half}{\frac{1}{2}}

\begin{document}

\title{Thermal dilepton production rate at next-to-leading order in the quark-gluon plasma}
\author{Shouxing Zhao}
\affiliation{Department of Applied Physics, Nanjing University of Science and Technology, Nanjing 210094, China}
\author{Min He}
\affiliation{Department of Applied Physics, Nanjing University of Science and Technology, Nanjing 210094, China}
\date{\today}

\begin{abstract}
We present a next-to-leading-order (NLO, $\ml O(\alphas)$ in the strong coupling) perturbative calculation of the thermal dilepton production rate at finite spatial momentum in the quark-gluon plasma from the perspective of a microscopic kinetic scattering approach. Supplementing the real NLO contributions from standard tree-level diagrams, we identify a type of virtual NLO contributions to the rate arising from the interferences between the $2\to1$ leading-order (LO) diagram and its one-loop vertex/self-energy corrections. These virtual diagrams are then ``cut" into $3\to2$ scattering amplitudes and thereby the interferences are recast to the full tree level. Both real and virtual NLO contributions are thus formulated in terms of tree-level amplitudes that are evaluated with pure vacuum Feynman rules, while the medium effects are all taken care of by appropriate thermal factors, making the microscopic dilepton production mechanism physically rather transparent. The involved infrared divergences, which are regulated by introducing a fictitious gluon mass, are explicitly demonstrated to cancel out between real and virtual contributions, yielding the infrared-finite NLO rates expressed in terms of two-dimensional integrations over parton energies. Our numerical results for the electromagnetic spectral function and dilepton production rate show good agreement with previous results obtained within the imaginary-time formalism of thermal field theory. This work provides an independent verification of the NLO thermal dilepton production rate and elucidates its underlying microscopic production mechanism via elementary scattering processes. 
\end{abstract}

\maketitle

\tableofcontents

\section{Introduction}
\label{sec:intro}

Time-like virtual photons (which subsequently decay into lepton pairs: $\gamma^*\to\dilepton$) serve as important electromagnetic (EM) probes of the hot and dense QCD matter created in ultrarelativistic heavy-ion collisions (URHICs)~\cite{Rapp:1999ej,Salabura:2020tou,Geurts:2022xmk,Bailhache:2025kwa}. Owing to their electromagnetic nature, dileptons undergo negligible final-state interactions with the surrounding medium and thus carry the local information about the properties of the medium throughout its space-time evolution. In both the quark-gluon plasma (QGP) and the hot hadronic matter phases created in URHICs, the thermal dilepton production rate is governed by the in-medium EM spectral function, whose modifications with respect to the vacuum case are directly reflected in the experimentally measured dilepton invariant mass spectrum, $\ud N_{\dilepton}/\ud M$~\cite{Rapp:1999ej}. This spectrum remains unaltered by the collective expansion of the medium and thus is often considered as a thermometer of the QCD fireball~\cite{Rapp:2016jiz,Churchill:2023vpt,Gale:2025ome}. At low invariant masses ($M\lesssim 1$~GeV), the experimental measurements have revealed a dilepton yield in excess of that expected from hadron decays after freeze-out~\cite{Salabura:2020tou,Geurts:2022xmk}. Hadronic many-body calculations account for much of this excess through the broadening of the $\rho$ meson spectral function in hot hadronic matter, a medium modification that may be related to partial chiral symmetry restoration~\cite{Rapp:1999ej,Rapp:2016jiz}. At intermediate masses ($1\lesssim M\lesssim 3$~GeV), thermal emission from the earlier, hotter stages of the URHICs carries greater weight, making the spectrum more sensitive to the QGP phase.

Quantitatively interpreting this observable in the intermediate mass region thus requires a reliable evaluation of the thermal dilepton production rate in the QGP phase, which has been pursued by perturbative computations over the past decades. At leading order (LO), the contribution arises from quark-antiquark annihilation, $q\bar{q}\to\gamma^*\to\dilepton$. At next-to-leading order (NLO) in the strong coupling, $\ml O(\alphas)$, it turns out that the calculation involves infrared (IR) divergences arising from collinear or soft massless gluon kinematics. Such calculations have been conducted within the framework of thermal field theory, employing either the real-time formalism~\cite{Baier:1988xv,Altherr:1988bg,Gabellini:1989yk,Cleymans:1992gb,Cleymans:1993jm} or the imaginary-time formalism~\cite{Wong:2000hq,Majumder:2001iy,Laine:2013fya,Jackson:2019mop}. A central issue in these calculations was to demonstrate the cancellation of the IR divergences involved. Much of the early work was devoted to the special case in which the virtual photon is at rest with respect to the thermal medium~\cite{Baier:1988xv,Altherr:1988bg,Gabellini:1989yk,Wong:2000hq,Majumder:2001iy}. The NLO calculations for virtual photons carrying finite spatial momentum relative to the medium were pursued by Cleymans and Dadic~\cite{Cleymans:1992gb,Cleymans:1993jm} in real-time thermal field theory, and more recently by Laine~\cite{Laine:2013fya} and Jackson~\cite{Jackson:2019mop} in the imaginary-time formalism. These investigations have stressed that NLO corrections can substantially enhance the thermal dilepton production rate relative to the LO computation in the lower invariant-mass region ($M\lesssim\pi T$).

In this work, we revisit the thermal dilepton production rate at finite spatial momentum in the QGP, and present an independent and systematic NLO calculation from the perspective of a microscopic kinetic scattering approach, as an alternative to the existing thermal field-theoretical method. In contrast to the LO process, the NLO contributions involve an additional real or virtual gluon. The former gives rise to three classes of tree-level processes: $3\to1$ gluon absorption ($q\bar{q}g\to\gamma^*$), quark-antiquark annihilation accompanied by gluon emission ($q\bar{q}\to g\gamma^*$), and Compton scattering off quarks and antiquarks ($q(\bar{q})g\to q(\bar{q})\gamma^*$), collectively referred to as the real NLO processes. The latter, referred to as the virtual NLO processes, originates from the interference of the LO amplitude with the one-loop vertex or quark/antiquark self-energy correction amplitudes. To evaluate these interference contributions to NLO rates, we open the one-loop vertex or self-energy diagrams through ``cutting'' the internal propagators and putting the corresponding particles on shell, such that the resulting diagrams become $3\to2$ tree-level scatterings, by using the ``cutting'' method discussed in~\cite{Wong:2000hq,Majumder:2001iy,Brahma:2025wos,Caron-Huot:2010fvq}. The amplitudes for these tree-level processes of both real and virtual NLO contributions are then directly computed using vacuum Feynman rules, and the corresponding thermal rates are obtained through a phase space integral weighted by appropriate thermal factors. A particular advantage of our kinetic scattering approach is that the scattering amplitudes of individual processes are all of vacuum nature, while medium effects are all taken care of by appropriate thermal statistical factors, thereby making the pertinent production mechanism entirely transparent.

Carrying out the phase space integration over the amplitude squared or the interference terms, the production rates associated with the individual processes are reduced to two-dimensional integrals over parton energies. The thermal IR divergences arising in individual contributions are regulated by introducing a fictitious small gluon mass and are typically classified into a Bosonic type and a Fermionic type. By combining all real and virtual NLO contributions, we explicitly demonstrate the cancellation of IR singularities for both static and moving dileptons. The resulting IR-finite NLO production rates are numerically evaluated and show a good agreement quantitatively with existing imaginary-time thermal field-theoretical results~\cite{Laine:2013fya}. In particular in the large invariant mass limit ($M\gg\pi T$), we disentangle the vacuum part from the thermal part in the pertinent NLO spectral functions and demonstrate explicitly that their numerical values are fully consistent with the analytical asymptotic expression determined using Operator Product Expansion techniques~\cite{Caron-Huot:2009ypo}. Our work thus provides not only an independent verification of previous thermal field-theoretical calculations but also a transparent physical interpretation of the interplay between real and virtual processes in determining the thermal dilepton production rate.

The remainder of this article is organized as follows. 
In Sec.~\ref{sec:real_processes}, we discuss the thermal production rates associated with the real NLO processes within the framework of kinetic theory. In Sec.~\ref{sec:virtual_corrections}, we evaluate the virtual NLO contributions to the production rate by cutting the one-loop diagrams into $3\to2$ tree-level diagrams and integrating the resulting interference terms over phase space with appropriate thermal weights. In Sec.~\ref{sect:cancellation_moving}, we explicitly demonstrate the cancellation of IR divergences upon combining all real and virtual contributions. The static limit of the production rate, corresponding to vanishing spatial momentum of the virtual photon, is discussed in Sec.~\ref{sec:static_limit}. We present the full numerical results for the NLO EM spectral functions and the corresponding thermal dilepton production rates in Sec.~\ref{sec:numerics}. We give a summary and outlook in Sec.~\ref{sec:summary}.

Throughout this work, quarks are treated as massless, and a fictitious small gluon mass $m$ is introduced as an IR regulator. All production rates and spectral functions are evaluated in the thermal medium rest frame. The four-momentum of the virtual photon is denoted by $Q=(E_q,\vec{q})$, with invariant mass squared $M^2=Q^2=E_q^2-\vec q^2$, while the four-momenta of the participating partons are denoted by $P_i=(E_i,\vec{p}_i)$. We further define $p_i=\abs{\vec{p}_i}$, $q=\abs{\vec{q}}$, and $q_{\pm}=(E_q\pm q)/2$. The Bose and Fermi distribution functions are denoted by $n_B$ and $n_F$, respectively.

\section{NLO real processes}
\label{sec:real_processes}

In kinetic theory, the production rate of virtual photons ($\gamma^*$) through the tree-level processes such as $i\to j+\gamma^*$ is evaluated via
\begin{align} \label{eq:kinetic-theory-real}
	R_{\ma{real}} (Q) = (2\pi)^3 2E_q \frac{\ud \Gamma}{\ud ^3 \vec{q}} (Q) = \int \ud \Phi \, F \, \sum |\ml{M}|^2.
\end{align}
We compute the amplitude $\ml M$ with vacuum Feynman rules and sum over the spins and colors of all participating partons and the polarizations of the virtual photon. The partonic phase-space integration measure reads
\begin{align}
	\ud \Phi = \prod_{i} \frac{\ud^3 \vec{p}_i}{(2\pi)^3 2E_i}  \prod_{j} \frac{\ud^3 \vec{p}_j}{(2\pi)^3 2E_j}  (2\pi)^4 \delta^4 \left(\sum_i{P_i} - \sum_j{P_j} - Q \right),
\end{align}
and the medium dependence enters through the statistical weight
\begin{align}
	F = \prod_{i} n(E_i)  \prod_{j} \left[ 1 \pm n(E_j) \right],
\end{align}
with the Bose/Fermi distributions for initial-state gluons/quarks and the Bose enhancement/Pauli blocking for final-state gluons/quarks. 

At LO, a virtual photon is produced via quark-antiquark annihilation, $q+\bar q\to\gamma^*$, which is illustrated as
\begin{align}
	R_{\ma{LO}} \;\sim\; \abs*{\adjincludegraphics[height=2cm,width=1.3cm, valign=c]{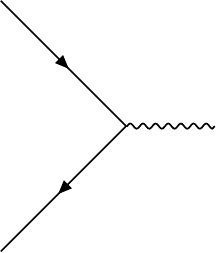}}^{\,2},
\end{align}
where time runs from left to right. At order $\alphas$, the real NLO contribution involves one additional gluon and comprises three tree-level processes,
\begin{align}\label{diagrams:real_processes}
	R_{\ma{NLO}}^{\ma{real}}  \;\sim\; &
	\abs*{\adjincludegraphics[height=2cm,width=1.7cm, valign=c]{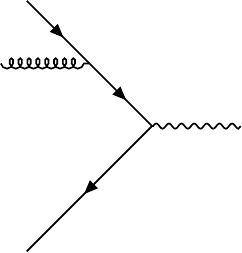} + \adjincludegraphics[height=2cm,width=1.7cm, valign=c]{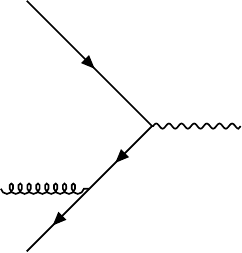}} ^2 
	\;+\; 
	\abs*{\adjincludegraphics[height=2cm,width=1.5cm, valign=c]{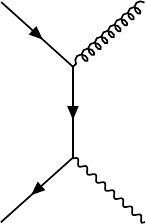} + \adjincludegraphics[height=2cm,width=1.5cm, valign=c]{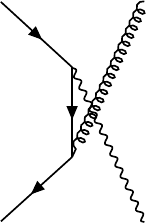}} ^2 
	\nonumber\\
	+ 2 & \abs*{\adjincludegraphics[height=2cm, width=1.7cm, valign=c]{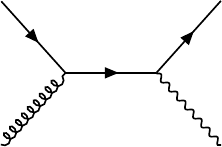} + \adjincludegraphics[height=2cm,width=1.5cm, valign=c]{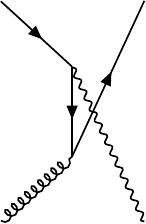}} ^2 ,
\end{align}
corresponding in order to gluon absorption ($q+\bar q+g\to\gamma^*$), $q\bar{q}$ annihilation with gluon emission ($q+\bar q\to g+\gamma^*$), and Compton scattering ($q+g\to q+\gamma^*$). The factor of two includes scattering off antiquarks at vanishing quark chemical potential. Denoting by $P_1$ and $P_2$ the fermion four-momenta and $K$ the gluon four-momentum, the total NLO rate from real processes \eqref{diagrams:real_processes} therefore can be summarized as
\begin{align}  \label{eq:kinetic-theory-real_NLO}
	R_{\ma{real}}  = \int &\frac{\ud ^3 \vec{p}_1}{(2\pi)^3 2E_1} \frac{\ud ^3 \vec{p}_2}{(2\pi)^3 2E_2} \frac{\ud ^3 \vec{k} }{(2\pi)^3 2E_k} \nonumber\\
	\Bigl\{ &\sum{|\ml{M}_{\ma{Abso}}|^2} (2\pi)^4 \delta^4(P_1+P_2+K-Q) n_F(E_1) n_F(E_2) n_B(E_k) \nonumber\\
	+ &\sum{|\ml{M}_{\ma{Anni}}|^2} (2\pi)^4 \delta^4(P_1+P_2-K-Q) n_F(E_1) n_F(E_2) [1+n_B(E_k)] \nonumber\\
	+&2\sum{|\ml{M}_{\ma{Comp}}|^2} (2\pi)^4 \delta^4(P_1+K -P_2-Q) n_F(E_1) n_B(E_k) [1-n_F(E_2)]  \Bigr\}.
\end{align}

Working in the medium rest frame and choosing the 3-momentum of the produced virtual photon along the third axis (i.e., $Q^\mu=(E_q,0,0,q)$), we demonstrate that the production rate for each real process is reduced to a two-dimensional integral~\cite{Cleymans:1988kf,Cleymans:1992gb,Laine:2013vpa,Jackson:2019mop} in the following.

\subsection{$3\to1$ gluon absorption}
\label{subsec:gluon_absorption}

Employing the standard vacuum Feynman rules, the scattering amplitude for $q(P_1,\sigma_1,i)+\bar q(P_2,\sigma_2,j)+g(K,\sigma,a)\to\gamma^*(Q,\lambda)$ reads
\begin{align}
	\ml{M}_{\ma{Abso}} = (e_f g)t_{ij}^{a} \bar{v}_{\sigma_2}(P_2) \left[\gamma^{\mu} \frac{\slashed{P}_1+\slashed{K}}{(P_1+K)^2} \gamma^{\rho} -\gamma^{\rho} \frac{\slashed{P}_2+\slashed{K}}{(P_2+K)^2} \gamma^{\mu} \right] u_{\sigma_1}(P_1) \epsilon_{\rho}(K,\sigma) \epsilon_{\mu}^*(Q,\lambda) ,
\end{align}
where $i,j,a$ are color indices, $\sigma_1,\sigma_2$ label the fermion spins, and $\sigma,\lambda$ label the gluon and photon polarizations, respectively. Here, $e_f$ is the electric charge of quark flavor $f$ and $g$ the strong coupling constant. The amplitude squared is illustrated as
\begin{align}
	|\ml{M}_{\ma{Abso}}|^2  = &
	\abs*{\adjincludegraphics[height=2cm,width=1.7cm, valign=c]{diagrams/Abso_1.pdf} + \adjincludegraphics[height=2cm,width=1.7cm, valign=c]{diagrams/Abso_2.pdf}} ^2 \nonumber\\
	=& \underbrace { \abs*{\adjincludegraphics[height=2cm,width=1.7cm, valign=c]{diagrams/Abso_1.pdf} } ^2 + \abs*{\adjincludegraphics[height=2cm,width=1.7cm, valign=c]{diagrams/Abso_2.pdf}} ^2 }_{\rm square}+\underbrace{  2\,\left[ \left( \adjincludegraphics[height=2cm,width=1.7cm, valign=c]{diagrams/Abso_1.pdf} \right)\times \left( \adjincludegraphics[height=2cm,width=1.7cm, valign=c]{diagrams/Abso_2.pdf} \right) ^{*}\right] }_{\rm cross},
\end{align} 
where the ``square'' terms are the individual diagram squares and the ``cross'' term is their interference. We use this decomposition for all three real processes. Correspondingly, the NLO rate from each real process will be separated into contributions termed ``square" and ``cross". It turns out that  the IR singularities in the cross/interference terms will cancel against those in vertex corrections, whereas the IR singularities in the square terms are to cancel against those in self-energy corrections, as will be demonstrated in Sec.~\ref{sect:cancellation_moving}. 

For gluon absorption, we write $(Q-P_i)^2=s_i$ with $i=1, 2$, and $(Q-K)^2=s_3$, satisfying the relation $s_1+s_2+s_3=M^2+m^2$ with $m$ being the gluon mass introduced as the IR regulator. By summing over quantum numbers $\sum_{i,j,a} \sum_{\sigma_1,\sigma_2} \sum_{\sigma}$ and virtual photon polarizations $\sum_{\lambda}$, the cross and square terms at the amplitude squared level read separately 
\begin{align} 
	\sum |\ml{M}_{\ma{Abso}}|^2_{\text{cross}} &\simeq 16 C M^2 \frac{s_3}{s_1 s_2}  \simeq 16 C M^2 \left[ \frac{M^2}{s_1 s_2} - \frac 1 {s_1} - \frac 1 {s_2} \right] ,  \label{eq:amplitude_sqd_Abso_cross} \\
	\sum |\ml{M}_{\ma{Abso}}|^2_{\text{square}} &= 8 C \left[ \frac{s_2}{s_1} + \frac{s_1}{s_2} -m^2M^2\left( \frac{1}{s_1^2} + \frac{1}{s_2^2} \right)  \right],\label{eq:amplitude_sqd_Abso_square}
\end{align}
where $C=(e_f g)^2N_c C_F $. The $\ml O(m^2)$ terms omitted in the cross term vanish after phase-space integration in the limit $m\to0$, whereas in the square term the double poles $1/s_i^2$ compensate the explicit $m^2$ and give a finite contribution~\cite{Schwartz:2014sze}. The two collinear limits, $s_1\to0$ and/or $s_2\to0$, are symmetric with respect to the interchange $P_1 \leftrightarrow P_2$.

To reduce the phase space integration, we use rotational symmetry about $\vec q$ to place $\vec p_1$ in the $xz$ plane. With $z_i=\cos\theta_i=\hat p_i\cdot\hat q$ and $\phi$ the azimuthal angle of $\vec p_2$, the angle $\alpha$ between $\vec{p}_1$ and $\vec{p}_2$ obeys $\cos\alpha=z_1z_2+\sqrt{1-z_1^2}\sqrt{1-z_2^2}\cos\phi$. Integrating the spatial momentum $\delta$-function over $\vec k$ in the first term of Eq.~\eqref{eq:kinetic-theory-real_NLO} leads to
\begin{align}
	R_{\ma{Abso}}  =\int & \frac{\ud p_1 \ud p_2\ud z_1 \ud z_2 \ud \phi}{(2\pi)^4 8} \frac{p_1 p_2}{E_k} \sum{|\ml{M}_{\ma{Abso}}|^2} \delta(E_1+E_2+E_k-E_q) n_F(E_1) n_F(E_2) n_B(E_k) \nonumber
\end{align}
where $E_k=\sqrt{m^2+(\vec q-\vec p_1-\vec p_2)^2}$. Integrating the energy $\delta$-function over the azimuthal angle $\phi$,
\begin{align}
	&\int_{0}^{2\pi} \ud \phi\, \delta(E_1+E_2+E_k-E_q) = \frac{2}{\abs*{\frac{\partial E_k}{\partial \phi}}}_{E_k = E_q-E_1-E_2},
\end{align}
with
\begin{align}
	\abs*{\frac{\partial E_k }{\partial \phi}} = \abs*{\frac{\partial E_k }{\partial \cos\alpha}  \frac{\partial \cos\alpha }{\partial \phi}}  = \frac{p_1 p_2}{E_k} \sqrt{-\gamma(z_1,z_2,\cos\alpha)},
\end{align}
where $\gamma(x,y,z)=x^2+y^2+z^2-2xyz-1$. The rate integral is then written as
\begin{align} \label{eq:rate_moving_original_Abso}
	R_{\ma{Abso}} = \int \frac{\ud  p_1\, \ud p_2}{ 8 (2\pi)^4}  \frac{2 \ud z_1 \ud z_2}{\sqrt{-\gamma(z_1,z_2,\cos\alpha)}} \sum \abs{\ml{M}_{\ma{Abso}}}^2  n_F(E_1) n_F(E_2) n_B(E_k) .
\end{align}
Energy-momentum conservation fixes $\cos\alpha$ as a function of $z_1$ and $z_2$, coupling the two angular integrations. However, each propagator denominator $s_i=M^2-2E_qp_i+2qp_i z_i$ depends on only one angular variable. In Appendix~\ref{appendix:moving_rate_Abso}, the equivalent forms of the angular measure in Eq.~\eqref{angular_integral} exploit this dependence and allow both integrations over $z_1$ and $z_2$ to be performed analytically~\cite{Cleymans:1988kf,Cleymans:1992gb}. The angular limits divide the kinematic phase space into eight regions $\ml D_r$, as shown in Figs.~\ref{subfig:phase_space_3-to-1_1} and~\ref{subfig:phase_space_3-to-1_2} and listed in Tables~\ref{tab:z_ranges_3to1} and~\ref{tab:p1p2k_ranges_3to1}.

In the resulting two-dimensional rate integrals we use $A=(e_f g)^2N_c C_F /(4\pi^3)$ and the thermal weight $F_{\ma{Abso}}(p_1,p_2,k)=n_F(p_1)n_F(p_2)n_B(k)$, with $k=E_q-p_1-p_2$ being the gluon energy in the limit $m\to0$. In region $\ml D_r$, the cross term in Eq.~\eqref{eq:amplitude_sqd_Abso_cross} contributes
\begin{align} \label{eq:rate_cross_Abso_moving}
	R_{\ma{Abso,cross}}^{(r)} = \frac{AM^2}{2q} \int_{\mathcal D_r}\ud p_1\,\ud p_2\, F_{\ma{Abso}}(p_1,p_2,k)
	\left[ \frac{1}{k}\ln\abs{ A_r} 
	-\frac{1}{E_q-p_1}\ln\abs{ B_r}
	-\frac{1}{E_q-p_2}\ln\abs{ C_r} \right].
\end{align}
The expressions of the logarithmic arguments $(A_r,B_r,C_r)$ are derived in each integration region $\ml D_r$ in the small-$m^2$ limit and demonstrated in Table~\ref{tab:angular_log_arguments_3to1} in Appendix~\ref{appendix:moving_rate_Abso}. Their dependence on $m^2$ parameterizes the IR singularities of the form $\ln m^2$ for the production rate. The propagator ratios $s_2/s_1$ and $s_1/s_2$ in Eq.~\eqref{eq:amplitude_sqd_Abso_square} give rise to the logarithmic and regular contributions
\begin{align}  \label{eq:rate_square_Abso_moving_sing} 
	R_{\ma{Abso,square}}^{(r),\ma{log}}
	= \frac{AM^2}{4q} \int_{\mathcal D_r}\ud p_1\,\ud p_2\,
	F_{\ma{Abso}}(p_1,p_2,k)
	\left[ \frac{k}{(E_q-p_1)^2}\ln\abs{ B_r} + \frac{k}{(E_q-p_2)^2}\ln\abs{ C_r} \right],
\end{align}
and
\begin{align}  \label{eq:rate_square_Abso_moving_regu} 
	R_{\ma{Abso,square}}^{(r),\ma{reg}} = \frac{A}{4q} \int_{\mathcal D_r}\ud p_1\,\ud p_2\, F_{\ma{Abso}}(p_1,p_2,k)
	\Bigg[ 2E_r
	+ \frac{(p_2-k)(q^2-p_1^2)}{E_q-p_1}\, F_r
	+ \frac{(p_1-k)(q^2-p_2^2)}{E_q-p_2}\,G_r \Bigg],
\end{align}
where the expressions of coefficients $(E_r,F_r,G_r)$ are listed in Table~\ref{tab:EFG_3to1_combined} in Appendix~\ref{appendix:moving_rate_Abso}. The explicit $m^2/s_i^2$ terms in Eq.~\eqref{eq:amplitude_sqd_Abso_square} supply an additional finite contribution,
\begin{align} \label{eq:rate_square_Abso_moving_regu,m2} 
	R_{\ma{Abso,square}}^{(r),\ma{reg},m^2} = -\frac{AM^2}{4q}
	\int_{\mathcal D_r}\ud p_1 \ud p_2\,
	F_{\ma{Abso}}(p_1,p_2,k)\, k
	\left[ \frac{\chi_r^{(1)}}{(E_q-p_1)^2}
	+
	\frac{\chi_r^{(2)}}{(E_q-p_2)^2} \right],
\end{align}
where $
\chi_r^{(1)} = 
\begin{cases}
	1,&r=1,2,3,4,\\
	0,&r=5,6,7,8,
\end{cases}
$
and
$\chi_r^{(2)} = 
\begin{cases}
	1,&r=1,3,5,7,\\
	0,&r=2,4,6,8.
\end{cases}
$
Adding the cross and square terms and summing over the eight regions, we obtain the full production rate from the gluon absorption process
\begin{align}
	R_{\ma{Abso}} = \sum_{r=1}^{8}  \left( R_{\ma{Abso,cross}}^{(r)} + R_{\ma{Abso,square}}^{(r),\ma{log}} +R_{\ma{Abso,square}}^{(r),\ma{reg}} +R_{\ma{Abso,square}}^{(r),\ma{reg},m^2} \right).
\end{align}

The singularity $s_1\to0$ contributes in regions $1,2,3,4$, and the singularity $s_2\to0$ in regions $1,3,5,7$. Exchanging $p_1$ and $p_2$ interchanges the two propagators and maps regions $2\leftrightarrow7$ and $4\leftrightarrow5$, while each of regions $1,3,6,8$ maps onto itself. We use this symmetry to group the production rate into two parts associated with $1/s_1$ and $1/s_2$, as will be discussed in Secs.~\ref{subsec:sum_real_vacuum} and~\ref{subsec:sum_real_thermal}.

\subsection{$q\bar{q}$ annihilation }
\label{subsec:qqbar_anni}

We move on to discuss the production process via $q(P_1) + \bar{q}(P_2) \to g(K) + \gamma^*(Q)$, which is depicted in the second process in Eq.~\eqref{diagrams:real_processes}. Its amplitude squared follows by crossing $K\to-K$ in the interference [Eq.~\eqref{eq:amplitude_sqd_Abso_cross}] and square [Eq.~\eqref{eq:amplitude_sqd_Abso_square}] terms for gluon absorption. 
Using the same angular variables defined in Sec.~\ref{subsec:gluon_absorption} and carrying out the similar procedure leading to Eq.~\eqref{eq:rate_moving_original_Abso}, we obtain
\begin{align} \label{eq:rate_moving_original_Anni}
	R_{\ma{Anni}} = \int \frac{\ud  p_1\, \ud p_2}{ 8 (2\pi)^4} \frac{2\,\ud z_1\,\ud z_2}{\sqrt{-\gamma(z_1,z_2,\cos\alpha)}} \sum \abs*{\ml M_{\ma{Anni}}}^2 \, n_F(p_1)n_F(p_2)\left[1+n_B(E_k)\right].
\end{align}
The allowed phase space comprises regions 1, 4, 5, and 8, as shown in Fig.~\ref{subfig:phase_space_qqbar} and listed in Table~\ref{tab_angular_range_qqbar_anni}. We carry out the angular integrations in Appendix~\ref{appendix:moving_rate_Anni}.

Writing $F_{\ma{Anni}}(p_1,p_2,k)=n_F(p_1)n_F(p_2)[1+n_B(k)]$, with $k=p_1+p_2-E_q$ the gluon energy in the limit $m\to0$, we obtain the cross term contribution
\begin{align} \label{eq:rate_cross_Anni_moving}
	R_{\text{Anni,cross}}^{(r)} = \frac{AM^2}{2 q} &\int_{\mathcal D_r} \ud p_1 \ud p_2 F_{\ma{Anni}}(p_1,p_2,k)   \left[\frac{1}{k}\ln \abs*{A_r}  +\frac{1}{E_q - p_1} \ln\abs{B_r} +\frac{1}{E_q - p_2} \ln\abs{C_r} \right],
\end{align}
where the logarithmic arguments $(A_r,B_r,C_r)$ are given in Table~\ref{tab:angular_log_arguments_qqbar_anni}. The propagator ratios in the single-diagram squares contribute the logarithmic and regular terms
\begin{align}
	R_{\text{Anni,square}}^{ (r), \ma{log}} &= \frac{AM^2}{4 q} \int_{\mathcal D_r} \ud p_1 \ud p_2  F_{\ma{Anni}}(p_1,p_2,k)  \left[\frac{k}{(E_q-p_1)^2}\ln \abs*{B_r} + \frac{k}{(E_q-p_2)^2} \ln\abs{C_r} \right],  \label{eq:rate_square_Anni_moving_sing} \\
	R_{\text{Anni,square}}^{ (r), \ma{reg}} &= \frac{A}{4 q} \int_{\mathcal D_r} \ud p_1 \ud p_2 F_{\ma{Anni}}(p_1,p_2,k)  \left[2 E_r + \frac{ (p_2+k) (q^2-p_1^2) }{ (E_q-p_1)} F_r + \frac{ (p_1+k) (q^2-p_2^2) }{ (E_q-p_2)} G_r  \right], \label{eq:rate_square_Anni_moving_regu}
\end{align}
where the coefficients $(E_r,F_r,G_r)$ are listed in Table~\ref{tab_EFG_qqbar_anni}. As in the gluon absorption process, the explicit $m^2/s_i^2$ terms in single-diagram squares give a finite contribution
\begin{align} \label{eq:rate_square_Anni_moving_regu,m2}
	R_{\rm Anni,square}^{(r), \text{reg}, m^2} = -\frac{AM^2}{4q} \int_{\ml D_r}\ud p_1\,\ud p_2\,
	& F_{\ma{Anni}}(p_1,p_2,k) \,k \left[ \frac{\chi_r^{(1)}}{(E_q-p_1)^2} + \frac{\chi_r^{(2)}}{(E_q-p_2)^2}
	\right],
\end{align}
with
$ \chi_r^{(1)} =
\begin{cases}
	1,& r=1,4,\\
	0,& r=5,8,
\end{cases} $ and 
$ \chi_r^{(2)} =
\begin{cases}
	1,& r=1,5,\\
	0,& r=4,8.
\end{cases} $
Summing the cross and square terms over the four regions, we obtain the full rate from the $q\bar{q}$ annihilation process,
\begin{align}
	R_{\ma{Anni}}
	=\sum_{r\in\{1,4,5,8\}}
	\left[ R_{\ma{Anni,cross}}^{(r)}
	+R_{\ma{Anni,square}}^{(r),\ma{log}}
	+R_{\ma{Anni,square}}^{(r),\ma{reg}}
	+R_{\ma{Anni,square}}^{(r),\ma{reg},m^2} \right].
\end{align}
The collinear limit $(Q-P_1)^2\to0$ is accessible in regions 1 and 4, and $(Q-P_2)^2\to0$ in regions 1 and 5. Interchanging $p_1 \leftrightarrow p_2$ exchanges the propagators and maps region 4 onto region 5.

\subsection{Compton scattering }
\label{subsec:Comp_scattering}
Next we discuss the production process via the Compton scattering $q(P_1)+g(K)\to q(P_2)+\gamma^*(Q)$, which is depicted in the last term in Eq.~\eqref{diagrams:real_processes}. The amplitude squared follows by crossing $P_2\to-P_2$ in that of gluon absorption and is shown in Eq.~\eqref{eq:amplitude_sqd_Comp}. The diagrams contain the propagators $1/s$ and $1/u$, with $s=(Q+P_2)^2$ and $u=(Q-P_1)^2$. Since $s=M^2+2Q\cdot P_2\geq M^2$, only the $u$ channel can develop a singularity $u\to0$. 

For scattering off a quark, the rate integral reads
\begin{align}
	R_{\ma{Comp}} = \int \frac{\ud  p_1\, \ud p_2}{ 8 (2\pi)^4} \frac{2\, \ud z_1\, \ud z_2}{\sqrt{-\gamma(z_1,z_2,\cos\alpha)}}\, \sum \abs{\ml{M}_{\ma{Comp}}}^2\,  n_F(E_1) n_B(E_k) [1-n_F(E_2)] .
\end{align}
The phase space now comprises regions 2, 4, 6, and 8, shown in Fig.~\ref{subfig:phase_space_Comp} and listed in Table~\ref{tab_angular_range_Comp_q}. We evaluate the angular integrals in these regions in Appendix~\ref{appendix:moving_rate_Comp}.

With $F_{\ma{Comp}}(p_1,p_2,k)=n_F(p_1)n_B(k)[1-n_F(p_2)]$ and $k=E_q-p_1+p_2$ as $m\to0$, we obtain the cross term contribution
\begin{align} \label{eq:rate_cross_Comp_moving}
	R_{\text{Comp,cross}}^{(r)} = \frac{AM^2}{2 q} &\int_{\mathcal D_r} \ud p_1  \ud p_2  F_{\ma{Comp}}(p_1,p_2,k)  \left[\frac{1}{k}\ln \abs*{A_r}  - \frac{1}{E_q-p_1} \ln\abs{B_r} - \frac{1}{E_q + p_2} \ln\abs{C_r} \right],
\end{align}
where the logarithmic arguments $(A_r,B_r,C_r)$ are given in Table~\ref{tab:angular_log_arguments_Compton}. The propagator ratios in the single-diagram squares contribute the logarithmic and regular terms
\begin{align} 
	R_{\text{Comp,square}}^{(r),\rm{log}} &= \frac{AM^2}{4 q} \int_{\mathcal D_r} \ud p_1  \ud p_2 F_{\ma{Comp}}(p_1,p_2,k) \left[\frac{k}{(E_q-p_1)^2}\ln \abs*{B_r} + \frac{k}{(E_q+p_2)^2} \ln\abs{C_r} \right], \label{eq:rate_square_Comp_moving_sing} \\
	R_{\text{Comp,square}}^{(r),\rm{reg}} &= \frac{A}{4 q} \int_{\mathcal D_r} \ud p_1  \ud p_2  F_{\ma{Comp}}(p_1,p_2,k) \left[2 E_r + \frac{ (p_2+k) (q^2-p_1^2) }{ (E_q-p_1)} F_r + \frac{ (p_1-k) (q^2-p_2^2) }{ (E_q+p_2)} G_r  \right], \label{eq:rate_square_Comp_moving_regu}
\end{align}
where the coefficients $(E_r,F_r,G_r)$ are listed in Table~\ref{tab:EFG_Compton}. Both propagators give angular logarithms, but $\ln\abs{C_r}$ arising from angular integrals of $1/s$ is independent of $m$ in every region. The $\ln m^2$ dependence in Eqs.~\eqref{eq:rate_cross_Comp_moving} and~\eqref{eq:rate_square_Comp_moving_sing} comes from the $u$ channel in regions 2 and 4. With the Hadamard finite part specified in Appendix~\ref{appendix:moving_rate_Comp}, the explicit $m^2/u^2$ term gives
\begin{align} \label{eq:rate_square_Comp_moving_regu,m2}
	R_{\ma{Comp,square}}^{(r),\rm{reg},m^2} =
	- \frac{AM^2}{4q} \int_{\mathcal D_r}\ud p_1\,\ud p_2\,
	F_{\ma{Comp}}\,k \left[ \frac{\chi_r^{(1)}}{(E_q-p_1)^2} \right],
\end{align}
where $ \chi_r^{(1)}=
\begin{cases}
	1,&r=2,4,\\
	0,&r=6,8,
\end{cases}
$. The corresponding $m^2/s^2$ term vanishes as $m\to0$. Summing over the four regions yields the full rate for Compton scattering off a quark,
\begin{align}
	R_{\ma{Comp}}
	=\sum_{r\in\{2,4,6,8\}}
	\left[
	R_{\ma{Comp,cross}}^{(r)}
	+R_{\ma{Comp,square}}^{(r),\ma{log}}
	+R_{\ma{Comp,square}}^{(r),\ma{reg}}
	+R_{\ma{Comp,square}}^{(r),\ma{reg},m^2}
	\right].
\end{align}

For scattering off an antiquark, $\bar q(P_2)+g(K)\to\bar q(P_1)+\gamma^*(Q)$, the amplitude squared is obtained from the quark result by interchanging $P_1\leftrightarrow P_2$. At vanishing quark chemical potential the thermal weight becomes $n_F(p_2)n_B(k)[1-n_F(p_1)]$, with $k=E_q-p_2+p_1$. Exchanging the integration variables $P_1$ and $P_2$ then leads to identical rates for scattering off quarks and antiquarks, accounting for the factor of two in Eq.~\eqref{eq:kinetic-theory-real_NLO}. 

\subsection{Vacuum part of the real processes}
\label{subsec:sum_real_vacuum}
For the purpose of disentangling the pertinent IR divergence structures and later comparison with the rates of virtual corrections, the rates obtained in the previous real processes need to be re-organized using the following detailed balance relations~\cite{Cleymans:1988kf,Cleymans:1992gb},
\begin{align} \label{detailed_balance}
	&F_{\rm Abso}=n_F(p_1) n_F(p_2) n_B(k) = n_F(p_1)n_F(E_q-p_1)  [n_B(k) +1 -n_F(p_2)], \nonumber\\
	&F_{\rm Anni} = n_F(p_1) n_F(p_2) [1+n_B(k)] = n_F(p_1) n_F(E_q-p_1)  [n_B(k) + n_F(p_2)], \nonumber\\
	&F_{\rm Comp} = n_F(p_1) n_B(k) [1 - n_F(p_2)] = n_F(p_1) n_F(E_q-p_1)  [n_B(k) + n_F(p_2)].
\end{align}
From these relations, one notes that only the $3\to1$ gluon absorption among the real processes possesses the constant ``1'' in the square bracket of the first line in Eq.~\eqref{detailed_balance}, which thus involves a product of only two thermal distributions ($n_F(p_1)n_F(E_q-p_1)$) and will be called the ``vacuum'' part in the following. The remaining terms in the $3\to1$ gluon absorption, plus the full $q\bar{q}$ annihilation and Compton scattering processes, all involve the product of three thermal distributions ($n_F(p_1)n_F(E_q-p_1)n_B(k)$ and $n_F(p_1)n_F(E_q-p_1)n_F(p_2)$) and will be called the ``thermal'' part.
The vacuum term, however, is not really temperature independent but its IR singularities are manifested in the vacuum fashion as to be discussed in the following. 

In order to separate the ``vacuum" term of the gluon absorption process, we organize the expression of the corresponding rate in a more symmetric way. The amplitude squared~\eqref{eq:amplitude_sqd_Abso_cross}+\eqref{eq:amplitude_sqd_Abso_square} can be decomposed according to its two propagators, 
\begin{align} \label{eq:amplitude_sqd_Abso}
	\sum |\ml{M}_{\ma{Abso}}|^2 &\simeq 8 C \left[ \frac{s_1}{s_2} + \frac{s_2}{s_1} +2 \frac{M^2 \, s_3}{s_1 s_2} - m^2M^2 \left( \frac{1}{s_1^2} + \frac{1}{s_2^2} \right) \right] \nonumber\\
	&= 8C \left[ \frac{s_2}{s_1} + 2 \frac{M^2 \, s_3}{s_1 (s_1+s_2)} - m^2M^2 \frac{1}{s_1^2}  \right]  + (s_1\leftrightarrow s_2)\nonumber\\ 
	&= 8C( H_1 + H_2 ),
\end{align}
where $H_2$ follows from $H_1$ by $s_1\leftrightarrow s_2$. The explicit poles in the two terms are associated with $s_1\to0$ and $s_2\to0$, respectively.
We note that the first line in Eq.~\eqref{detailed_balance} can be written in two equivalent forms,
\begin{align} \label{eq:thermal_dist_3-1_detailed_balance}
	n_F(p_1) n_F(p_2) n_B(k) &= n_F(p_1) n_F(E_q-p_1) \left[1 + n_B(k) - n_F(p_2)\right] \nonumber\\
	&= n_F(p_2) n_F(E_q-p_2) \left[1 + n_B(k) - n_F(p_1)\right].
\end{align}
Thus the rate can be written as the sum of $H_1$ in Eq.~\eqref{eq:amplitude_sqd_Abso} multiplied by the first form of the weight in Eq.~\eqref{eq:thermal_dist_3-1_detailed_balance} and $H_2$ multiplied by the second. Taking only the constant ``1'' in each bracket in Eq.~\eqref{eq:thermal_dist_3-1_detailed_balance} and exchanging $P_1\leftrightarrow P_2$ in the integrated $H_2$ term, one obtains the vacuum contribution of the rate of the gluon absorption process,
\begin{align} \label{eq:rate_3to1_vac}
	R_{\ma{Abso}}^{\ma{vac}} &= 8C \int \ud \Phi_3 \left[ n_F(p_1)n_F(E_q-p_1) H_1 +  (p_1\leftrightarrow p_2)  \right] \nonumber\\
	&= 16 C \int \ud \Phi_3 \left[ n_F(p_1)n_F(E_q-p_1) H_1 \right],
\end{align}
where $\ud \Phi_3= \frac{\ud^3\vec p_1}{(2\pi)^3 2p_1} \frac{\ud^3\vec p_2}{(2\pi)^3 2p_2} \frac{\ud^3\vec k}{(2\pi)^3 2E_k} (2\pi)^4\delta^{4}(P_1+P_2+K-Q)$, which, in the dilepton rest frame, simplifies to $ \ud \Phi_3 = \frac{\ud s_1 \ud s_2}{2^7 \pi^3 M^2} \frac{\ud \Omega_1^*}{4\pi}$ with $\Omega_1^*$ the solid angle of $\vec p_1^*$ in the dilepton rest frame~\cite{ParticleDataGroup:2026mpi}. Introducing $x=1-s_1/M^2$, $y=1-s_2/M^2$ and $\beta=m^2/M^2$, the integration range becomes $\int_{0}^{1-\beta}\ud x \int_{1-x-\beta}^{1-\beta/(1-x)}\ud y \ud \Omega_1^*/(4\pi) $~\cite{Schwartz:2014sze}. For a fixed value of $s_1 = M^2 - 2Q\cdotp P_1$, one has $p_1 \in \left[ x q_-, x q_+ \right]$; the angular average of the thermal weight reads
\begin{align}
	W(x)&=\frac{1}{xq} \int_{xq_-}^{xq_+} \ud p_1\, n_F(p_1) n_F(E_q-p_1) \nonumber\\
	&=\frac{1}{q} \int_{q_-}^{q_+} \ud p\,n_F(x p) n_F(E_q- x p).
\end{align}
The detailed derivations in this subsection can be found in Appendix~\ref{appendix:moving_rate_Vacuum}.
With the angular average $W(x)$, Eq.~\eqref{eq:rate_3to1_vac} becomes
\begin{align} \label{eq:rate_abso_vac}
	R_{\ma{Abso}}^{\ma{vac}} = \frac{AM^2}{2} \int_{0}^{1-\beta} \ud x W(x) \int_{1-x-\beta}^{1-\beta/(1-x)} \ud y H_1,
\end{align}
where the integration over $y$ is given in Eq.~\eqref{eq:dy_H1}. To isolate its singular contribution near $x=1$, we write
\begin{align} \label{eq:dist_vacuum_3-to-1}
	W(x) \equiv W(1) + \left[ W(x) - W(1)\right] .
\end{align}
The rate contributed by the $W(1)$ term in Eq.~\eqref{eq:dist_vacuum_3-to-1} reads
\begin{align} \label{eq:rate_abso_vac_1}
	R_{\rm Abso}^{\rm vac, 1} &= \frac{AM^2}{2 q} \int_{q_-}^{q_+}dp\, n_F(p) n_F(E_q-p) \int_{0}^{1-\beta}\ud x \int_{1-x-\beta}^{1-\beta/(1-x)}\ud y H_1\nonumber\\
	&\simeq \frac{AM^2}{4q}\int_{q_-}^{q_+}dp\,  n_F(p) n_F(E_q-p)  
	\left[ \ln^2\frac{m^2}{M^2} + 3\ln\frac{m^2}{M^2} + 5 - \frac{\pi^2}{3} \right],
\end{align}
where the second line is obtained in small-$m$ limit and exhibits the well-known vacuum IR singularity involving Sudakov double logarithm~\cite{Schwartz:2014sze}. The rate associated with the remaining term $[W(x)-W(1)]$ in Eq.~\eqref{eq:dist_vacuum_3-to-1} reads
\begin{align} \label{eq:rate_abso_vac_2}
	R_{\rm Abso}^{\rm vac, 2}=\frac{AM^2}{4q} \int_{q_-}^{q_+}dp &\int_0^1dx\, \left[  n_F(x p) n_F(E_q- x p)-  n_F(p) n_F(E_q-p)  \right] \nonumber\\
	&\times \left[ \frac4{1-x}\ln\frac1{1-x}+3-x - \frac3{1-x} \right],
\end{align}
which is IR finite and numerically integrable.

\subsection{Thermal part of the real processes}
\label{subsec:sum_real_thermal}
Now we focus on the ``thermal'' terms of the $3\to1$ gluon absorption. 
Dropping the constant ``1'' in the first line of Eq.~\eqref{eq:thermal_dist_3-1_detailed_balance}, 
the remaining thermal weight for this process is
\begin{align}\label{detailed_abso_T} 
	F_{\rm Abso}^{T} &= n_F(p_1)n_F(E_q-p_1)  [n_B(k) -n_F(p_2)]. 
\end{align}
Recall that its amplitude squared can be decomposed as $\sum\abs*{\ml M}^2 \simeq 8C(H_1 + H_2)$ (Eq.~\eqref{eq:amplitude_sqd_Abso}), which, in a way similar to the procedure leading to Eq.~\eqref{eq:rate_3to1_vac}, allows us to rewrite the thermal part of rate of the gluon absorption process into two components that are symmetric under the interchange $p_1\leftrightarrow p_2$,
\begin{align} \label{eq:rate_3to1_thermal}
	R_{\rm Abso}^{T} &= 8C \int \ud\Phi_3 \left\{ n_F(p_1)n_F(E_q-p_1)  [n_B(k) -n_F(p_2)] H_1 + (p_1\leftrightarrow p_2) \right\}, \nonumber\\ 
	&= 16 C \int \ud\Phi_3 \left\{ n_F(p_1)n_F(E_q-p_1)  [n_B(k) -n_F(p_2)] H_1\right\}.
\end{align}
For more detailed discussions, see Appendix~\ref{appendix:moving_rate_real_thermal}.
We observe that, by doubling the contribution associated with $H_1$, the IR singularities (parameterized by ln-$m^2$ terms) in kinematic regions 5 and 7 originating from $(Q-P_2)^2\to0$  in $H_2$ are automatically taken into account by those in regions 4 and 2 originating from $(Q-P_1)^2\to0$ in $H_1$.

The rate integral for the $q\bar{q}$ annihilation possesses no vacuum part but also contains the symmetry $p_1\leftrightarrow p_2$, allowing it to be reduced in a way similar to the treatment of the $3\to1$ gluon absorption process.
For Compton scattering, the interchange $p_1\leftrightarrow p_2$ simply converts the rate integral for the quark-gluon scattering into that for antiquark-gluon scattering or vice versa.

As a result of using the detailed balance relations in Eq.~\eqref{detailed_balance}, now each contribution to the thermal part of the production rate for NLO real processes is divided into two components proportional to the Bose distribution $n_B(k)$ and the Fermi distribution $n_F(p_2)$ (in addition to the common product $n_F(p_1)n_F(E_q - p_1)$).
We call the former component the Bosonic part of the rate and the latter the Fermionic part of the rate. In Sec.~\ref{sect:cancellation_moving}, these are going to be combined with one-loop virtual corrections from cutting gluon and quark propagators, respectively.

\begin{figure}[htbp]
	\centering
	\begin{subfigure}{0.45\textwidth}
		\centering
		\includegraphics[width=\textwidth]{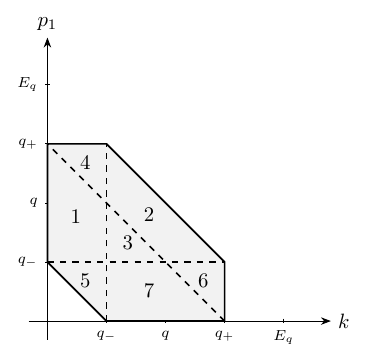}
		\caption{$3\to1$ process for $q<E_q<3q$}
		\label{subfig:3to1_1}
	\end{subfigure}
	\hfill
	\begin{subfigure}{0.45\textwidth}
		\centering
		\includegraphics[width=\textwidth]{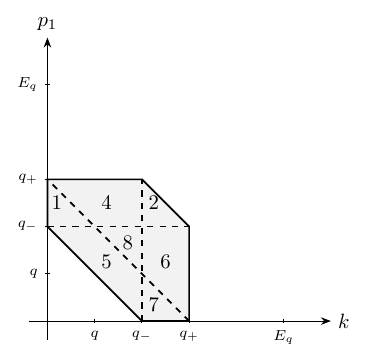}
		\caption{$3\to1$ process for $E_q>3q$}
		\label{subfig:3to1_2}
	\end{subfigure}
	
	\par\medskip
	\begin{subfigure}{0.45\textwidth}
		\centering
		\includegraphics[width=\textwidth]{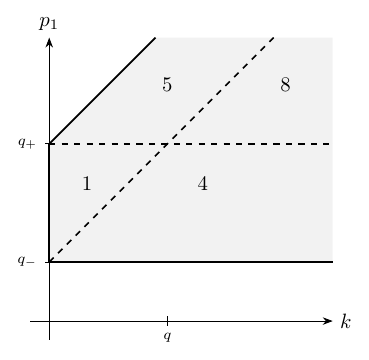}
		\caption{$q\bar{q}$ annihilation}
		\label{subfig:qqbar}
	\end{subfigure}
	\hfill
	\begin{subfigure}{0.45\textwidth}
		\centering
		\includegraphics[width=\textwidth]{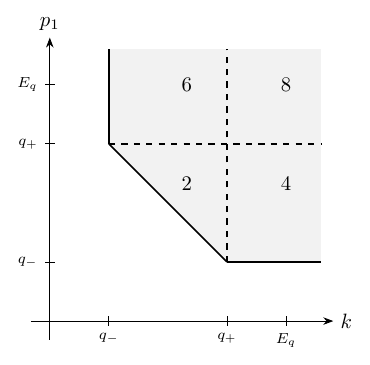}
		\caption{Compton scattering off $q$}
		\label{subfig:comp}
	\end{subfigure}
	
	\caption{Kinematic integration ranges in the $(p_1,k)$ plane for NLO real processes. The solid lines denote the boundaries of the physical processes and the dashed lines separate the regions within each process.}
	\label{fig:phase_space_real_p1k}
\end{figure}

Up to now, the rates of real processes are expressed as two-dimensional integrals over integration variables $(p_1,p_2)$.
To facilitate the comparison with virtual corrections as to be pursued in Sec.~\ref{subsec:Cancellation_thermal}, a conversion of the integration variables from $(p_1,p_2)$ to $(p_1,k)$ will be executed with a Jacobian of unit magnitude; the integration ranges in terms of $(p_1,k)$ are depicted in Fig.~\ref{fig:phase_space_real_p1k}. 

\section{NLO virtual processes}
\label{sec:virtual_corrections}
The NLO rates at $\ml{O}(\alphas)$ also have contributions from one-loop corrections containing a gluon propagator. One notes that the LO process shares the same initial and outgoing states with the virtual corrections to $2\to1$ process; therefore they interfere with each other, i.e.,
\begin{align} \label{diagrams:full_amp_2--1}
	R_{2\to1} \sim \abs*{
		\adjincludegraphics[height=2cm,width=1.3cm, valign=c]{diagrams/LO_2--1.pdf}
		+
		\adjincludegraphics[height=2cm,width=1.5cm, valign=c]{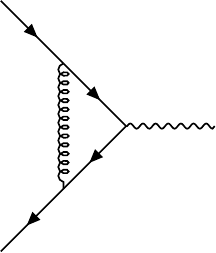}
		+
		\adjincludegraphics[height=2cm,width=1.5cm, valign=c]{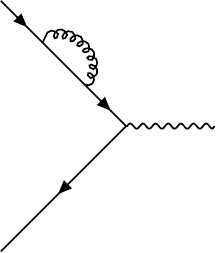}
		+
		\adjincludegraphics[height=2cm,width=1.5cm, valign=c]{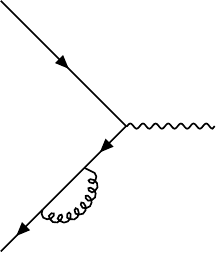} + \ml{O}(\alphas^2) }^2.
\end{align}
The virtual contributions to dilepton production at $\ml{O}(\alphas)$ arise from the interference of LO diagram with one-loop correction diagrams
\begin{align} \label{diagrams:virtual_corrections}
	R_{\ma{NLO}}^{\ma{virtual}} \;\sim\; 
	\left( \adjincludegraphics[height=2cm,width=1.5cm, valign=c]{diagrams/vertex.pdf}
	+ \adjincludegraphics[height=2cm,width=1.5cm, valign=c]{diagrams/Self-energy_q.pdf}
	+ \adjincludegraphics[height=2cm,width=1.5cm, valign=c]{diagrams/Self-energy_qbar.pdf} \right)
	\times \left( \adjincludegraphics[height=2cm,width=1.3cm, valign=c]{diagrams/LO_2--1.pdf} \right)^* + \ma{c.c.}.
\end{align}
These interference contributions are named the vertex correction and the self-energy correction, respectively. 

To compute the thermal rate of the virtual diagrams~\eqref{diagrams:virtual_corrections}, we employ the ``cutting'' method proposed by~\cite{Wong:2000hq} and further investigated in~\cite{Majumder:2001iy,Brahma:2025wos}. In this method one cuts an internal propagator in the loop and puts the corresponding particle on shell, enabling the loop diagrams to be evaluated by the resulting tree-level scattering processes. The amplitudes for these tree-level scattering processes are directly computed using vacuum Feynman rules, and the corresponding thermal rate is obtained by inserting a phase space integral of the cut particle (on-shell) with an appropriate thermal factor $[\frac{1}{2} \pm n(E)]$~\cite{Wong:2000hq}, in a manner similar to that used to evaluate the production rate from real processes discussed in Sec.~\ref{sec:real_processes}.

\subsection{Vertex corrections}
\label{subsect:vertex_correction}

{\it Cutting the gluon propagator.}
Using the ``cutting'' method discussed above, we cut the gluon propagator in the loop and put it on shell, leading to two diagrams for $q(P_1,\sigma_1,i)+\bar{q}(P_2,\sigma_2,j)+g(K,\sigma,a) \to \gamma^*(Q,\lambda) +g(K,\sigma,a)$,
related by exchanging the absorbed and emitted gluons:
\begin{align}\label{diagrams:vertex_cut_g}
	\left( \adjincludegraphics[height=2cm,width=1.5cm, valign=c]{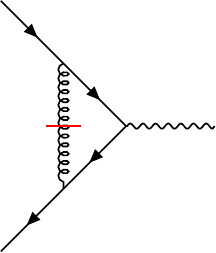} \right)\times \left( \adjincludegraphics[height=2cm,width=1.3cm, valign=c]{diagrams/LO_2--1.pdf} \right)^* + \ma{c.c.}
	\Rightarrow 2 \left( \adjincludegraphics[height=2cm,width=1.5cm, valign=c]{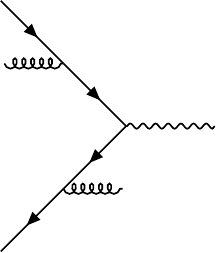} +  \adjincludegraphics[height=2cm,width=1.5cm, valign=c]{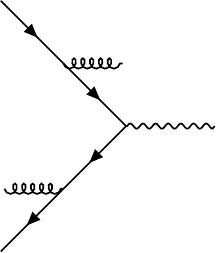} \right) \times \left( \adjincludegraphics[height=2cm,width=1.3cm, valign=c]{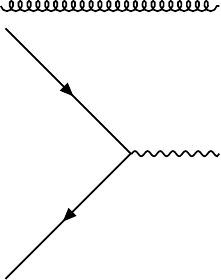} \right)^*.
\end{align}
These two resulting $3\to2$ diagrams are going to interfere with the LO diagram, with the latter accompanied by a spectator gluon, so that each diagram in the right half of Eq.~\eqref{diagrams:vertex_cut_g} is a $3\to2$ tree diagram sharing the same initial and final state.
The scattering amplitudes for these two $3\to2$ processes resulting from the loop cut are evaluated by directly using vacuum Feynman rules
\begin{align}
	\ml{M}_{\ma{Vert},g} = e_f g^2 t_{il}^{a} t_{lj}^{a} &\bar{v}_{\sigma_2}(P_2) \Big[ \gamma^{\delta} \frac{\slashed{K}-\slashed{P}_2}{(K-P_2)^2} \gamma^{\nu} \frac{\slashed{P}_1+\slashed{K}}{(P_1+K)^2} \gamma^{\rho} \nonumber\\
	+& \gamma^{\rho} \frac{\slashed{P}_2+\slashed{K}}{(P_2+K)^2} \gamma^{\nu} \frac{\slashed{K}-\slashed{P}_1}{(K-P_1)^2} \gamma^{\delta} \Big]  u_{\sigma_1}(P_1) \epsilon_{\delta}^*(K,\sigma) \epsilon_{\rho}(K,\sigma) \epsilon_{\nu}^*(Q,\lambda),
\end{align}
and the one for leading order is given by
\begin{align} \label{eq:amplitude_LO}
	\mlo = e_f \delta_{ij} \bar{v}_{\sigma_2}(P_2) \gamma^{\mu} u_{\sigma_1}(P_1) \epsilon_{\mu}^*(Q,\lambda).
\end{align}
Then the interference result between them is obtained by performing the summation over the spin, color and polarization indices of the product of these amplitudes
\begin{align} \label{eq:amplitude_vert_g}
	\sum \ml{M}_{\ma{Vert},g}\mlo^*  = 32 C\left[ \frac{P_2\cdotp(P_1+K) P_1\cdotp(P_2-K)}{(P_1+K)^2(P_2-K)^2} + (K\to -K) \right].
\end{align} 
The second part in the bracket in Eq.~\eqref{eq:amplitude_vert_g} contributes the same rate as the first part after interchanging the external momenta $P_1\leftrightarrow P_2$ in the phase-space integral. 
The production rate is evaluated via
\begin{align} \label{eq:rate_vert_g}
	R_{\ma{Vert},g} = \int & \frac{\ud^3 \vec{p}_1}{(2\pi)^3 2E_1 } \frac{\ud^3 \vec{p}_2}{(2\pi)^3 2E_2 } \frac{\ud^3 \vec{k}}{(2\pi)^3 2E_k} \sum{ \left( \ml{M}_{\ma{Vert},g}\mlo^* + \ma{c.c.} \right) }\nonumber\\
	&\times (2\pi)^4 \delta^4(P_1+P_2-Q) n_F(E_1) n_F(E_2) \left[ \frac{1}{2}+n_B(E_k) \right].
\end{align}
The thermal weight of the gluon resulting from the cut in Eq.~\eqref{eq:rate_vert_g} can be understood from the two orderings of the gluon emission and absorption in the $3\to2$ amplitudes. For a gluon mode of energy $E_k$, absorbing the gluon first (corresponding to the gluon annihilation in the medium via the $\hat a_{\vec k}$ operator) and then creating it (via the gluon creation operator $\hat a^\dagger_{\vec k}$ in the medium) gives $\langle \hat a^\dagger_{\vec k} \hat a_{\vec k}\rangle_T=n_B(E_k)$, while creating it first and then absorbing it gives $\langle \hat a_{\vec k} \hat a^\dagger_{\vec k}  \rangle_T=1+n_B(E_k)$. The  statistical weight takes the half-sum of these orderings, $\frac12 [(1+n_B(E_k))+n_B(E_k)]=\frac12+n_B(E_k)$~\cite{Majumder:2001iy,Brahma:2025wos}. Similarly, combining the two orderings for a quark absorption and emission in the $3\to2$ process yields  $\frac12[(1-n_F(E_k))-n_F(E_k)]=\frac12-n_F(E_k)$, where the minus sign comes from antisymmetry under fermion exchange. This will be used later on. In both cases, we call the contribution associated with the constant factor ``$1/2$'' in the thermal weight the ``vacuum'' part which is ultraviolet (UV) divergent. Thus we separate this part out and defer its evaluation to Sec.~\ref{subsec:virtual_vac}, using dimensional regularization scheme ($D=4-2\epsilon$). 

The integral for the thermal part is still performed in $D=4$ dimensions. Recalling that $Q^{\mu}=(E_q,0,0,q)$, and placing $\vec{p}_1$ in the $xz$ plane without loss of generality, we can simplify the rate for the vertex correction from cutting gluon [Eq.~\eqref{eq:rate_vert_g}],
\begin{align} \label{eq:rate_vert_g_T}
	R_{\ma{Vert},g}^{T} = \int_{q_-}^{q_+} \frac{\ud p_1}{8\pi q} \int_{m}^{\infty}\frac{k \ud E_k \ud \Omega_{k}}{2 (2\pi)^3} 2\sum{ \ml{M}_{\ma{Vert},g}\mlo^*}n_F(p_1) n_F(p_2) n_B(E_k),
\end{align}
where $\cos\theta_1 =\hat p_1\cdot \hat q = \frac{M^2 - 2E_q p_1}{-2q p_1}$ and $p_2 = E_q -p_1$. The angular integrals of the amplitude interference (Eq.~\eqref{eq:amplitude_vert_g}) are displayed in Appendix~\ref{appendix:moving_rate_Vert_gluon}. The thermal part of the vertex correction from cutting gluon propagators is divided into IR singular and regular parts,
\begin{align} \label{eq:rate_vert_g_moving_sing}
	R_{\ma{Vert},g}^{T,\ma{sing}}  = \frac{AM^2}{2 q}& \int_{q_-}^{q_+} \ud p_1 \int_{0}^{\infty} \ud k n_F(p_1) n_F(E_q-p_1) n_B(k) \nonumber\\
	\times &\left[ -\frac{1}{k} \ln\abs*{\frac{M^4 k^4}{m^4 p_1 (E_q-p_1) (p_1+k)(E_q-p_1-k)}} \right. \nonumber\\  &\left.-\frac{1}{k} \ln\abs*{\frac{M^4 k^4}{m^4 p_1 (E_q-p_1) (p_1-k)(E_q-p_1+k)}} \right],
\end{align}
and
\begin{align} \label{eq:rate_vert_g_moving_regu}
	R_{\ma{Vert},g}^{T,\ma{reg}}  = \frac{AM^2}{2 q}& \int_{q_-}^{q_+} \ud p_1 \int_{0}^{\infty} \ud k n_F(p_1) n_F(E_q-p_1) n_B(k) \nonumber\\
	&\times \left[ - \frac{2}{p_1 }\ln\abs*{\frac{p_1-k}{p_1+k}} +\frac{8k}{M^2}  \right].
\end{align}

{\it Cutting the quark propagator.}
The vertex corrections from cutting the quark propagator and cutting the antiquark propagator are related through $P_1\leftrightarrow P_2$ and contribute equally. Here we present the computation of cutting the quark line.
We obtain two diagrams of $q(P_1,\sigma_1,i)+\bar{q}(P_2,\sigma_2,j)+q/\bar{q}(K,\sigma_3,l) \to \gamma^*(Q,\lambda) +q/\bar{q}(K,\sigma_3,l)$ through exchanging the absorbed and emitted quarks:
\begin{align}\label{diagrams:vertex_cut_q}
	\left( \adjincludegraphics[height=2cm,width=1.5cm, valign=c]{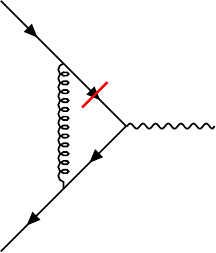} \right)\times \left( \adjincludegraphics[height=2cm,width=1.3cm, valign=c]{diagrams/LO_2--1.pdf} \right)^* + \ma{c.c.}
	\Rightarrow
	2\left( 
	\adjincludegraphics[height=2cm,width=1.1cm, valign=c]{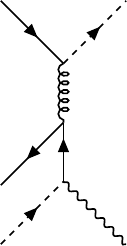} +  \adjincludegraphics[height=1.5cm,width=2.0cm, valign=c]{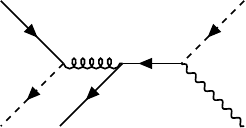} 
	\right) \times \left( \adjincludegraphics[height=2cm,width=1.3cm, valign=c]{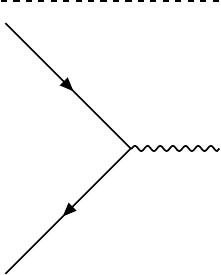} \right)^* .
\end{align}
For illustration we use dashed lines to represent the (anti)fermion spectator particles that arise from cutting the propagator in the loop. 

Multiplying the $3\to2$ amplitudes with the complex conjugate of Eq.~\eqref{eq:amplitude_LO} and summing over quantum numbers, we obtain
\begin{align} \label{eq:amplitude_vert_q}
	\sum \ml{M}_{\ma{Vert},q}\mlo^* = -32 C \left[ \frac{P_1\cdot(K-Q) P_2\cdot K}{[(P_1-K)^2-m^2] (K-Q)^2} + (K\to-K) \right].
\end{align}
The production rate is evaluated via
\begin{align} \label{eq:rate_vert_q}
	R_{\ma{Vert},q} = 2\int &\frac{\ud^3 \vec{p}_1}{(2\pi)^3 2E_1} \frac{\ud^3 \vec{p}_2}{(2\pi)^3 2E_2} \frac{\ud^3 \vec{k}}{(2\pi)^3 2 k} \sum{ \left[ \ml{M}_{\ma{Vert},q}\mlo^* +\ma{c.c.} \right]}\nonumber\\
	&\times (2\pi)^4 \delta^4(P_1+P_2-Q) n_F(E_1) n_F(E_2) \left[\frac{1}{2} - n_F( k)\right],
\end{align}
where a factor of 2 accounts for the equal contribution from cutting the antiquark propagator. 
Again, the ``1/2'' corresponds to a vacuum contribution suffering from the UV divergences, whose evaluation will be deferred to Sec.~\ref{subsec:virtual_vac}.  

Conducting the similar procedure as arriving at Eq.~\eqref{eq:rate_vert_g_T}, the thermal part of the above rate is reduced to 
\begin{align} \label{eq:rate_vert_q_T}
	R_{\ma{Vert},q}^{T} = 2\int_{q_-}^{q_+} \frac{\ud p_1}{8\pi q} \int_{0}^{\infty}\frac{k \ud k \ud \Omega_{k}}{2 (2\pi)^3} 2\sum{ \ml{M}_{\ma{Vert},q}\mlo^*}n_F(p_1) n_F(p_2) \left[-n_F(k) \right].
\end{align}
The angular integrals of the amplitude interference (Eq.~\eqref{eq:amplitude_vert_q}) can be found in Appendix~\ref{appendix:moving_rate_Vert_quark}. 
The IR singular and regular terms of the vertex correction from cutting the quark propagator are given by
\begin{align} \label{eq:rate_vert_q_moving_sing}
	R_{\ma{Vert},q}^{T,\ma{sing}} =\frac{AM^2}{q}&  \int_{q_-}^{q_+} \ud p_1\,\mathbb{P}\int_{0}^{\infty} \ud k  n_F(p_1) n_F(E_q -p_1) n_F(k)\nonumber\\
	&\times \left[ \frac{-1}{(k+p_1)}\ln \abs*{\frac{4M^2 k (k+p_1)^2}{m^2 p_1 (E_q+2k-q) (E_q+2k+q) }} \right. \nonumber\\
	&\left.+ \frac{-1}{(k-p_1)}\ln \abs*{\frac{4M^2 k (k-p_1)^2}{m^2 p_1 (E_q-2k-q) (E_q-2k+q) }} \right] ,
\end{align}
where the $k$ integral in Eq.~\eqref{eq:rate_vert_q_moving_sing} is understood in the principal-value sense, and
\begin{align} \label{eq:rate_vert_q_moving_regu}
	R_{\ma{Vert},q}^{T,\ma{reg}} = \frac{AM^2}{q}& \int_{q_-}^{q_+} \ud p_1 \int_{0}^{\infty} \ud k  n_F(p_1) n_F(E_q -p_1) n_F(k)  \nonumber\\
	&\times \left\{ \frac{4k}{M^2} + \frac{3}{2q} \ln\abs*{\frac{(E_q -2k-q)(E_q+2k+q)}{(E_q-2k+q)(E_q+2k-q)}} \right\}. 
\end{align}

\subsection{Self-energy corrections}
\label{subsec:SE_moving}

Similar to the ``cutting'' treatments for vertex correction diagrams, these self-energy loop correction diagrams are also converted into the $3\to2 $ tree-level scattering processes, which are to interfere with the LO diagram accompanied by a spectator particle. The self-energy insertions on external quark and antiquark legs are related through $P_1\leftrightarrow P_2$ and contribute equally. We present the evaluation of the former case.

{\it Cutting the gluon propagator.}
For the self-energy insertion on the quark leg, cutting the gluon propagator in loop results in the following diagrams:
\begin{align}\label{diagrams_SE_cut_g}
	\left( \adjincludegraphics[height=2cm,width=1.5cm, valign=c]{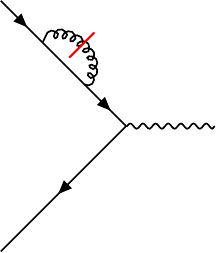} \right)\times \left( \adjincludegraphics[height=2cm,width=1.3cm, valign=c]{diagrams/LO_2--1.pdf} \right)^* + \ma{c.c.}
	\Rightarrow \left( \adjincludegraphics[height=2cm,width=1.5cm, valign=c]{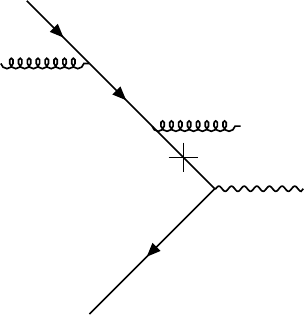} +  \adjincludegraphics[height=2cm,width=1.5cm, valign=c]{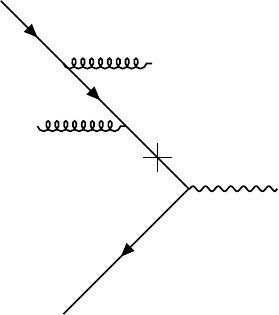} \right) \times \left( \adjincludegraphics[height=2cm,width=1.3cm, valign=c]{diagrams/LO_3--2_g.pdf} \right)^* + \ma{c.c.}.
\end{align}
Notice that the internal fermion propagator that we label with ``+" in the diagram is now on shell and should be represented by $1/(P_1^2+i0)$~\cite{Frye:2018xjj}. The amplitude interference then reads
\begin{align} \label{eq:amplitude_SE_g}
	&\sum \ml{M}_{\ma{SE},g}\ml{M}_{\ma{LO}}^* +\ma{c.c.}\nonumber\\
	=& (e_fg)^2 N_cC_F 16 \left[ \frac{1}{P_1^2 + i0} + \ma{c.c.} \right] \left[ \frac{2P_1\cdot P_2(P_1+K)\cdot P_1 -P_2\cdot(P_1+K) P_1^2}{(P_1+K)^2} + (K\to-K) \right] \nonumber\\
	=& \left[ \frac{1}{(p_1^0)^2 - E_1^2 + i0} + \ma{c.c.} \right] f_g(p_1^0,\vec{p}_1).
\end{align}
To evaluate the production rate from the self-energy correction, the phase space integral over $p_1$ is modified: Instead of $$ \int\frac{\ud^3 \vec{p}_1}{(2\pi)^32E_1}, $$ 
we now use  $$ \int\frac{\ud p_1^0 \ud^3 \vec{p}_1}{(2\pi)^4} (2\pi)\theta(p_1^0)\delta[(p_1^0)^2-E_1^2].$$
One notes
\begin{align}
	\delta[(p_1^0)^2-E_1^2] \left[  \frac{1}{(p_1^0)^2 - E_1^2 + i0}  + \ma{c.c.} \right]= -\frac{\ud}{\ud (p_1^0)^2} \delta[(p_1^0)^2-E_1^2].
\end{align}
Here, $p_1^0$ and $E_1$ are treated as independent variables until the derivative has acted~\cite{Frye:2018xjj}. The production rate is computed by
\begin{align} \label{eq:rate_SE_g}
	R_{\ma{SE},g} =& \int \frac{\ud p_1^0 \ud^3 \vec{p}_1}{(2\pi)^3} \theta(p_1^0) \left( -\frac{\ud}{\ud (p_1^0)^2} \delta[(p_1^0)^2-E_1^2] \right)  \frac{\ud^3 \vec{p}_2}{(2\pi)^3 2E_2} \frac{\ud^3 \vec{k}}{(2\pi)^3 2E_k} f_g(p_1^0,\vec{p}_1) \nonumber\\
	&\times (2\pi)^4 \delta^4(P_1+P_2-Q) n_F(p_1^0) n_F(E_2) \left[\frac{1}{2} + n_B(E_k)\right],
\end{align}
where the factor ``1/2'' in the square bracket again corresponds to a vacuum contribution that suffers from UV divergence.

{\it Cutting the quark propagator.}
The calculation of the self-energy correction from cutting the quark propagator in the loop proceeds analogously. We also end up with interferences between $3\to2$ tree-level scattering diagrams.
Cutting the quark propagator in the loop results in $q (P_1) + \bar{q} (P_2) + q/\bar{q} (K) \to q/\bar{q} (K) + \gamma^*(Q)$:
\begin{align}\label{diagrams_SE_cut_q}
	\left( \adjincludegraphics[height=2cm,width=1.5cm, valign=c]{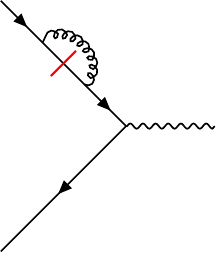} \right)\times \left( \adjincludegraphics[height=2cm,width=1.3cm, valign=c]{diagrams/LO_2--1.pdf} \right)^* + \ma{c.c.}
	\Rightarrow \left( \adjincludegraphics[height=2cm,width=1.5cm, valign=c]{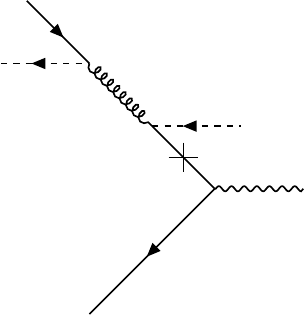} +  \adjincludegraphics[height=2cm,width=1.5cm, valign=c]{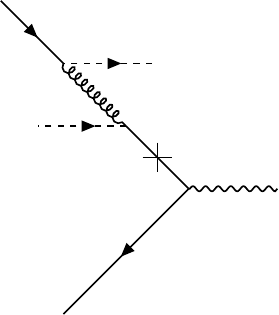} \right) \times \left( \adjincludegraphics[height=2cm,width=1.3cm, valign=c]{diagrams/LO_3--2_q.pdf} \right)^* + \ma{c.c.}.
\end{align}
The amplitude interference is
\begin{align}
	&\sum \ml{M}_{\ma{SE},q}\ml{M}_{\ma{LO}}^* +\ma{c.c.}\nonumber\\
	=& (e_fg)^2 N_cC_F (-16) \left[ \frac{1}{P_1^2 + i0} + \ma{c.c.} \right] \left[ \frac{2 P_1\cdot P_2 K\cdot P_1 - P_2\cdot K P_1^2}{(P_1+K)^2-m^2} + (K\to-K) \right]\nonumber\\
	=& \left[ \frac{1}{(p_1^0)^2 - E_1^2 + i0} + \ma{c.c.} \right] f_q(p_1^0,\vec{p}_1).
\end{align}
By replacing $\left[ \half + n_B(E_k) \right]$ with $\left[ \half - n_F(k) \right]$ in Eq.~\eqref{eq:rate_SE_g}, the production rate then reads
\begin{align} \label{eq:rate_SE_q}
	R_{\ma{SE},q} =& \int \frac{\ud p_1^0 \ud^3 \vec{p}_1}{(2\pi)^3} \theta(p_1^0) \left( -\frac{\ud}{\ud (p_1^0)^2} \delta[(p_1^0)^2-E_1^2] \right)  \frac{\ud^3 \vec{p}_2}{(2\pi)^3 2E_2} \frac{\ud^3 \vec{k}}{(2\pi)^3 2k} f_q (p_1^0,\vec{p}_1) \nonumber\\
	&\times (2\pi)^4 \delta^4(P_1+P_2-Q) n_F(p_1^0) n_F(E_2) \left[\frac{1}{2} - n_F(k)\right],
\end{align}
which also contains vacuum UV divergences associated with the factor ``1/2'' in the square bracket. We defer the evaluation of these vacuum UV divergences to Sec.~\ref{subsec:virtual_vac}.

The thermal part of the self-energy corrections is calculated in $D=4$ dimensions. Performing the procedure presented in Appendix~\ref{appendix:moving_rate_SE}, we obtain the singular parts of the self-energy corrections,
\begin{align} \label{eq:SE_g_moving_sing}
	R_{\ma{SE},g}^{T,\ma{sing}} &= A \int_{q_-}^{q_+} \ud p_1 \int_{0}^{\infty} \ud k  n_F(p_1) n_F(E_q-p_1) n_B(k)\nonumber\\
	&\times k \left[ \frac{ -2(2E_q p_1 - M^2)}{p_1^2 q} + \frac{-M^2}{ 2 p_1^2 q}\ln\abs*{\frac{4 k^2 p_1}{ m^2 (p_1+k)}} +\frac{-M^2}{ 2 p_1^2 q}\ln\abs*{\frac{4 k^2 p_1}{ m^2 (p_1-k)}} \right],
\end{align}
 from cutting gluons, and
\begin{align} \label{eq:SE_q_moving_sing}
	R_{\ma{SE},q}^{T,\ma{sing}} &= A \int_{q_-}^{q_+}  \ud p_1 \int_{0}^{\infty}  \ud k  n_F(p_1) n_F(E_q-p_1)  n_F(k)\nonumber\\
	&\times k \left[ \frac{ -2(2E_q p_1 - M^2)}{p_1^2 q} + \frac{-M^2 k}{p_1^2 k q}\ln\abs*{\frac{4 k p_1}{ m^2}}  \right],
\end{align}
from cutting quarks.
The sum of regular parts of self-energy corrections is 
\begin{align} \label{eq:SE_g+q_moving_regu}
	R_{\ma{SE},g+q}^{T,\ma{reg}} = A &\int_{q_-}^{q_+} \ud p_1 \int_{0}^{\infty} \ud k\,  k\, \left[ n_B(k) + n_F(k) \right] \nonumber\\ 
	\times & \left\{\frac{M^2}{q} \frac{\ud}{\ud p_1} \left[ \frac{1}{p_1} n_F(p_1) n_F(E_q-p_1) \right] +\frac{M^2}{p_1^2 q } n_F(p_1)  n_F(E_q-p_1)  \right\}.
\end{align}
In Eqs.~\eqref{eq:SE_g_moving_sing},~\eqref{eq:SE_q_moving_sing} and~\eqref{eq:SE_g+q_moving_regu}, we have included the equal contribution from the self-energy insertion on the antiquark leg.

\subsection{Vacuum part of virtual corrections}
\label{subsec:virtual_vac}

In this subsection, we extract the ``vacuum'' part (corresponding to the ``1/2'' factors) from the above virtual corrections [Eqs.~\eqref{eq:rate_vert_g}, \eqref{eq:rate_vert_q}, \eqref{eq:rate_SE_g} and \eqref{eq:rate_SE_q}]. Noting that the integral over $\vec k$ is completely of vacuum nature (i.e., involving no temperature dependence), we write it in $D=4-2\epsilon$ dimensions in order to manifest and regularize the pertinent UV divergences. 

{\it Vertex corrections.}
The vacuum part from vertex corrections (adding up contributions from cutting both gluons and quarks) reads
\begin{align}  \label{eq:rate_vert_vac_kinetic}
	R_{\ma{Vert}}^{\ma{vac}}  &= \int \ud \Phi_2^{(4)} n_F(E_1) n_F(E_2) \nonumber\\
	&\times\mu^{2\epsilon} \int \frac{\ud^d \vec{k}}{(2\pi)^d}  \left[ \frac{1}{2E_k} \sum \ml{M}_{\ma{Vert},g}\mlo^* + 2 \frac{1}{2k} \sum \ml{M}_{\ma{Vert},q}\mlo^* \right],
\end{align}
where $\ud \Phi_2^{(4)} = \frac{\ud^3 \vec{p}_1}{(2\pi)^3 2E_1 } \frac{\ud^3 \vec{p}_2}{(2\pi)^3 2E_2 } (2\pi)^4 \delta^4(P_1+P_2-Q)$, $d=D-1$, and $\mu$ is an arbitrary scale parameter. The first term in the square bracket in Eq.~\eqref{eq:rate_vert_vac_kinetic} can be written as a $D$-dimensional integral by introducing an on-shell $\delta$-function. On the other hand, if one redefines, in the second term of the square bracket in Eq.~\eqref{eq:rate_vert_vac_kinetic}, the gluon momentum as $K$, then the momentum of the quark line being cut is $P_1+K$. Then overall Eq.~\eqref{eq:rate_vert_vac_kinetic} is rewritten as 
\begin{align} \label{eq:rate_vert_vac}
	R_{\ma{Vert}}^{\ma{vac}}  &= \int \ud \Phi_2^{(4)} n_F(E_1) n_F(E_2) \nonumber\\
	&\times\mu^{2\epsilon} \int \frac{\ud^D K}{(2\pi)^d } \left[\delta(K^2-m^2) \sum \ml{M}_{\ma{Vert},g}\mlo^* + 2 \delta((P_1+K)^2)  \sum \ml{M}_{\ma{Vert},q}\mlo^* \right].
\end{align}
Each cut $\delta$-function in Eq.~\eqref{eq:rate_vert_vac} includes both the positive and negative energy solutions, so the explicit $(K\to-K)$ components in Eqs.~\eqref{eq:amplitude_vert_g} and~\eqref{eq:amplitude_vert_q} are omitted here. The Dirac trace of the amplitude should also be contracted in $D=4-2\epsilon$, yielding
\begin{align}
	\sum \ml{M}_{\ma{Vert},g}\mlo^* = (1-\epsilon) 8C \left[ \frac{(M^2+m^2)^2+\epsilon M^2m^2}{D_1 D_2} - \frac{M^2+m^2}{D_1} - \frac{M^2+m^2}{D_2} +1 \right],
\end{align}
and
\begin{align}
	\sum \ml{M}_{\ma{Vert},q}\mlo^* = (1-\epsilon) 8C & \left[ \frac{(M^2+m^2)^2+\epsilon M^2m^2}{D_0 D_2} - \frac{M^2+m^2}{D_0} \right. \nonumber\\
	&\left. + \frac{2 (M^2+m^2) +\epsilon M^2 +D_0 }{D_2} -1 \right],
\end{align}
where we have denoted $D_0 = K^2-m^2$, $ D_1=(P_1+K)^2 $ and $ D_2=(P_2-K)^2$.
Defining
\begin{align}
	I_g[F] &= \int\mu^{2\epsilon} \frac{\ud^D K}{(2\pi)^d} \delta\left( D_0 \right)   F(K), \nonumber\\
	I_q[F] &= \int\mu^{2\epsilon} \frac{\ud^D K}{(2\pi)^d} \delta\left( D_1 \right)   F(K), \nonumber\\
	I_{\bar q}[F] &= \int\mu^{2\epsilon} \frac{\ud^D K}{(2\pi)^d} \delta\left( D_2 \right) F(K), 
\end{align}
the integral over $K$ in Eq.~\eqref{eq:rate_vert_vac} which is already in a covariant form can be written as
\begin{align} \label{eq:virtual_vac_kernel}
	(1-\epsilon) 8 C &\Big\{  \left[ (M^2+m^2)^2+\epsilon M^2m^2 \right](I_g[\frac1{D_1 D_2}] + 2I_q[\frac1{D_0 D_2}] )\nonumber\\
	&-2(M^2+m^2) (I_g[\frac1{D_1}] + I_q[\frac1{D_0}])\nonumber\\
	&+ \left[(3/2+\epsilon)M^2 + m^2\right] 2 I_q[\frac 1{D_2}] + I_g[1] - I_q[1] \Big\},
\end{align} 
where we have used $I_g[1/D_1] = I_g[1/D_2]$ and $I_q[D_0 / D_2] =-(M^2/2 + m^2) I_q[1/D_2] + 1/2 I_q[1] $. 

Using the identity $\frac{1}{x+i0} =  \mathbb P \frac{1}{x}-i\pi\delta(x)$, with the uncut denominators taken in the principal-value sense, we obtain the following identities:
\begin{align} 
	&I_g[\frac 1 {D_1 D_2}] + 2I_q[\frac 1{D_0 D_2}] = I_g[\frac 1 {D_1 D_2}] + I_q[\frac 1 {D_0 D_2}] + I_{\bar{q}}[\frac 1 {D_0 D_1}] \nonumber\\
	=&-2 \, \ma{Im}\int \mu^{2\epsilon} \frac{\ud^D K}{(2\pi)^D}\frac{1}{(D_0+i0)(D_1+i0)(D_2+i0)} \equiv I_{012}, \label{I_triangle} \\
	&I_g[\frac 1 {D_1}] + I_q[\frac 1 {D_0}] = -2 \, \ma{Im}\int \mu^{2\epsilon} \frac{\ud^D K}{(2\pi)^D} \frac{1}{(D_0+i0)(D_1+i0)} \equiv I_{01},\label{I_bubble} \\
	&2 I_q[\frac{1}{D_2}] = -2 \, \ma{Im}\int \mu^{2\epsilon} \frac{\ud^D K}{(2\pi)^D} \frac{1}{(D_1+i0)(D_2+i0)} \equiv I_{12},\label{I_bubble_12}
\end{align}
which allow for further treatments using the standard dimensional regularization for these integrals. As derived in Appendix~\ref{appendix:virtual_vacuum}, the UV divergences (regularized by $1/\epsilon$) and IR divergences (regularized by $\ln(m^2/M^2) $) can now be manifested,
\begin{align} 
	I_{012} &= \frac{1}{16\pi^2 M^2} \left[ - \ln^2\frac{m^2}{M^2} +\frac{\pi^2}{3} \right], \label{eq:master_triangle_vac_UV}\\
	I_{01} &= -\frac{1}{8\pi^2} \left[ \frac{1}{\epsilon} + \ln\frac{\bar{\mu}^2}{M^2} - \ln\frac{m^2}{M^2} +1\right], \label{eq:master_bubble01_vac_UV}\\
	I_{12} &= -\frac{1}{8\pi^2} \left[ \frac{1}{\epsilon} + \ln\frac{\bar{\mu}^2}{M^2}+2\right], \label{eq:master_bubble12_vac_UV}\\
	I_g[1] &=-\frac{m^2}{8\pi^2} \left[
	\frac1{\epsilon} +\ln\frac{\bar\mu^2}{M^2} - \ln\frac{m^2}{M^2}+1 \right], \label{eq:master_tadpole_g_vac_UV}
\end{align}
where the $\overline{\text{MS}}$ scheme scale parameter $\bar\mu^2 = 4\pi \mu^2 e^{-\gamma_E}$ is introduced for convenience~\cite{Laine:2013lka}. For massless quarks, the scaleless tadpole $I_q[1]$ vanishes in the dimensional regularization scheme. Using Eqs.~\eqref{eq:master_bubble01_vac_UV}-\eqref{eq:master_tadpole_g_vac_UV}, the tadpole ($I_g[1],I_q[1]$) contributions and the $m^2$-dependent bubble terms ($I_{01},I_{12}$) in Eq.~\eqref{eq:virtual_vac_kernel} are combined as follows:
\begin{align}
	-2m^2 I_{01}+m^2 I_{12}+I_g[1]-I_q[1] =-\frac{m^2}{8\pi^2} \left(\ln\frac{m^2}{M^2}+1\right),
\end{align}
which vanishes in the limit $m^2\to0$.
Substituting Eqs.~\eqref{eq:master_triangle_vac_UV}-\eqref{eq:master_bubble12_vac_UV} into the remaining terms in Eq.~\eqref{eq:virtual_vac_kernel}, we obtain the final result for the vacuum part of the vertex correction
\begin{align} \label{eq:rate_vert_vac_UV_IR}
	R_{\rm Vert}^{\rm vac} = \frac{A M^2}{4 q } &\int_{q_-}^{q_+} \ud p_1 n_F(p_1)n_F(E_q-p_1) \nonumber\\
	&\times\left[\frac{1}{\epsilon} + \ln\frac{\bar{\mu}^2}{M^2} - \ln^2\frac{m^2}{M^2} -4 \ln\frac{m^2}{M^2} -5 + \frac{\pi^2}{3}\right].
\end{align}

{\it Self-energy corrections.} 
Next, the vacuum part of the self-energy correction on the quark leg reads
\begin{align}  
	R_{\ma{SE}}^{\rm vac} &= \int \frac{\ud p_1^0 \ud^3 \vec{p}_1}{(2\pi)^3} \theta(p_1^0) \left( -\delta'[(p_1^0)^2-E_1^2] \right)  \frac{\ud^3 \vec{p}_2}{(2\pi)^3 2E_2}  (2\pi)^4 \delta^4(P_1+P_2-Q) n_F(p_1^0) n_F(E_2)  \nonumber\\
	&\times \frac{(1-\epsilon)^2\mu^{2\epsilon}}{2} \left[ \int \frac{\ud^d \vec k}{(2\pi)^{d} 2 E_k} \, f_g(p_1^0,\vec{p}_1) + \int \frac{\ud^d \vec k}{(2\pi)^d 2 k} \, f_q(p_1^0,\vec{p}_1) \right],
\end{align}
where $(1-\epsilon)^2$ arises from $D$-dimensional contraction of Dirac traces in $f_g$ and $f_q$. With $K$ the gluon momentum, the sum of the two cuts of the self-energy correction is expressed as
\begin{align}  \label{eq:rate_se_vac}
	R_{\ma{SE}}^{\rm vac} &= \int \frac{\ud p_1^0 \ud^3 \vec{p}_1}{(2\pi)^3} \theta(p_1^0) \left( -\delta'[(p_1^0)^2-E_1^2] \right)  \frac{\ud^3 \vec{p}_2}{(2\pi)^3 2E_2}  (2\pi)^4 \delta^4(P_1+P_2-Q) n_F(p_1^0) n_F(E_2)  \nonumber\\
	&\times 8C(1-\epsilon)^2\mu^{2\epsilon}\int \frac{\ud^D K}{(2\pi)^d}
	\left[2P_1\cdotp P_2\, (P_1+K)\cdot P_1-P_1^2\,P_2\cdotp(P_1+K)\right]
	\nonumber\\
	&\times \left[\delta(D_0)\,\mathbb P\frac{1}{D_1}+\delta(D_1)\,\mathbb P\frac{1}{D_0}\right].
\end{align}
Using the identity $\frac{1}{x+i0} = \mathbb P \frac 1x -i\pi\delta(x)$, the integral over $K$ can be written in a covariant form
\begin{align} \label{eq:se_bubble_vacuum}
	-2(1-\epsilon)^2 \ma{Im} \,\mu^{2\epsilon} \int \frac{\ud^D K}{(2\pi)^D} \frac{ 2P_1\cdotp P_2(P_1+K)\cdotp P_1 -P_2\cdotp(P_1+K) P_1^2 }{ (K^2-m^2+i0)((P_1+K)^2+i0)}.
\end{align}
Adopting again the dimensional regularization, Eq.~\eqref{eq:se_bubble_vacuum} is reduced to (see Eq.~\eqref{eq:se_bubble_vac} in Appendix~\ref{appendix:virtual_vacuum})
\begin{align} \label{eq:se_bubble_vacuum_result}
	-\frac{P_1^2\, P_1\cdotp P_2}{16\pi^2}
	\left[  \frac1{\epsilon } + \ln\frac{\bar\mu^2}{M^2}-\ln\frac{m^2}{M^2}-\frac32 \right]+ \ml O[(P_1^2)^2],
\end{align}
with $P_1\cdotp P_2 = M^2-P_1^2$. At fixed $m^2>0$, the loop integral vanishes at $P_1^2=0$, so only its derivative contributes when integrated against $-\delta'(P_1^2)$, leading to
\begin{align}
	-\frac{M^2}{32\pi^2}
	\left[ \frac1{\epsilon }+ \ln\frac{\bar\mu^2}{M^2}-\ln\frac{m^2}{M^2} -\frac32 \right].
\end{align}
Including the equal contribution from self-energy insertion on the antiquark leg yields the full vacuum self-energy correction
\begin{align}  \label{eq:rate_SE_vac_UV_IR}
	R_{\ma{SE}}^{\rm vac} = \frac{AM^2}{4q} &\int_{q_-}^{q_+} \ud p_1 n_F(p_1) n_F(E_q-p_1) \nonumber\\
	&\times\left[ -\frac1{\epsilon } -  \ln\frac{\bar\mu^2}{M^2} + \ln\frac{m^2}{M^2} + \frac32 \right].
\end{align}

Combining the vacuum part of the self-energy correction Eq.~\eqref{eq:rate_SE_vac_UV_IR} with that of the vertex correction Eq.~\eqref{eq:rate_vert_vac_UV_IR}, the UV divergences as characterized by $1/\epsilon$ are canceled out and the total vacuum part of the virtual corrections reads
\begin{align} \label{eq:rate_Virtual_vac_IR}
	R_{\ma{SE+Vert}}^{\rm vac} = \frac{AM^2}{4q} &\int_{q_-}^{q_+} \ud p_1 n_F(p_1) n_F(E_q-p_1) \nonumber\\
	&\times\left[  -\ln^2\frac{m^2}{M^2} -3 \ln\frac{m^2}{M^2} + \frac{\pi^2}{3} - \frac72 \right],
\end{align}
which still suffers from IR divergences as characterized by the single and double logarithmic terms involving gluon mass $m$. It is pleasant to see these single and double logarithms share the same coefficients with opposite sign as the ``vacuum'' part in the $3\to1$ real process in Eq.~\eqref{eq:rate_abso_vac_1}, implying the complete cancellation of the corresponding IR divergences. We also note that the structure of the IR divergences in Eq.~\eqref{eq:rate_Virtual_vac_IR} is identical to that of the vacuum IR divergences in the QED processes at NLO as discussed in~\cite{Schwartz:2014sze}.

\section{Cancellation of IR singularities}
\label{sect:cancellation_moving}

\subsection{Vacuum part of the rate}
\label{subsec:Cancellation_vacuum}
The ``vacuum'' part of the real processes is summarized in Eqs.~\eqref{eq:rate_abso_vac_1} and \eqref{eq:rate_abso_vac_2} in Sec.~\ref{subsec:sum_real_vacuum}. Combining the vacuum IR divergent term of real processes [Eq.~\eqref{eq:rate_abso_vac_1}] with the vacuum term of virtual corrections [Eq.~\eqref{eq:rate_Virtual_vac_IR}], we recover the well-known result for the vacuum part of the NLO rate~\cite{Altherr:1988bg,Laine:2013fya}
\begin{align} \label{eq:rate_nlo_vac}
	R_{\rm NLO}^{\rm vac} = \frac{3 \alphas C_F}{4 \pi}  R_{\rm LO} 
\end{align}
where $R_{\rm LO}$ is the LO production rate, given by
\begin{align} \label{eq:rate_lo}
	R_{\rm LO} &= \frac{e_f^2 N_c M^2}{2\pi q} \int_{q_-}^{q_+} \ud p_1 n_F(p_1) n_F(E_q-p_1) \nonumber\\
	&= e_f^2 N_c \frac{M^2 T}{\pi q} n_B(E_q) \ln \frac{\cosh \left( \frac{q_+ }{2T } \right) }{ \cosh \left( \frac{q_- }{2T } \right)}.
\end{align} 
Recall that we still have an IR-finite term Eq.~\eqref{eq:rate_abso_vac_2} from the real $3\to1$ gluon absorption process that needs numerical evaluation. However as shown in Sec.~\ref{sec:numerics}, the numerical result of Eq.~\eqref{eq:rate_abso_vac_2} is included in the thermal part of the NLO rate, following the convention of~\cite{Laine:2013fya}.

\subsection{Thermal part of the rate}
\label{subsec:Cancellation_thermal}

We collect all the IR singularities (parameterized by $\ln\frac{M^2}{m^2} $) as discussed in Sec.~\ref{sec:virtual_corrections} for the thermal virtual corrections:
\begin{align}
	R_{\ma{Vert}, g}^{T, \rm IR} &= \frac{A M^2}{q}  \ln\frac{M^2}{m^2}  \int_{q_-}^{q_+} \ud p_1 n_F(p_1) n_F(E_q-p_1) \int_{0}^{\infty} \ud k n_B(k) \left( -\frac 2k \right), 	 \label{eq:vert_g_IR_T}\\
	R_{\ma{Vert}, q}^{T, \rm IR} &= \frac{A M^2}{q}  \ln\frac{M^2}{m^2}  \int_{q_-}^{q_+} \ud p_1 n_F(p_1) n_F(E_q-p_1) \mathbb{P}\int_{0}^{\infty} \ud k n_F(k) \left( \frac{-2k}{k^2 - p_1^2}  \right), \label{eq:vert_q_IR_T} \\ 
	R_{\ma{SE}, g}^{T, \rm IR} &= \frac{A M^2}{q}  \ln\frac{M^2}{m^2}  \int_{q_-}^{q_+} \ud p_1 n_F(p_1) n_F(E_q-p_1) \int_{0}^{\infty} \ud k n_B(k) \left( -\frac {k}{p_1^2} \right), \label{eq:SE_g_IR_T} \\
	R_{\ma{SE}, q}^{T, \rm IR} &= \frac{A M^2}{q}  \ln\frac{M^2}{m^2}  \int_{q_-}^{q_+} \ud p_1 n_F(p_1) n_F(E_q-p_1) \int_{0}^{\infty} \ud k n_F(k) \left( -\frac {k}{p_1^2} \right),  \label{eq:SE_q_IR_T}
\end{align}
extracted from Eqs.~\eqref{eq:rate_vert_g_moving_sing}, \eqref{eq:rate_vert_q_moving_sing}, \eqref{eq:SE_g_moving_sing} and \eqref{eq:SE_q_moving_sing}, respectively. Except for the common product of $n_F(p_1)$ and $ n_F(E_q-p_1)$ distributions, Eqs.~\eqref{eq:vert_g_IR_T} and~\eqref{eq:SE_g_IR_T} contain $n_B(k)$ and thus will be called thermal IR divergences of the Bosonic type. In contrast, both Eq.~\eqref{eq:vert_q_IR_T} and~\eqref{eq:SE_q_IR_T} involve $n_F(k)$ and thus will be called thermal IR divergences of the Fermionic type.

Next we proceed to extract similar IR divergences from real processes. As discussed in Sec.~\ref{subsec:sum_real_thermal}, one can take advantage of the symmetry with respect to the exchange of integration variables $p_1\leftrightarrow p_2$ and express the IR singularities from these real processes as integrals over regions 1-4, i.e.,  $p_1 \in ( q_-, q_+ )$. As a result, the IR singularities (also parameterized by $\ln\frac{M^2}{m^2} $) from real processes are extracted from Eqs.~\eqref{eq:rate_cross_Abso_moving}+\eqref{eq:rate_square_Abso_moving_sing}, Eqs.~\eqref{eq:rate_cross_Anni_moving}+\eqref{eq:rate_square_Anni_moving_sing} and Eqs.~\eqref{eq:rate_cross_Comp_moving}+\eqref{eq:rate_square_Comp_moving_sing} and summarized as follows
\begin{align} 
	R_{\rm Abso}^{T,\rm IR}
	=&\frac{A M^2}{2q} \ln\frac{M^2}{m^2}  \int_{q_-}^{q_+} \ud p_1\, n_F(p_1) n_F(E_q-p_1)
	\int_0^{E_q-p_1} \ud k\,P_-(p_1,k) [n_B(k)-n_F(E_q-p_1-k)], \label{eq:IR_abso}\\
	R_{\rm Anni}^{\rm IR}
	= &\frac{A M^2}{2q}  \ln\frac{M^2}{m^2}  \int_{q_-}^{q_+} \ud p_1\, n_F(p_1) n_F(E_q-p_1)
	\int_0^\infty \ud k\,P_+(p_1,k) [n_B(k)+n_F(E_q-p_1+k)], \label{eq:IR_anni}\\
	R_{\rm Comp}^{\rm IR}
	=& \frac{A M^2}{2q}  \ln\frac{M^2}{m^2}  \int_{q_-}^{q_+} \ud p_1\, n_F(p_1) n_F(E_q-p_1)
	\int_{E_q-p_1}^\infty \ud k\,P_-(p_1,k) [n_B(k)+n_F(p_1+k-E_q)], \label{eq:IR_comp}
\end{align}
where we have introduced two kernels
\begin{align}
	P_-(p_1,k)=\frac2k-\frac2{E_q-p_1}+\frac{k}{(E_q-p_1)^2},\\
	P_+(p_1,k)=\frac2k+\frac2{E_q-p_1}+\frac{k}{(E_q-p_1)^2}.
\end{align}
One notes that $\frac2k \pm \frac{2}{E_q-p_1}$ arise from the cross/interference between two amplitudes (Eqs.~\eqref{eq:rate_cross_Abso_moving}, \eqref{eq:rate_cross_Anni_moving} and \eqref{eq:rate_cross_Comp_moving}) while $\frac{k}{(E_q-p_1)^2}$ is from single-amplitude squares (Eqs.~\eqref{eq:rate_square_Abso_moving_sing}, \eqref{eq:rate_square_Anni_moving_sing} and \eqref{eq:rate_square_Comp_moving_sing}). Except for the common factor $n_F(p_1) n_F(E_q - p_1)$, the Bosonic and Fermionic type contributions involving the Bose and Fermi distributions respectively in the square brackets in Eqs.~\eqref{eq:IR_abso}-\eqref{eq:IR_comp} can be separated.

{\it Cancellation of Bosonic IR divergences.}
Collecting the Bosonic parts, we obtain the total IR divergences of the Bosonic type for real processes,
\begin{align} \label{eq:real_IR_T_Bosonic}
	R_{\rm real,Bosonic}^{T, \rm IR}
	&=\frac{A M^2}{2q}  \ln\frac{M^2}{m^2}\int_{q_-}^{q_+}  \ud p_1\,n_F(p_1) n_F(E_q-p_1)
	\int_0^\infty \ud k n_B(k) [P_-(p_1,k)+P_+(p_1,k)] \nonumber\\
	&= \frac{A M^2}{q}\ln\frac{M^2}{m^2} \int_{q_-}^{q_+} \ud p_1\,  n_F(p_1) n_F(E_q-p_1)
	\int_0^\infty \ud k n_B(k) \left[ \frac2k+\frac{k}{(E_q-p_1)^2} \right], 
\end{align}
where $E_q-p_1$ in the denominator of the second term of the square bracket can be replaced by $p_1$ making use of the symmetry with respect to the exchange $p_1\leftrightarrow E_q-p_1$. One immediately notes that the first term of Eq.~\eqref{eq:real_IR_T_Bosonic} has exactly the same expression with the opposite sign as the Bosonic IR divergence of Eq.~\eqref{eq:vert_g_IR_T} from virtual vertex corrections and thus they cancel each other completely. Similarly the second term in Eq.~\eqref{eq:real_IR_T_Bosonic} is completely canceled by the Bosonic IR divergence of Eq.~\eqref{eq:SE_g_IR_T} from virtual self-energy correction.

{\it Cancellation of Fermionic IR divergences.}
For the Fermionic type divergences in  Eqs.~\eqref{eq:IR_abso}-\eqref{eq:IR_comp}, we change the integration variables
\begin{alignat} {3}
	&p_2=E_q-p_1-k, \quad \int_{0}^{E_q-p_1} \ud k &&\to \int_{0}^{E_q-p_1} \ud p_2, \qquad &&\text{for Absorption} \nonumber\\
	&p_2=E_q-p_1+k, \quad \int_{0}^{\infty} \ud k &&\to \int_{E_q-p_1}^{\infty} \ud p_2, \qquad &&\text{for Annihilation} \nonumber\\
	&p_2=p_1+k-E_q, \quad \int_{E_q-p_1}^{\infty} \ud k &&\to \int_{0}^{\infty} \ud p_2, \qquad &&\text{for Compton}
\end{alignat} 
and we then combine kernels $P_{\pm}(p_1,k)$ in Eqs.~\eqref{eq:IR_abso}-\eqref{eq:IR_comp} in two complementary integration domains
\begin{align}
	K_{\rm real,F}=
	\begin{cases}
		-P_-^{\rm Abso}(p_1,E_q-p_1-p_2) + P_-^{\rm Comp}(p_1,E_q-p_1+p_2), & 0<p_2<E_q-p_1,\\
		P_+^{\rm Anni}(p_1,p_2-E_q+p_1) + P_-^{\rm Comp}(p_1,E_q-p_1+p_2), &p_2>E_q-p_1,
	\end{cases}
\end{align}
where we have labeled the original real processes explicitly for each term. Simple algebra gives the same expression for the combined kernel in both domains
\begin{align}
	K_{\rm real,F}
	&=\frac{4 p_2}{p_2^2-(E_q-p_1)^2}+\frac{2 p_2}{(E_q-p_1)^2},
\end{align}
where the first term comes from the interference between two amplitudes and the second term is from the single amplitude squared. Finally, the total Fermionic type IR divergence from all three real processes is given by
\begin{align}  \label{eq:real_IR_T_Fermionic}
	&R_{\rm real,Fermionic}^{T, \rm IR} \nonumber\\
	=&\frac{A M^2}{2q} \ln\frac{M^2}{m^2} \int_{q_-}^{q_+} \ud p_1\,  n_F(p_1) n_F(E_q-p_1) \mathbb{P}\int_0^\infty \ud p_2\,n_F(p_2)
	\left[ \frac{4 p_2}{p_2^2-(E_q-p_1)^2}+\frac{2 p_2}{(E_q-p_1)^2} \right]\nonumber\\
	=&\frac{A M^2}{q} \ln\frac{M^2}{m^2} \int_{q_-}^{q_+} \ud p_1\,  n_F(p_1) n_F(E_q-p_1) \mathbb{P} \int_0^\infty \ud k\,n_F(k) \left[ \frac{2 k}{k^2-p_1^2}+\frac{k}{p_1^2} \right],
\end{align}
where in the second line we have replaced the integration variable $p_2$ with $k$ and also made use of the symmetry with respect to $p_1 \leftrightarrow E_q-p_1$. Again, one immediately notes that the first term of Eq.~\eqref{eq:real_IR_T_Fermionic} has exactly the same expression with the opposite sign as the Fermionic IR divergence of Eq.~\eqref{eq:vert_q_IR_T} from virtual vertex corrections and thus they cancel each other completely. Similarly the second term in Eq.~\eqref{eq:real_IR_T_Fermionic} is completely canceled by the Fermionic IR divergence of Eq.~\eqref{eq:SE_q_IR_T} from virtual self-energy correction.

To sum up, in this section we have extracted both the vacuum part and thermal part of IR divergences from both real and virtual processes. We have shown that, for the vacuum part, the real and virtual IR divergences cancel each other, yielding a finite vacuum contribution to the NLO dilepton production rate. For the thermal part, the divergences are divided into Bosonic and Fermionic parts. Within each part, the divergences from real processes and those from virtual processes are shown to completely cancel each other. In particular, the divergences from tree diagram interferences in real processes are to be canceled by those from virtual vertex corrections, while the divergences from squares of single diagrams in real processes turn out to be canceled by those from virtual self-energy corrections. The numerical results of the remaining IR-finite terms are given in Sec.~\ref{sec:numerics}.

\section{The production rate in the $q\to 0$ limit}
\label{sec:static_limit}

\subsection{Vacuum part of the static rate}
\label{subsec:static_limit_vacuum}
As a special case, we consider the $q\to0$ limit for the production rate. In this section the various contributions to the production rate in the limit $q\to0$ are still denoted by $R$.
First, by noting
\begin{align} \label{take_q-0_limit}
	\lim\limits_{q\to0} \frac 1q \int_{q_-}^{q_+} \ud p_1 n_F(p_1) n_F(E_q-p_1)  =  n_F^2 (\frac M2 ),
\end{align}
we obtain the vacuum part of the NLO rate in the static limit from Eqs.~\eqref{eq:rate_nlo_vac} and~\eqref{eq:rate_lo},
\begin{align} \label{eq:rate_nlo_vac_q=0_1}
	R_{\ma{NLO}}^{\rm vac} &= \frac{3\alphas C_F}{4\pi} R_{\ma{LO}},
\end{align} 
with
\begin{align}
	R_{\ma{LO}}= \frac{e_f^2 N_c M^2}{2\pi} n_F^2(\frac M2).
\end{align}
Recall that we still have another finite term for the vacuum part of the gluon absorption (Eq.~\eqref{eq:rate_abso_vac_2}), which in the limit $q\to0$ reduces to
\begin{align}  \label{eq:rate_nlo_vac_q=0_2}
	R_{\ma{Abso}}^{\rm vac, 2}=\frac{AM^2}{4} \int_0^1dx\,& \left[  n_F(\frac M2 x) n_F(M- \frac M2 x)-  n_F^2(\frac M2) \right] \nonumber\\
	\times &\left( \frac4{1-x}\ln\frac1{1-x}+3-x - \frac3{1-x} \right) .
\end{align}
So, the total vacuum part (which involves the product of two thermal distributions, in contrast to the thermal part involving the product of three thermal distributions) of the dilepton production rate is the sum of Eqs.~\eqref{eq:rate_nlo_vac_q=0_1} and \eqref{eq:rate_nlo_vac_q=0_2}.
However as shown in Sec.~\ref{sec:numerics}, the numerical result of Eq.~\eqref{eq:rate_nlo_vac_q=0_2} is included in the thermal part of the NLO rate, following the convention of~\cite{Laine:2013fya}.

\subsection{Thermal part of the static rate}
\label{subsec:static_limit_thermal}

{\it Virtual corrections.} The thermal part of the dilepton production rate at $q>0$ has been expressed as two-dimensional integrals in Secs.~\ref{sec:real_processes} and~\ref{sec:virtual_corrections}. For the virtual corrections, it is trivial to take the $q\to 0$ limit by using Eq.~\eqref{take_q-0_limit}, and the various contributions to the static ($q=0$) production rate are obtained:
\begin{align}
	R_{\mathrm{Vert},g}^{T}
	&= A n_F^2(\frac M2) \int_0^\infty \ud k n_B(k) \left[ -\frac {M^2 } k \ln \abs* {\frac {16M^2k^4} {m^4(M^2-4k^2)}  } + 2M\ln\left|\frac{M+2k}{M-2k}\right|
	+4k  \right],    \label{eq:rate_vert_g_q=0} \\
	R_{\mathrm{Vert},q}^{T}
	&= A n_F^2(\frac M2) \mathbb P \int_0^\infty \ud k n_F(k) \left[ \frac{8k M^2 }{M^2-4k^2}
	\ln \abs*{\frac{2Mk}{m^2} } + 4k
	-\frac{12k M^2 }{M^2-4k^2}  \right],    \label{eq:rate_vert_q_q=0} \\
	R_{\mathrm{SE},g }^{T}
	&= A n_F^2(\frac M2) \int_0^\infty \ud k n_B(k) \left[ -2k \ln\left|
	\frac{16M^2k^4}{m^4(M^2-4k^2)} \right|  \right],  \label{eq:rate_se_g_q=0} \\
	R_{\mathrm{SE},q }^{T}
	&= A n_F^2(\frac M2) \int_0^\infty \ud k n_F(k) \left[ -4k \ln\left|
	\frac{2Mk}{m^2} \right| \right], \label{eq:rate_se_q_q=0}
\end{align}
where all the IR-divergent and regular terms are included.

\begin{figure}[htbp]
	
	\begin{subfigure}{0.45\textwidth}
		\centering
		\includegraphics[width=\textwidth]{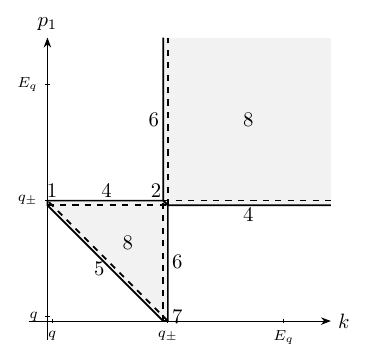}
	\end{subfigure}
	\hfill
	\begin{subfigure}{0.45\textwidth}
		\centering
		\includegraphics[width=\textwidth]{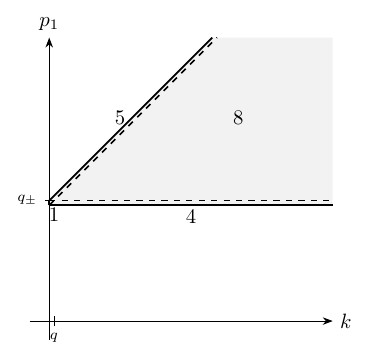}
	\end{subfigure}
	
	\caption{Integration ranges in the $(p_1,k)$ plane for real processes in the limit $q\to0$. A small value of $q$ is used for the purpose of presentation. On the left panel, lower left and upper right regions correspond to $3\to1$ gluon absorption and Compton scattering off $q$, respectively; the right panel represents $q\bar{q}$ annihilation. See Fig.~\ref{fig:phase_space_real_p1k} for comparison.}
	\label{fig:phase_space_real_q=0}
\end{figure}

{\it Real processes.} For real processes, the procedures are more complicated. In the limit $q\to 0$, the integration ranges depicted in Fig.~\ref{fig:phase_space_real_p1k} turn into simpler shapes as shown in Fig.~\ref{fig:phase_space_real_q=0}. It turns out that the rate integrals over regions 1, 2, 6, 7 are now all vanishing, while the region 3 itself vanishes, so that only regions 4, 5, 8 give rise to nonvanishing contributions to the rate.
First, the regions 4 and 5 shrink to boundaries but still contribute to the IR singularities when $p_{1,2}\to M/2$~\cite{Cleymans:1993jm}. Taking the $q\to0$ limit for the singular parts of the rates [Eqs.~\eqref{eq:rate_cross_Abso_moving}+\eqref{eq:rate_square_Abso_moving_sing} for the $3\to1$ gluon absorption process, \eqref{eq:rate_cross_Anni_moving}+\eqref{eq:rate_square_Anni_moving_sing} for the $q\bar{q}$ annihilation and \eqref{eq:rate_cross_Comp_moving}+\eqref{eq:rate_square_Comp_moving_sing} for Compton scattering] in regions 4 and 5 yields 
\begin{align}
	R_{\rm Abso}^{T,\rm sing}
	&=2A n_F^2(\frac M2) \int_0^{M/2} \ud k\,[n_B(k)-n_F(\frac M2 -k)] \left( k-M+\frac{M^2}{2k} \right)
	\left(\ln\frac{4k^2}{m^2} - \ln\frac kq -1  \right), \label{eq:rate_sing_Abso_q=0} \\
	R_{\rm Anni}^{\rm sing}
	&=2A n_F^2(\frac M2) \int_0^\infty \ud k\,[n_B(k)+n_F( \frac M2 +k)] \left( k+M+\frac{M^2}{2k} \right)
	\left(\ln\frac{4k^2}{m^2} - \ln\frac kq -1  \right),  \label{eq:rate_sing_Anni_q=0} \\
	R_{\rm Comp}^{\rm sing}
	&=2A n_F^2(\frac M2) \int_{M/2}^\infty dk\,[n_B(k)+n_F(k- \frac M2 )] \left( k-M+\frac{M^2}{2k} \right)
	\left(\ln\frac{4k^2}{m^2} - \ln\frac kq -1  \right), \label{eq:rate_sing_Comp_q=0} 
\end{align}
where the $\ln\frac kq$ terms are apparently singular in the limit $q\to0$ but we will show later on that these terms will be canceled out by including the contributions from region 8 for each real process.
We have also finite contributions from explicit $m^2$ terms of the squared amplitude [Eqs.~\eqref{eq:rate_square_Abso_moving_regu,m2}, \eqref{eq:rate_square_Anni_moving_regu,m2} and \eqref{eq:rate_square_Comp_moving_regu,m2}] in regions 4 and 5 in the limit $q\to0$,
\begin{align}
	R_{\ma{Abso}}^{T,m^2} &= -2A n_F^2(\frac M2) \int_0^{M/2} \ud k\, k\, [n_B(k) - n_F(\frac{M}{2}-k)] , \label{eq:rate_Abso_q=0_limit_region45_m2}\\
	R_{\ma{Anni}}^{m^2} &= -2A n_F^2(\frac M2) \int_0^\infty \ud k\, k\, [n_B(k) + n_F(\frac{M}{2}+k)],  \label{eq:rate_Anni_q=0_limit_region45_m2}\\
	R_{\ma{Comp}}^{m^2} &= -2A n_F^2(\frac M2) \int_{M/2}^\infty \ud k\,
	k\, [n_B(k) + n_F(k - \frac{M}{2})]. \label{eq:rate_Comp_q=0_limit_region45_m2}
\end{align}
The sum of explicit $m^2$ terms for real processes [\eqref{eq:rate_Abso_q=0_limit_region45_m2}+\eqref{eq:rate_Anni_q=0_limit_region45_m2}+\eqref{eq:rate_Comp_q=0_limit_region45_m2}] reads
\begin{align} \label{eq:rate_Real_q=0_limit_m2}
	R_{\ma{real}}^{m^2}
	=&-A n_F^2(\frac M2) \pi^2 T^2.
\end{align}

Second, for the evaluation of the rate integrals over region 8 which turns out to produce no IR divergences, we take the $3\to1$ process as an example. To compute the integral over region 8, we decompose the pertinent combination of thermal distributions $F_{\rm Abso}^T (p_1,k) = n_F(p_1) n_F(M - p_1) [ n_B(k) - n_F(p_2)] $ with $p_2=M-p_1-k$ from energy conservation (see Eq.~\eqref{detailed_abso_T}) into two parts~\cite{Cleymans:1993jm},
\begin{align} \label{eq:distribution_region8_rewritten}
	\left[ F^T_{\rm Abso}(p_1,k) - F^T_{\rm Abso}(\frac{M}{2},k) \right] +  F^T_{\rm Abso}(\frac{M}{2},k)  , 
\end{align} 
with $F^T_{\rm Abso}(\frac{M}{2},k) = n_F^2(\frac{M}{2})[n_B(k) - n_F(\frac{M}{2}-k)]$ being independent of $p_1$. Focusing on the $F^T_{\rm Abso}(\frac M2 , k)$ term first, we can carry out the integration over $p_1$ in region 8 for the pertinent rate integrals Eqs.~\eqref{eq:rate_cross_Abso_moving}+\eqref{eq:rate_square_Abso_moving_sing}+\eqref{eq:rate_square_Abso_moving_regu}, resulting in
\begin{align} \label{eq:rate_Abso_q=0_limit_region8_1d}
	2A \int_{0}^{M/2} \ud k \left[ \left(k - M + \frac{M^2}{2k} \right) \left( \ln\frac{k}{q} +1 \right)- k  \right] F^T_{\rm Abso}(\frac{M}{2},k),
\end{align}
where the term $\propto(\ln\frac{k}{q} + 1 )$ is going to cancel out the corresponding term $\propto(-\ln\frac{k}{q} - 1 )$ in Eq.~\eqref{eq:rate_sing_Abso_q=0}. A similar procedure can be performed for $q\bar{q}$ annihilation and Compton scattering and one can also show that the terms $( -\ln\frac{k}{q} -1 )$ in Eq.~\eqref{eq:rate_sing_Anni_q=0}  and~\eqref{eq:rate_sing_Comp_q=0} will be canceled out. Then for the first term $\left[ F^T_{\rm Abso}(p_1,k) - F^T_{\rm Abso}(\frac M2,k) \right]$ in Eq.~\eqref{eq:distribution_region8_rewritten}, the associated rate integrals (Eqs.~\eqref{eq:rate_cross_Abso_moving}+\eqref{eq:rate_square_Abso_moving_sing}+\eqref{eq:rate_square_Abso_moving_regu}) add up to
\begin{align} \label{eq:rate_Abso_q=0_limit_region8_2d}
	R_{\ma{Abso}}^{T,\ma{finite}}=A \int_{0}^{\frac{M}{2}} \ud k \int_{\frac{M}{2}-k}^{\frac{M}{2}} \ud p_1& \bigg\{ \left[ F^T_{\rm Abso}(p_1,k) - F^T_{\rm Abso}(\frac{M}{2},k)  \right] \frac{2(2k^2-2kM+M^2)}{ k(M-2p_1)}  \nonumber\\
	&  + \left[ -2 F^T_{\rm Abso}(p_1,k) \right] \bigg\},
\end{align}
where we have incorporated the finite term $-k\,F^T_{\rm Abso}(\frac M2,k)$ in Eq.~\eqref{eq:rate_Abso_q=0_limit_region8_1d}.

Similar treatments for the two-dimensional rate integrals over region 8 for $q\bar{q}$ annihilation and Compton scatterings also lead to finite static rates.  For $q\bar{q}$ annihilation,
\begin{align} \label{eq:rate_Anni_q=0_limit_region8_2d}
	R_{\rm Anni}^{\rm finite}=A \int_{0}^{\infty} \ud k \int_{\frac{M}{2}}^{\frac{M}{2}+k} \ud p_1 &  \bigg\{ \left[ F_{\rm Anni}(p_1,k)  - F_{\rm Anni}(\frac{M}{2},k) \right]  \frac{-2(2k^2+2kM+M^2)}{ (M-2p_1)(M-2(-k+p_1))} \nonumber\\
	&+ \left[ -2F_{\rm Anni}(p_1,k)  \right]   \bigg\},
\end{align}
where $F_{\rm Anni}(p_1,k) = n_F(p_1) n_F(p_2)[1+ n_B(k)]$ with $ p_2 = M+k - p_1$ as stipulated by energy conservation.
For Compton scattering off $q$ and $\bar{q}$,
\begin{align} \label{eq:rate_Comp_q=0_limit_region8_2d}
	R_{\rm Comp}^{\rm finite}=2A \int_{\frac{M}{2}}^{\infty} \ud k \int_{\frac{M}{2}}^{\infty} \ud p_1 &  \bigg\{ \left[ F_{\rm Comp}(p_1,k ) -  F_{\rm Comp}(\frac{M}{2},k) \right] \frac{2(2k^2-2kM+M^2)}{(M-2p_1)(M-2(k+p_1))}  \nonumber\\
	& +\left[ 2F_{\rm Comp}(p_1,k) \right]  \bigg\},
\end{align}
where $F_{\rm Comp}(p_1,k)=n_F(p_1) n_B(k)[1- n_F(p_2)] $ with $p_2 =k + p_1 - M$ also from energy conservation.

{\it Cancellation of IR divergences.}
Similar to the way that the cancellation of IR divergences proceeds as discussed in Sec.~\ref{subsec:Cancellation_thermal} for the $q>0$ production rates, the IR divergences of both Bosonic and Fermionic types for the present static rates also cancel out upon combining the singular parts for the real processes Eqs.~\eqref{eq:rate_sing_Abso_q=0}-\eqref{eq:rate_sing_Comp_q=0} with the virtual corrections Eqs.~\eqref{eq:rate_vert_g_q=0}-\eqref{eq:rate_se_q_q=0}. 
The resulting finite Bosonic and Fermionic terms are 
\begin{align}
	R_{\rm Bosonic}^{\rm finite}
	&=A n_F^2(\frac M2)\int_0^\infty dk\,n_B(k) \Bigg[ \left(\frac{M^2}{k}+2k\right) \ln\left|\frac{M^2 - 4k^2}{M^2}\right| +2M\ln\left|\frac{M+2k}{M-2k}\right| +4k \Bigg], \label{eq:rate_Bosonic_q=0_limit_virtual_finite}
\end{align}
and
\begin{align}
	R_{\rm Fermionic}^{\rm finite}
	&=2A n_F^2(\frac M2) \,\mathbb P\int_0^\infty dk\,n_F(k)
	\Bigg\{ 2k - \frac{6 M^2 k}{M^2 - 4k^2} \nonumber\\
	+&\left(k^2+\frac{M^2}{4}\right)
	\left[
	\frac{1}{k-M/2}\ln\frac{2(k-M/2)^2}{Mk}
	+\frac{1}{k+M/2}\ln\frac{2(k+M/2)^2}{Mk}
	\right] 	\Bigg\}  \label{eq:rate_Fermionic_q=0_limit_virtual_finite},
\end{align}
respectively.

The total IR-finite static rates are finally obtained by adding up the vacuum parts in Eqs.~\eqref{eq:rate_nlo_vac_q=0_1} and \eqref{eq:rate_nlo_vac_q=0_2}, and the thermal parts in Eq.~\eqref{eq:rate_Real_q=0_limit_m2}, Eqs.~\eqref{eq:rate_Abso_q=0_limit_region8_2d}-\eqref{eq:rate_Comp_q=0_limit_region8_2d} and  \eqref{eq:rate_Bosonic_q=0_limit_virtual_finite}-\eqref{eq:rate_Fermionic_q=0_limit_virtual_finite}. In the next section, we are going to present the numerical results of the virtual photon spectral function and dilepton production rate at both finite and vanishing momenta.

\section{Numerical results}
\label{sec:numerics}
The virtual photon production rate $R(Q)$ (with $e_f=1$) is related to the trace of the electromagnetic spectral function $\rho\equiv\rho^{\mu}_{\mu}$ via
\begin{align} \label{eq:Rate_Spectral-function_relation}
	R(Q) = (2\pi)^3 2E_q \frac{\ud \Gamma}{\ud^3 q} (Q) = 2 n_B(E_q) \rho(Q).
\end{align}
In the NLO production rate (and also the corresponding spectral function converted from Eq.~\eqref{eq:Rate_Spectral-function_relation}), the term proportional to the LO one (i.e., $\propto\alphas R_{\rm LO}$, see Eqs.~\eqref{eq:rate_nlo_vac} and~\eqref{eq:rate_nlo_vac_q=0_1}) is called the NLO vacuum contribution, while the remaining part is referred to as the NLO thermal contribution. In the numerical computations, the running strong coupling constant $\alphas$ used in Appendix B of Ref.~\cite{Laine:2013fya} has been employed for $N_f=3$ and $\Lambda_{\overline{\text{MS}}}=0.36$ GeV. 

\begin{figure}[htbp]
	\centering
	\includegraphics[width=0.49\textwidth]{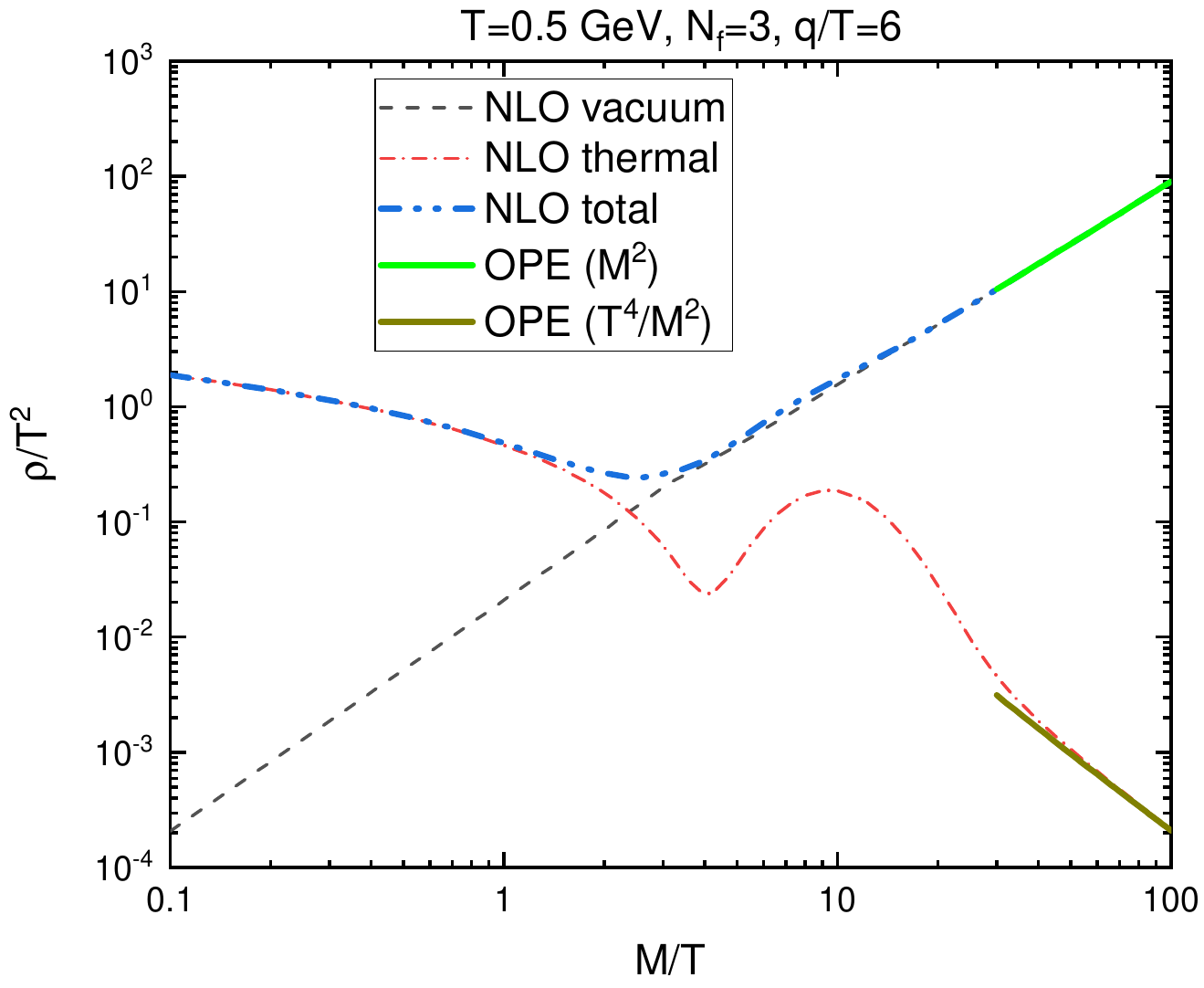}
	\hfill
	\includegraphics[width=0.49\textwidth]{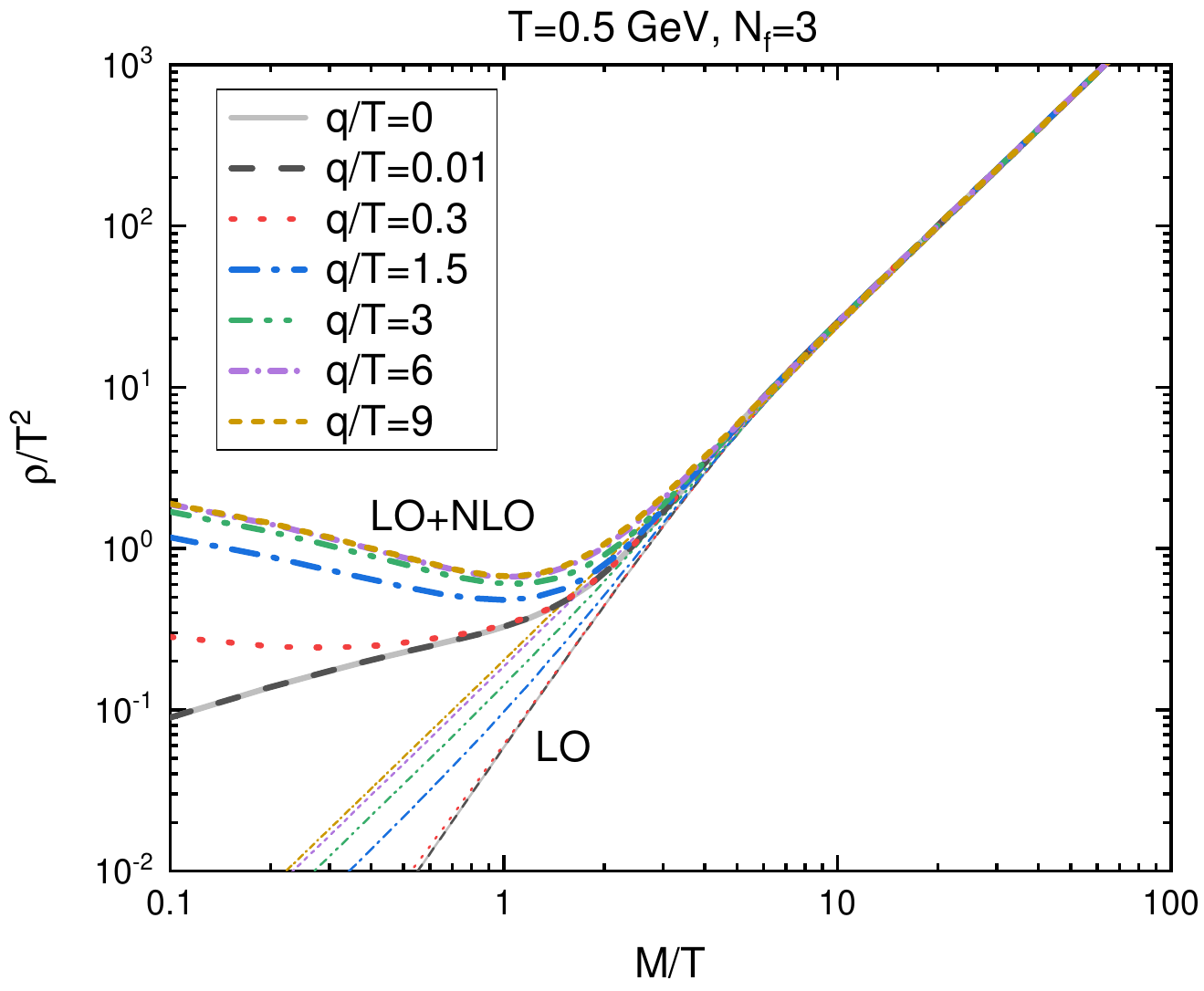}
	\caption{Dimensionless spectral functions $(\rho/T^2)$ as a function of $M/T$. Left panel: NLO vacuum, NLO thermal and NLO total contributions at $q/T=6$ are shown separately. The thick solid green and brown curves plotted correspond to the hard limits $\rho_{\rm NLO}^{\rm vac, OPE}\sim M^2$ and $\rho_{\rm NLO}^{T, \rm OPE}\sim T^4/M^2$, respectively. Right panel: LO (thin) and LO+NLO (thick) spectral functions at vanishing (gray solid curves) and a series of finite momenta, where the vacuum and thermal parts are summed.}
	\label{Figs:NLO_spectral_function}
\end{figure}

We present the numerical results of $\rho/T^2$ as a function of $M/T$ in Fig.~\ref{Figs:NLO_spectral_function} down to $M/T=0.1$. 
At very small $M\ll \pi T$ and large momenta, the spectral function tends to $\ln \frac TM$~\cite{Laine:2013fya,Altherr:1992th} and thus diverges, indicating the need for all-orders resummation to account for multiple scatterings within the pertinent long formation time of the virtual photon. We defer such a study to future work.

In the left panel of Fig.~\ref{Figs:NLO_spectral_function}, the NLO vacuum and NLO thermal contributions are displayed separately for $q/T=6$. While the latter dominates in the low mass region ($M/T\lesssim 2$), the former takes over at higher mass ($M/T\gtrsim 2$). The large mass limit ($M\gg T$) of the spectral function has been computed in Refs.~\cite{Laine:2013fya,Caron-Huot:2009ypo} using Operator Product Expansion (OPE) techniques
\begin{align}
	\rho_{\rm LO}^{\rm OPE} &= \frac{N_c M^2}{4\pi}, \label{eq:LO_rho_OPE} \\
	\rho_{\rm NLO}^{\rm vac, OPE} &= \frac{3\alphas C_F}{4\pi} \frac{N_c M^2}{4\pi}, \label{eq:NLO_rho_vac_OPE} \\
	\rho_{\rm NLO}^{T, \rm OPE} &= \frac{4 \alphas N_c C_F}{9} \pi^2 T^4 \frac{E_q^2 + q^2/3}{M^4}.  \label{eq:NLO_rho_T_OPE} 
\end{align}
The last two limiting curves (green and brown solid curves) are plotted at very large $M/T\geq$30 in comparison with our NLO vacuum and NLO thermal numerical curves, and good agreement is found.   

In the right panel of Fig.~\ref{Figs:NLO_spectral_function}, the LO and LO+NLO spectral functions of both static ($q/T=0$) and moving (a series of $q/T>0$) virtual photons are shown. The numerical result computed from the static NLO expressions in Sec.~\ref{sec:static_limit} is consistent with that evaluated from the moving NLO calculation at very low momenta (e.g., $q/T=0.01$). While the NLO correction becomes relatively small at large $M/T\gtrsim2$, it overtakes the LO result by 1-3 orders of magnitude in the low $M/T$ region. With the same running $\alphas$ as in~\cite{Laine:2013fya}, our LO+NLO results are found to agree well with those plotted therein at every $q/T$.

\begin{figure}[htbp]
	\centering
	\includegraphics[width=1\textwidth]{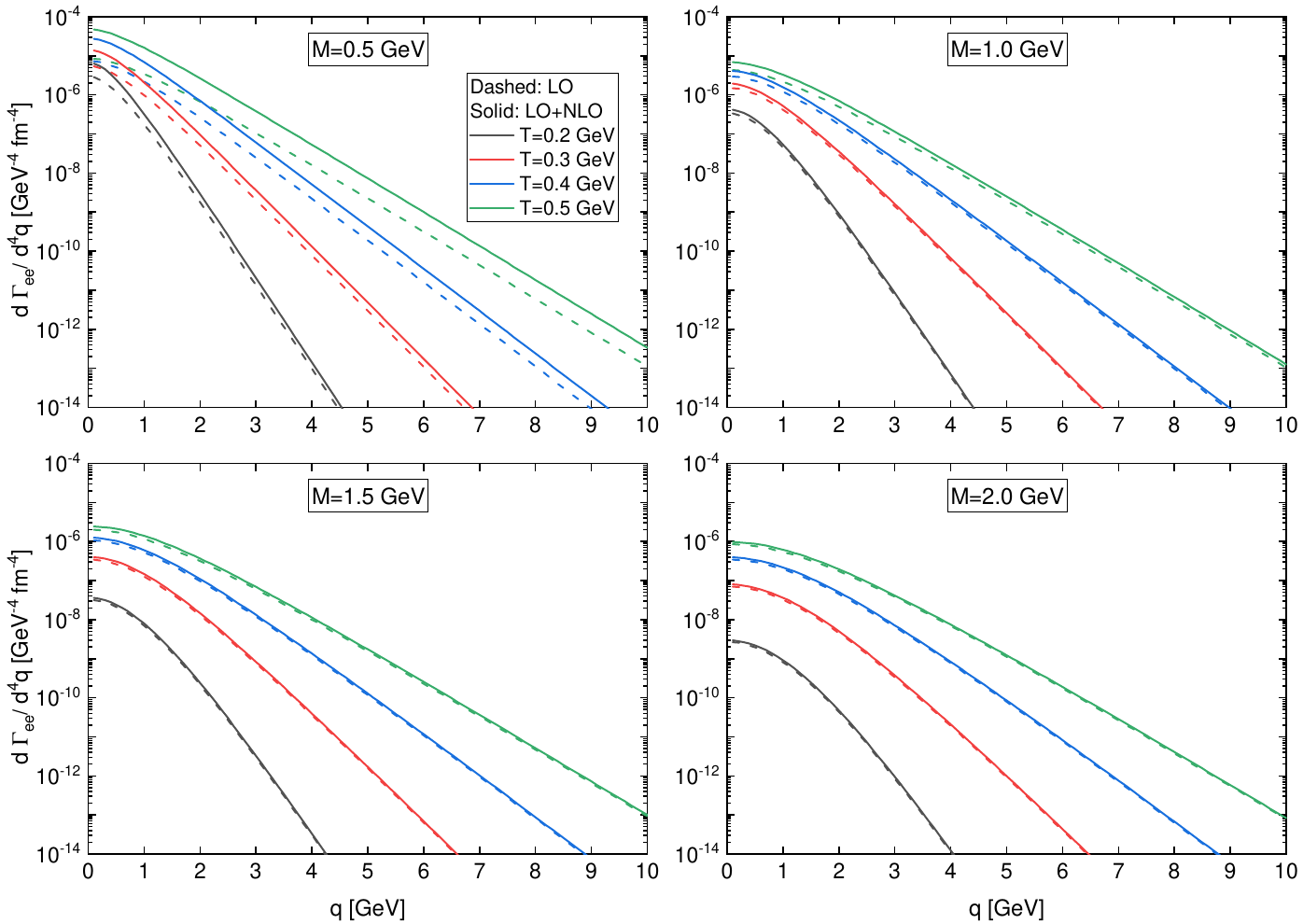}
	\caption{Dielectron production rate as a function of $q$, for invariant masses $M=0.5$~GeV (upper left), $M=1.0$~GeV (upper right), $M=1.5$~GeV (lower left) and $M=2.0$~GeV (lower right) at various temperatures $T$=0.2-0.5~GeV.}
	\label{Figs:NLO_Di-electron_rate}
\end{figure}

The computed virtual photon production rate $R(Q)$ (with $e_f=1$) can be converted into a dimensionless dilepton rate
\begin{align}
	\frac{\ud \Gamma_{\dilepton}}{\ud^4 q} = \frac{\alphaem^2 \sum_f Q_f^2}{6\pi^3 M^2} L(M,m_{\ell}) R(Q),
\end{align} 
where $\sum_f Q_f^2 = (-\frac13)^2+(\frac23)^2+(-\frac13)^2 = \frac 23$ for three light quark flavors ($u$, $d$, $s$), and the kinematic phase-space factor $L(M,m_{\ell}) = \theta (M^2 - 4 m_{\ell}^2) \sqrt{1-\frac{4 m_{\ell}^2}{M^2}} \left(1 + \frac{2 m_{\ell}^2}{M^2} \right)$. 
When plotting this invariant differential rate, a factor of $(1/\hbar c)^4 = (1/0.197327)^4\,\text{GeV}^{-4}\, \text{fm}^{-4}$ is multiplied to express it in physical units; the resulting rate can then be embedded in hydrodynamic simulations~\cite{Laine:2013fya,Churchill:2023vpt}. We display in Fig.~\ref{Figs:NLO_Di-electron_rate} the numerical results as a function of momentum at different invariant masses $M=$0.5-2.0 GeV and temperatures $T=$0.2-0.5 GeV for $m_{\ell}$ set to the electron mass; the parameters are chosen empirically according to the physical conditions achievable in typical heavy-ion collision experiments. It is observed that the NLO correction dominates over the LO results at low invariant masses and diminishes toward high momenta (and high mass), implying a large enhancement of the momentum-integrated invariant mass spectra, $\ud N_{ee} / \ud M$, in the lower mass region for the dilepton production in heavy-ion collisions, as previously reported in~\cite{Burnier:2015rka,Churchill:2023vpt}. Another observation is that, at fixed mass ({e.g., $M=0.5$ GeV}), the effect of the NLO correction becomes more pronounced toward higher temperatures. This may be attributed to the fact that the NLO processes typically involve three thermal particles, whose combined densities thus grow somewhat faster when the temperature increases than the two-particle density involved in the LO process.

\section{Summary and outlook}
\label{sec:summary}

From a purely kinetic scattering point of view, we have calculated the NLO thermal dilepton production rate at finite momentum in the QGP. We separately discussed three classes of real processes and two kinds of one-loop virtual corrections to the LO process $q\bar q\to\gamma^*$. In this approach, vacuum scattering amplitudes and medium thermal factors enter the evaluation of the production rate independently of each other. In particular, the $2\to1$ one-loop diagrams are converted into $3\to2$ tree-level scattering processes through cutting the internal propagators, giving the virtual correction a direct scattering interpretation and allowing the pertinent interference to be evaluated at the full tree level. Explicit two-dimensional rate integrals for both real and virtual contributions were presented, and the cancellation of infrared divergences was demonstrated for both static and moving virtual photons.

This organization identifies which microscopic contributions should be combined to obtain an IR-finite rate. In the thermal part, the infrared logarithms from the cross term between tree diagrams of real processes cancel against the vertex corrections, while those from the squares of individual diagrams cancel against the quark and antiquark self-energy corrections. Both cancellations hold separately for the Bosonic and Fermionic terms. In the vacuum part, the ultraviolet poles cancel between the vertex and self-energy corrections. The single and double infrared logarithms in the vacuum part of virtual corrections cancel against those from the vacuum part of the real process of gluon absorption, yielding the standard correction proportional to the LO rate, $(3\alphas C_F/4\pi)R_{\rm LO}$.

The numerical results for the EM spectral function show good agreement with the two-loop imaginary-time calculation of Ref.~\cite{Laine:2013fya}, providing an independent quantitative cross-check of the equilibrium NLO rate. The NLO correction substantially enhances the dielectron rate at low invariant mass, with a more pronounced enhancement at higher temperatures.

As we have mentioned in Sec.~\ref{sec:numerics}, in the low mass region ($M\ll\pi T$), the strict NLO calculation develops a logarithmic singularity $\ln (T/M)$ ~\cite{Altherr:1992th,Laine:2013fya}, signaling the breakdown of the perturbative expansion. 
In this regime, multiple soft scatterings during the virtual photon
formation time interfere coherently, requiring a resummation that
incorporates the Landau-Pomeranchuk-Migdal (LPM)
effect~\cite{Laine:2013fya,Ghisoiu:2014mha,Ghiglieri:2014kca}.
A natural extension of the present work is to match our fixed-order results to the LPM-resummed rate, which would extend the applicability of our calculation to low-mass dilepton production near the light cone ($M\to0$). We defer this to a future study.
Another direction is to extend the present kinetic description of the equilibrium calculation to non-equilibrium situations, 
which may be done by modifying the statistical weights of participating partons accounting for the medium effects. This has been recently attempted in~\cite{Spier:2026pab} in the real-time formalism of thermal field theory. One could, for instance, examine how a reduced quark abundance changes the relative importance of various real and virtual scattering processes as the plasma chemically equilibrates. For phenomenological applications, the NLO thermal dilepton rate calculated here in the QGP should be combined with the emission rate in the later hadronic phase as calculated from hadronic many-body theory~\cite{Rapp:2016jiz} to compute dilepton observables in a space-time simulation of heavy-ion collisions~\cite{Wu:2026cih}.

\section*{Acknowledgments}
This work was supported by the National Natural Science Foundation of China (NSFC) under Grant No. 12475141 and the Fundamental Research Funds for the Central Universities under Grant No. 30925020109.

\appendix

\section{Derivations of NLO real processes}
\setcounter{figure}{0}
\setcounter{table}{0}  
\renewcommand{\thefigure}{A-\arabic{figure}} \renewcommand{\thetable}{A-\arabic{table}}

This appendix is devoted to more technical details involved in the derivations of the NLO rates for real processes in Sec.~\ref{sec:real_processes}. In~\ref{appendix:moving_rate_Abso}, we carry out the detailed procedure of the angular integration in the rate integral for the $3\to1$ gluon absorption. Similar but revised procedures for handling the angular integrations for the other two real processes are presented in~\ref{appendix:moving_rate_Anni} and~\ref{appendix:moving_rate_Comp}, respectively, in a more succinct way. Further derivations for extracting the vacuum part of the gluon absorption process are performed in~\ref{appendix:moving_rate_Vacuum}. In~\ref{appendix:moving_rate_real_thermal} we present more discussions about the thermal part of real processes.

\subsection{Gluon absorption}
\label{appendix:moving_rate_Abso}
A method of handling the involved angular integration in the rate integrals of real processes has been proposed in Refs.~\cite{Cleymans:1988kf,Cleymans:1992gb}. Here we adopt this method and work out all pertinent details such that the procedures become more accessible and transparent.

\begin{figure}[htbp]
	\centering
	\begin{subfigure}{0.45\textwidth}
		\centering
		\includegraphics[width=\textwidth]{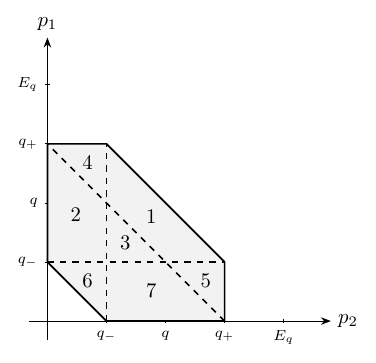}
		\caption{$3\to 1$ process for $q<E_q<3q$.}
		\label{subfig:phase_space_3-to-1_1}
	\end{subfigure}
	\hfill
	\begin{subfigure}{0.45\textwidth}
		\centering
		\includegraphics[width=\textwidth]{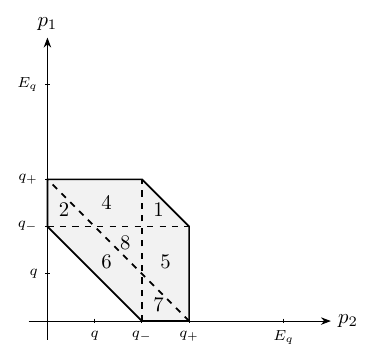}
		\caption{$3\to 1$ process for $ E_q>3q$.}
		\label{subfig:phase_space_3-to-1_2}
	\end{subfigure}
	
	\par\medskip
	\begin{subfigure}{0.45\textwidth}
		\centering
		\includegraphics[width=\textwidth]{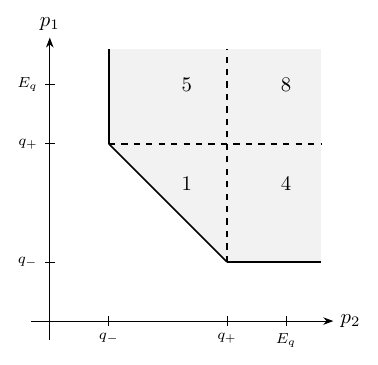}
		\caption{$q\bar{q}$ annihilation.}
		\label{subfig:phase_space_qqbar}
	\end{subfigure}
	\hfill
	\begin{subfigure}{0.45\textwidth}
		\centering
		\includegraphics[width=\textwidth]{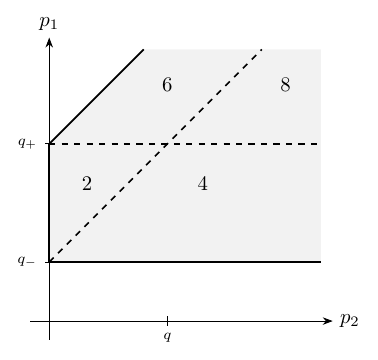}
		\caption{Compton scattering off a quark.}
		\label{subfig:phase_space_Comp}
	\end{subfigure}
	
	\caption{Integration regions in the $(p_1,p_2)$ plane for the three real processes. The solid lines denote the boundary for each physical process while the dashed lines separate regions with different angular endpoints.}
	\label{fig:phase_space_real}
\end{figure}

{\it Angular measure and integration ranges.}
With $z_i=\hat p_i\cdot\hat q$ ($i=1,2$) and $\cos\alpha=\hat p_1\cdot\hat p_2$, the quantity $-\gamma(z_1,z_2,\cos\alpha)=(1-z_1^2)(1-z_2^2)-(\cos\alpha-z_1z_2)^2$ is the Gram determinant of the three unit vectors. Multiplying this determinant by $p_1^2p_2^2q^2$ equals the squared volume $V^2$ spanned by $\vec p_1,\vec p_2,\vec q$. The scalar triple product yields three equivalent expressions for the volume squared,
\begin{align}\label{changing_basis_1}
	-\gamma(z_1,z_2,\cos\alpha)p_1^2 p_2^2 q^2 = [\vec{p}_1\cdotp\vec{p}_2\times\vec{q}]^2 &= V^2,\nonumber\\
	-\gamma(z_1,\cos\beta,\cos\rho)p_1^2 \abs{ \vec{q}-\vec{p}_2 }^2 q^2 = [\vec{p}_1\cdotp( \vec{q} - \vec{p}_2 )\times\vec{q}]^2 &= V^2,\nonumber\\
	-\gamma(z_2,\cos\beta',\cos\rho')p_2^2 \abs{ \vec{q}-\vec{p}_1 }^2 q^2 = [\vec{p}_2\cdotp( \vec{q} - \vec{p}_1 )\times\vec{q}]^2 &= V^2,
\end{align}
where the angles with respect to $\vec q-\vec p_2$ are defined by
\begin{align} \label{angular_variables_1}
	&\cos\beta = \hat{q}\cdotp\widehat{q-p_2} = \frac{\vec{q}\cdot(\vec{q}-\vec{p}_2)}{q \abs{\vec{q}-\vec{p}_2}} = \frac{(\vec{q}-\vec{p}_2)^2 +q^2 - p_2^2}{2 q \abs{\vec{q}-\vec{p}_2}}, \nonumber\\
	&\cos\rho = \hat{p}_1\cdotp\widehat{q-p_2} = \frac{\vec{p}_1 \cdot (\vec{q}-\vec{p}_2)}{p_1 \abs{\vec{q}-\vec{p}_2}} = \frac{(\vec{q}-\vec{p}_2)^2 + p_1^2 - k^2}{2 p_1 \abs{\vec{q}-\vec{p}_2}}.
\end{align}
The primed angles with respect to $\vec q-\vec p_1$ are defined by exchanging $\vec{p}_1\leftrightarrow \vec{p}_2$.
From Eq.~\eqref{changing_basis_1} we then have three equivalent forms of the angular measure in Eq.~\eqref{eq:rate_moving_original_Abso},
\begin{align} \label{angular_integral}
	\ud \Omega = \frac{2 \ud z_1 \ud z_2}{\sqrt{-\gamma(z_1,z_2,\cos\alpha)}} = \frac{2 p_2 \ud z_1 \ud z_2}{\abs{\vec{q}-\vec{p}_2} \sqrt{-\gamma(z_1,\cos\beta,\cos\rho)}} = \frac{2 p_1 \ud z_1 \ud z_2}{\abs{\vec{q}-\vec{p}_1} \sqrt{-\gamma(z_2,\cos\beta',\cos\rho')}}.
\end{align}
For gluon absorption, the two propagator denominators in Eqs.~\eqref{eq:amplitude_sqd_Abso_cross} and~\eqref{eq:amplitude_sqd_Abso_square} are positive for small $m>0$,
\begin{align} \label{def_zi_di}
	&s_i = (Q-P_i)^2 = 2 qp_i (z_i-d_i) >0,\qquad
	d_i=\frac{2E_qp_i-M^2}{2qp_i},\quad i=1,2.
\end{align}
At fixed $p_1,p_2$, energy conservation fixes $E_k=E_q-p_1-p_2$ and $k=|\vec k|=\sqrt{E_k^2-m^2}$. The triangle inequalities for $|\vec q-\vec p_1|=|\vec p_2+\vec k|$ and $|\vec q-\vec p_2|=|\vec p_1+\vec k|$ lead to the angular bounds
\begin{align} \label{z_upper_lower_p_conser}
	z_{1,u/l} = \frac{ (p_2 \mp k )^2 -q^2 -p_1^2}{-2q p_1}, \qquad \ma{and} \qquad	z_{2,u/l} = \frac{ (p_1 \mp k )^2 -q^2 -p_2^2}{-2q p_2},
\end{align}
where the upper and lower signs refer to $u$ and $l$, respectively. At $m=0$, $z_{i,l}=d_i$, so the propagator pole can be reached at the lower endpoint. For small $m$ at fixed $p_1,p_2$ and nonzero gluon energy, the displacement is
\begin{align} \label{singularities_endpoints}
	z_{1,l} - d_1 = \frac{(p_2+k)m^2}{2 q p_1k} + \ml O(m^4), \qquad \ma{and} \qquad z_{2,l} - d_2 = \frac{(p_1+k)m^2}{2 q p_2 k}+ \ml O(m^4).
\end{align} 
The physical angular endpoints are given by
\begin{align} \label{determine_subregions}
	z_{i,\max}=\min\{1,z_{i,u}\},\qquad z_{i,\min}=\max\{-1,z_{i,l}\},\qquad i=1,2.
\end{align}  
The interior of the allowed momentum domain then satisfies
\begin{align} \label{determine_boundaris}
	z_{i,l}<1,\qquad z_{i,u}>-1\quad(i=1,2),\qquad p_1,p_2,k>0.
\end{align}
Evaluating these bounds in the limit $m\to0$, one obtains the eight kinematic regions $\ml D_r$ shown in Figs.~\ref{subfig:phase_space_3-to-1_1} and~\ref{subfig:phase_space_3-to-1_2}. The angular endpoints and the corresponding momentum ranges are listed in Tables~\ref{tab:z_ranges_3to1} and~\ref{tab:p1p2k_ranges_3to1}, respectively. The collinear endpoint $z_{i,\min}=z_{i,l}$ is accessible in regions $1,2,3,4$ for $i=1$ and $1,3,5,7$ for $i=2$.

\begin{table}[htbp]
	\centering
	\small
	\setlength{\tabcolsep}{4pt}
	\begin{tabular}{c c c c c}
		\hline\hline
		Region & $z_{1,\max}$ & $z_{1,\min}$ & $z_{2,\max}$ & $z_{2,\min}$ \\
		\hline
		1 
		& $z_{1,u}$ & $z_{1,l}$ & $z_{2,u}$ & $z_{2,l}$ \\
		2 
		& $z_{1,u}$ & $z_{1,l}$ & $1$ & $-1$ \\
		3 
		& $1$ & $z_{1,l}$ & $1$ & $z_{2,l}$ \\
		4 
		& $1$ & $z_{1,l}$ & $z_{2,u}$ & $-1$ \\
		5
		& $z_{1,u}$ & $-1$ & $1$ & $z_{2,l}$ \\
		6 
		& $z_{1,u}$ & $-1$ & $z_{2,u}$ & $-1$ \\
		7
		& $1$ & $-1$ & $z_{2,u}$ & $z_{2,l}$ \\
		8
		& $1$ & $-1$ & $1$ & $-1$ \\
		\hline\hline
	\end{tabular}
	\caption{Angular integration ranges for the $3\to1$ gluon-absorption process.}
	\label{tab:z_ranges_3to1}
\end{table}

\begin{table}[htbp]
	\centering
	\small
	\setlength{\tabcolsep}{2pt}
	\renewcommand{\arraystretch}{1.2}
	\begin{tabular}{c c c c}
		\hline\hline
		Region & $p_1$ range & $p_2$ range & $k$ range \\
		\hline
		1 & $q_-<p_1<q_+$
		& $\max(q_-,\,q_+-p_1)<p_2<E_q-p_1$
		& $0<k<\min(q_-,\,q_+-p_1)$ \\
		
		2 & $q_-<p_1<q_+$
		& $0<p_2<\min(q_-,\,q_+-p_1)$
		& $\max(q_-,\,q_+-p_1)<k<E_q-p_1$ \\
		
		3 & $q_-<p_1<q$
		& $q_-<p_2<q_+-p_1$
		& $q_-<k<q_+-p_1$ \\
		
		4 & $\max(q_-,q)<p_1<q_+$
		& $q_+-p_1<p_2<q_-$
		& $q_+-p_1<k<q_-$ \\
		
		5 & $0<p_1<q_-$
		& $\max(q_-,\,q_+-p_1)<p_2<q_+$
		& $q_--p_1<k<\min(q_-,\,q_+-p_1)$ \\
		
		6 & $0<p_1<q_-$
		& $q_--p_1<p_2<\min(q_-,\,q_+-p_1)$
		& $\max(q_-,\,q_+-p_1)<k<q_+$ \\
		
		7 & $0<p_1<\min(q_-,q)$
		& $q_-<p_2<q_+-p_1$
		& $q_-<k<q_+-p_1$ \\
		
		8 & $q<p_1<q_-$
		& $q_+-p_1<p_2<q_-$
		& $q_+-p_1<k<q_-$ \\
		\hline\hline
	\end{tabular}
	\caption{Integration ranges for the $3\to1$ gluon-absorption
		process in the limit $m^2\to0$.
		Here $q_\pm=(E_q\pm q)/2$.
		The $p_2$ and $k$ ranges correspond to two equivalent
		parametrizations of the same phase-space regions, with $k=E_q-p_1-p_2$.}
	\label{tab:p1p2k_ranges_3to1}
\end{table}

{\it Angular integrations.} At fixed $z_2$, the roots of $\gamma(z_1,\cos\beta,\cos\rho)=0$ bound the inner $z_1$ integral. The elementary identity used extensively is 
\begin{align} \label{eq:angular_integral_1st}
	&\int_{\cos(\beta+\rho)}^{\cos(\beta-\rho)}\frac{\ud z_1}{(z_1-d_1)^n \sqrt{-\gamma(z_1,\cos\beta,\cos\rho)} } \nonumber\\
	=& \pi  \left\{ \begin{array}{ll}
		\cos\beta \cos\rho - d_1, & \textrm{for $n=-1$}\\
		1, & \textrm{for $n=0$}\\
		\lambda_1[\gamma(d_1,\cos\beta,\cos\rho)]^{-1/2}, & \textrm{for $n=1$}\\
		\lambda_1 (\cos\beta \cos\rho - d_1)[\gamma(d_1,\cos\beta,\cos\rho)]^{-3/2}, & \textrm{for $n=2$}
	\end{array} \right.\! .
\end{align}
For $n=1,2$, the pole is assumed to lie outside the inner integration interval, and its position fixes the sign,
$ \lambda_1= \left\{ \begin{array}{ll}
		1,& \textrm{for $d_1 < \cos(\beta+\rho)$} \\ 
		-1, & \textrm{for $d_1 > \cos(\beta-\rho)$} 
	\end{array} \right.
$. The $n=2$ result follows by differentiating the $n=1$ result with respect to $d_1$, using $\partial_{d_1}\gamma=2(d_1-\cos\beta\cos\rho)$.
To integrate over $z_2$ first, interchange $1\leftrightarrow2$ and use the primed angles. In either order the outer integral runs between the physical endpoints in Eq.~\eqref{determine_subregions}. 

We write $I(f)=\int\ud\Omega\,f$ throughout this appendix. 
To evaluate the rate integrals arising from the cross term in Eq.~\eqref{eq:amplitude_sqd_Abso_cross} we need to compute the angular integrals
$$
I( \frac{1}{z_1-d_1}) ,\qquad  I( \frac{1}{z_2-d_2}) ,\qquad \text{and} \qquad  I(\frac{1}{(z_1-d_1)(z_2-d_2)} ).
$$ 
For the first integral, using the second form of the measure in Eq.~\eqref{angular_integral} and applying the $n=1$ identity in Eq.~\eqref{eq:angular_integral_1st} at fixed $z_2$ leads to
\begin{align}
	I(\frac{1}{z_1-d_1}) &=\int_{z_{2,\min}}^{z_{2,\max}}\frac{2 \pi p_2 \ud z_2}{\abs{\vec{q}-\vec{p}_2} \sqrt{\gamma(d_1,\cos\beta,\cos\rho)}} = \int_{z_{2,\min}}^{z_{2,\max}}\frac{ 2 \pi p_1 \ud z_2}{(E_q - p_1) \sqrt{\gamma(z_2,J,H) }},
\end{align}
where we have used $\lambda_1=+1$ due to $d_1<z_{1,l}\leq z_{1,\min}$ at finite $m$. For the second equality, we have evaluated the Gram-determinant identity in Eq.~\eqref{changing_basis_1} at $z_1=d_1$,
\begin{align} \label{changing_basis_p2-to-p1}
	\frac{p_2}{ \abs{\vec{q}-\vec{p}_2} \sqrt{\gamma(d_1,\cos\beta,\cos\rho)}} = \frac{p_1}{ \abs{\vec{q}-\vec{p}_1} \sqrt{\gamma(z_2,\cos\beta',\cos\rho') }  } \Bigg|_{z_1=d_1},
\end{align}
with $\cos\beta'|_{z_1=d_1} = \frac{(E_q-p_1)^2 +q^2 - p_1^2}{2 q (E_q-p_1)} \equiv J $  and $\cos\rho'|_{z_1=d_1} = \frac{(E_q-p_1)^2 + p_2^2 - k^2}{2 p_2 (E_q-p_1)} = 1+\frac{m^2}{2 p_2 (p_2+E_k)} \equiv H $.
With $\gamma(z_2,J,H)=(z_2-JH)^2-(H^2-1)(J^2-1)$, the remaining integral is
\begin{align} \label{single_propagator_angular_integration}
	&\int_{z_{2,\min}}^{z_{2,\max}}\frac{\ud z_2}{\sqrt{ (z_2-JH)^2 - (H^2-1)(J^2-1) }} \nonumber\\
	=& \ln \abs{ 2(z_2-JH) + 2 \sqrt{ (z_2-JH)^2 - (H^2-1)(J^2-1)  }  } \Big|^{z_{2,\ma{max}}}_{z_{2,\ma{min}}} .
\end{align}
Since $H^2-1=m^2/[p_2(E_q-p_1)]+\ml O(m^4)$, the logarithmic argument at an endpoint with $z_2>J$ approaches $4(z_2-J)$ in the small-$m^2$ limit. At an endpoint with $z_2<J$ this argument becomes $-(H^2-1)(J^2-1)/|z_2-J|\propto m^2$. Thus a $\ln m^2$ term survives the endpoint difference if $z_{2,\ma{min}}<J<z_{2,\ma{max}}$. If both endpoints lie below $J$, the two $\ln m^2$ terms cancel. Taking the endpoint difference in each region, we obtain
\begin{align} \label{eq:integral_z1}
	I(\frac{1}{z_1-d_1}) \simeq \frac{2\pi p_1}{E_q-p_1} \ln\abs{B_r},
\end{align}
with the resulting expressions of $B_r$ listed in Table~\ref{tab:angular_log_arguments_3to1}. By interchanging $p_1\leftrightarrow p_2$, the second integral reads
\begin{align} \label{eq:integral_z2}
	I(\frac{1}{z_2-d_2}) &= \int \frac{ 2 \pi p_2 \ud z_1}{(E_q - p_2) \sqrt{\gamma(z_1,J',H') }} \simeq \frac{2\pi p_2}{E_q - p_2} \ln\abs{C_r}.
\end{align}
Here $J'=[(E_q-p_2)^2+q^2-p_2^2]/[2q(E_q-p_2)]$ and $H'=1+m^2/[2p_1(E_q-p_2)]$. Interchanging $p_1$ and $p_2$ exchanges regions $2\leftrightarrow7$ and $4\leftrightarrow5$ and maps each of regions $1,3,6,8$ onto itself. The resulting values of $C_r$ are presented in Table~\ref{tab:angular_log_arguments_3to1}, in agreement with Eqs.~(B.57)--(B.64) of Ref.~\cite{Laine:2013lka}.
For the product of the propagators, performing the same $z_1$ integration and using Eq.~\eqref{changing_basis_p2-to-p1} again yields
\begin{align}
	I(\frac{1}{(z_1 -d_1)(z_2 -d_2)}) &= \int \frac{ 2 \pi p_1 \ud z_2}{(E_q - p_1) (z_2 -d_2) \sqrt{\gamma(z_2,J,H) }}\nonumber\\
	&=\frac{-2\pi p_1}{E_q-p_1} \int \frac{\ud u}{\sqrt{\gamma(d_2,J,H)u^2 +2(d_2-JH)u +1}},
\end{align}
where in the second line we have replaced the integration variable by $u=1/(z_2-d_2)$. With $c=\gamma(d_2,J,H)$ and $\sqrt c\to J-d_2=M^2 k/[2(E_q-p_1)p_2q]$ as $m\to0$, we then obtain
\begin{align} \label{eq:integral_z1_z2}
	&I(\frac{1}{(z_1 -d_1)(z_2 -d_2)}) \nonumber\\
	=& \frac{-2\pi p_1}{(E_q-p_1)\sqrt{c}} \ln\abs{ 2 c u +2 (d_2-JH) +2\sqrt{c}\sqrt{cu^2+2(d_2-JH)u+1} } \Big|^{ u(z_{2,\ma{max}}) }_{ u(z_{2,\ma{min}} ) } \nonumber\\
	\simeq&\frac{-4\pi p_1 p_2 q}{M^2 k}  \ln \abs*{2(d_2-J)\frac{z_2 - J - \abs{z_2-J}}{z_2 - d_2} + \theta(z_2 - J) 2(H-1) \frac{J^2-1}{d_2 - J} \frac{z_2 - d_2}{z_2 - J}} \Bigg|^{z_{2,\ma{max}}}_{z_{2,\ma{min}}}  \nonumber\\
	=&\frac{4\pi p_1 p_2 q}{M^2 k}  \ln \abs{A_r}.
\end{align}
In taking the endpoint difference, we retain the endpoint shift in Eq.~\eqref{singularities_endpoints} wherever $z_{2,\min}=z_{2,l}$.
The resulting expressions of $A_r$ are shown in Table~\ref{tab:angular_log_arguments_3to1}, in agreement with Eqs.~(6.2)--(6.9) of Ref.~\cite{Laine:2013vpa}.
The variables $(p,q)$ in Refs.~\cite{Laine:2013lka,Laine:2013vpa} correspond to $(E_q-p_2,p_1)$ here, so that $p-q=k$. Our regions $1$ through $8$ correspond to their $a,e,\tilde c,b,\underline b,d,\underline e,c$, respectively. 
Combining the cross term in Eq.~\eqref{eq:amplitude_sqd_Abso_cross} with Eqs.~\eqref{eq:integral_z1}, \eqref{eq:integral_z2} and~\eqref{eq:integral_z1_z2}, we finally obtain Eq.~\eqref{eq:rate_cross_Abso_moving}.

\begin{table}[htbp]
	\centering
	\small
	\setlength{\tabcolsep}{4pt}
	\renewcommand{\arraystretch}{1.2}
	\begin{tabular}{c c c c}
		\hline\hline
		Region & $ B_r$ & $ C_r$ & $ A_r$ \\
		\hline
		\noalign{\smallskip}
		1
		& $ \frac{4k^2(E_q-p_1)}{p_2m^2}$
		& $ \frac{4k^2(E_q-p_2)}{p_1m^2}$
		& $ \frac{M^4k^4}{m^4p_1p_2(E_q-p_1)(E_q-p_2)}$
		\\ 
		
		2
		& $ \frac{4p_2(E_q-p_1)}{m^2}$
		& $ \frac{q_+q_-}{(q_--p_2)(q_+-p_2)}$
		& $ \frac{M^2k^2p_2}{m^2(E_q-p_1)(q_--p_2)(q_+-p_2)}$
		\\ 
		
		3
		& $ \frac{4kq_-(E_q-p_1)}{m^2(q_+-p_1)}$
		& $ \frac{4kq_-(E_q-p_2)}{m^2(q_+-p_2)}$
		& $ \frac{M^4k^4}{m^4(E_q-p_1)(E_q-p_2)(q_+-p_1)(q_+-p_2)}$
		\\ 
		
		4
		& $ \frac{4k(E_q-p_1)(q_+-p_1)}{m^2q_-}$
		& $ \frac{kq_+}{p_1(q_--p_2)}$
		& $ \frac{M^2k^2(q_+-p_1)}{m^2p_1(q_--p_2)(E_q-p_1)}$
		\\ 
		
		5
		& $ \frac{kq_+}{p_2(q_--p_1)}$
		& $ \frac{4k(E_q-p_2)(q_+-p_2)}{m^2q_-}$
		& $ \frac{M^2k^2(q_+-p_2)}{m^2p_2(q_--p_1)(E_q-p_2)}$
		\\ 
		
		6
		& $\frac{p_2q_+}{k(q_--p_1)}$
		& $ \frac{p_1q_+}{k(q_--p_2)}$
		& $ \frac{p_1p_2}{(q_--p_1)(q_--p_2)}$
		\\ 
		
		7
		& $\frac{q_+q_-}{(q_--p_1)(q_+-p_1)}$
		& $ \frac{4p_1(E_q-p_2)}{m^2}$
		& $ \frac{M^2k^2p_1}{m^2(q_--p_1)(q_+-p_1)(E_q-p_2)}$
		\\ 
		
		8
		& $ \frac{q_+(q_+-p_1)}{q_-(q_--p_1)}$
		& $ \frac{q_+(q_+-p_2)}{q_-(q_--p_2)}$
		& $ \frac{(q_+-p_1)(q_+-p_2)}{(q_--p_1)(q_--p_2)}$
		\\
		\noalign{\smallskip}
		\hline\hline
	\end{tabular}
	\caption{Logarithmic arguments arising from the two-dimensional
		angular integrations for the $3\to1$ gluon-absorption process. The
		three angular structures are
		$I[1/(z_1-d_1)]\propto\ln|B_r|$,
		$I[1/(z_2-d_2)]\propto\ln|C_r|$, and
		$I[1/((z_1-d_1)(z_2-d_2))]\propto\ln|A_r|$,
		evaluated to leading order in $m^2$ with the regulator retained
		in the collinear logarithms.}
	\label{tab:angular_log_arguments_3to1}
\end{table}

Next, we evaluate the two propagator ratios in the single-diagram squares of Eq.~\eqref{eq:amplitude_sqd_Abso_square}. The relevant angular integrals are
\begin{align}
	I(\frac{z_1-d_1}{z_2-d_2}), \qquad \text{and}\qquad 	I(\frac{z_2-d_2}{z_1-d_1}).
\end{align}
For the first ratio, using the second angular measure in Eq.~\eqref{angular_integral} and the $n=-1$ case of Eq.~\eqref{eq:angular_integral_1st}, we integrate over $z_1$ and obtain
\begin{align} \label{eq:integral_z1_over_z2}
	I(\frac{z_1-d_1}{z_2-d_2}) =\int \frac{2 p_2 \ud z_2}{\abs{\vec{q}-\vec{p}_2}} \frac{\pi}{z_2-d_2} ( \cos\beta\cos\rho - d_1 ).
\end{align}
To isolate the single pole, we write $\cos\beta\cos\rho-d_1$ in terms of $(z_2-d_2)$,
\begin{align} \label{eq:cosbeta_cosrho-d1}
	\cos\beta\cos\rho - d_1  \simeq \frac{- p_2}{ 2 p_1} (z_2-d_2) + \frac{ k M^2}{2 p_1 q (E_q -p_2)} + \frac{p_2(p_1-k)(q^2-p_2^2)}{2 p_1(E_q-p_2)\abs{\vec{q}-\vec{p}_2}^2}(z_2-d_2).
\end{align}
The integral is thus written as
\begin{align} \label{eq:integral_z1_over_z2_reformed}
	I(\frac{z_1-d_1}{z_2-d_2}) &\simeq \frac{- p_2}{ 2 p_1}I(1) + \frac{ k M^2}{2 p_1 q (E_q -p_2)} I(\frac{1}{z_2-d_2}) + \frac{p_2(p_1-k)(q^2-p_2^2)}{2 p_1(E_q-p_2)} I(\frac{1}{\abs{\vec{q}-\vec{p}_2}^2}).
\end{align}
Interchanging the two legs yields the second ratio,
\begin{align} \label{eq:integral_z2_over_z1_reformed}
	I(\frac{z_2-d_2}{z_1-d_1}) &\simeq \frac{-p_1}{2 p_2} I(1) + \frac{kM^2}{ 2p_2 q (E_q-p_1)}I(\frac{1}{z_1-d_1}) + \frac{p_1 (p_2-k)(q^2-p_1^2)}{ 2p_2 (E_q-p_1)} I(\frac{1}{\abs{\vec{q}-\vec{p}_1}^2}).
\end{align}
For these ratios, the regulator logarithms occur only in the single-pole integrals~\eqref{eq:integral_z1} and~\eqref{eq:integral_z2}. The remaining integrals are trivially obtained,
\begin{align} \label{def_EFG_abso}
	I(1) &= \frac{2\pi}{ -q} \abs{\vec{q}-\vec{p}_2}\big|_{z_{2,\text{min}}}^{z_{2,\text{max}}} = \frac{2\pi}{ -q} E_r, \nonumber\\
	I(\frac{1}{\abs{\vec{q}-\vec{p}_1}^2}) &= \frac{2\pi}{q} \frac{1}{\abs{\vec{q}-\vec{p}_1}} \bigg|_{z_{1,\text{min}}}^{z_{1,\text{max}}} =\frac{2\pi}{q} F_r, \nonumber\\
	I(\frac{1}{\abs{\vec{q}-\vec{p}_2}^2}) &= \frac{2\pi}{q} \frac{1}{\abs{\vec{q}-\vec{p}_2}} \bigg|_{z_{2,\text{min}}}^{z_{2,\text{max}}} =\frac{2\pi}{q} G_r,
\end{align}
with the expressions of $E_r,F_r,G_r$ listed in Table~\ref{tab:EFG_3to1_combined}. The combinations of $-2E_r$ agree with Eqs.~(B.33)--(B.40) of Ref.~\cite{Laine:2013lka}. Combining Eqs.~\eqref{eq:integral_z1_over_z2_reformed} and~\eqref{eq:integral_z2_over_z1_reformed} with the momentum factors in $s_1/s_2$ and $s_2/s_1$, we finally obtain the logarithmic and regular parts of the rate in Eqs.~\eqref{eq:rate_square_Abso_moving_sing} and~\eqref{eq:rate_square_Abso_moving_regu}. 

\begin{table}[htbp]
	\centering
	\small
	\setlength{\tabcolsep}{4pt}
	\renewcommand{\arraystretch}{1.2}
	\begin{tabular}{c c c c}
		\hline\hline
		Region & $E_r$ & $F_r$ & $G_r$ \\
		\hline
		\noalign{\smallskip}
		
		1 & $ -2k$ & $  \frac{2k}{p_2^2-k^2}$ & $  \frac{2k}{p_1^2-k^2}$
		\\ 
		2 & $ -2p_2$ & $ \frac{2p_2}{k^2-p_2^2}$ & $  \frac{2p_2}{q^2-p_2^2}$ \\
		
		3 & $ -2q_-$ & $ \frac{2q_-}{(q-p_1)(E_q-p_1)}$ & $ \frac{2q_-}{(q-p_2)(E_q-p_2)}$	\\
		
		4 & $ 2(p_1-q_+)$ & $ \frac{2(q_+-p_1)}{(p_1-q)(E_q-p_1)}$ & $ \frac{2(q_+-p_1)}{(p_1-k)(q+p_2)}$ \\
		
		5 & $ 2(p_2-q_+)$ & $ \frac{2(q_+-p_2)}{(p_2-k)(q+p_1)}$ & $ \frac{2(q_+-p_2)}{(p_2-q)(E_q-p_2)}$		\\
		
		6 & $ 2(k-q_+)$ & $ \frac{2(q_+-k)}{(k-p_2)(q+p_1)}$ & $ \frac{2(q_+-k)}{(k-p_1)(q+p_2)}$		\\
		
		7 & $ -2p_1$ & $ \frac{2p_1}{q^2-p_1^2}$ & $ \frac{2p_1}{k^2-p_1^2}$		\\
		
		8 & $ -2q$ & $\frac{2q}{p_1^2-q^2}$ & $ \frac{2q}{p_2^2-q^2}$ \\
		\noalign{\smallskip}
		\hline\hline
	\end{tabular}
	\caption{The expressions for the regular momentum combinations
		$E_r$, $F_r$, and $G_r$ arising from the angular integrations
		for the $3\to1$ gluon-absorption process. They are defined through
		$I(1)=-2\pi E_r/q$,
		$I(1/|\vec q-\vec p_1|^2)=2\pi F_r/q$, and
		$I(1/|\vec q-\vec p_2|^2)=2\pi G_r/q$.}
	\label{tab:EFG_3to1_combined}
\end{table}

{\it Finite contribution from the squared propagators.}
Now we consider the explicit double-pole term $-8CM^2m^2/s_1^2$ in Eq.~\eqref{eq:amplitude_sqd_Abso_square}. Using the second measure in Eq.~\eqref{angular_integral} and the $n=2$ line of Eq.~\eqref{eq:angular_integral_1st}, we obtain
\begin{align}
 m^2I(\frac{1}{s_1^2})
 &=m^2\frac{2\pi p_2}{(2qp_1)^2} \int \frac{(\cos\beta\cos\rho-d_1)\,\ud z_2}{|\vec q-\vec p_2|\,\gamma(d_1,\cos\beta,\cos\rho)^{3/2}} \nonumber\\
 &=m^2\frac{\pi p_1}{2q^2p_2^2 (E_q-p_1)^3} \int \frac{|\vec q-\vec p_2|^2(\cos\beta\cos\rho-d_1)\,\ud z_2}{\gamma(z_2,J,H)^{3/2}},
 \label{eq:real_double_pole}
\end{align}
where the second line follows from Eq.~\eqref{changing_basis_p2-to-p1}, with the same $J$ and $H$ as in Eq.~\eqref{single_propagator_angular_integration}.

In regions $1$--$4$ of Table~\ref{tab:z_ranges_3to1} where $z_{1,\ma{min}}=z_{1,l}$, the massless collinear configuration is $\vec p_2\parallel\vec k$ and $\vec q-\vec p_1=(E_q-p_1)\hat p_2$, and hence $z_1=d_1$ and $z_2=J$. Equation~\eqref{angular_variables_1} gives
\begin{align}
 \left.|\vec q-\vec p_2|^2(\cos\beta\cos\rho-d_1)\right|_{m=0,\,z_2=J} =\frac{q p_2 k}{p_1}(1-J^2).
\end{align}
Only the numerator evaluated at the collinear point contributes to the $1/m^2$ term. The remaining angular integral is
\begin{align} \label{integral_double_pole_remaining}
 \int_{z_{2,\min}}^{z_{2,\max}}\frac{\ud z_2}{\gamma(z_2,J,H)^{3/2}}
 =\left.\frac{z_2-JH}{(H^2-1)(1-J^2)\sqrt{\gamma(z_2,J,H)}}\right|_{z_{2,\min}}^{z_{2,\max}} .
\end{align}
When $z_{2,\min}<J<z_{2,\max}$ in the interior of regions 1-4, the leading term is $2/[(H^2-1)(1-J^2)] \propto m^{-2}$. This term compensates the explicit factor of $m^2$ in~\eqref{eq:real_double_pole}. In the other regions, $s_1>0$ and thus $m^2\,I(1/s_1^2)\to0$ as $m^2\to0$. Inserting the collinear numerator into Eq.~\eqref{eq:real_double_pole} and exchanging labels 1 and 2 for the second diagram, we finally obtain
\begin{align}
 \lim_{m^2\to0}m^2 I\!\left(\frac{1}{s_i^2}\right)
 =\frac{\pi k}{q(E_q-p_i)^2}\,\chi_r^{(i)},\qquad i=1,2,
 \label{eq:real_double_pole_limit}
\end{align}
where $\chi_r^{(1)}=1$ for $r=1,2,3,4$ and $\chi_r^{(2)}=1$ for $r=1,3,5,7$, with each indicator vanishing elsewhere. Restoring the normalization factor, we obtain Eq.~\eqref{eq:rate_square_Abso_moving_regu,m2}.

\subsection{$q\bar{q}$ annihilation}
\label{appendix:moving_rate_Anni}

The amplitude squared of $q+\bar{q}\to g + \gamma^*$ is given by crossing $K\to -K$ in that of $3\to1$ gluon absorption [Eqs.~\eqref{eq:amplitude_sqd_Abso_cross} and \eqref{eq:amplitude_sqd_Abso_square}], with the outgoing gluon energy $E_k=p_1+p_2-E_q>0$.
The angular relations in Eqs.~\eqref{changing_basis_1}--\eqref{angular_integral} also apply to $q\bar{q}$ annihilation. Determined from Eqs.~\eqref{determine_subregions} and~\eqref{determine_boundaris}, the phase space comprises kinematic regions $1,4,5,8$ as plotted in Fig.~\ref{subfig:phase_space_qqbar}. For $q\bar{q}$ annihilation, it is the upper angular endpoint that approaches the pole, with displacement for small $m>0$,
\begin{align} \label{singularities_endpoints_qqbar_anni}
	z_{1,u} - d_1 \simeq \frac{(k - p_2)m^2/k}{2 q p_1}, \qquad \ma{and} \qquad z_{2,u} - d_2 \simeq \frac{(k - p_1)m^2/k}{2 q p_2}.
\end{align}
As shown in Table~\ref{tab_angular_range_qqbar_anni}, $z_{i,\max}=z_{i,u}$ in regions $1,4$ for $i=1$ and $1,5$ for $i=2$.

\begin{table}[htbp]
	\centering
	\small
	\begin{tabular}{c c c c c c c c}
		\hline\hline
		Region & $p_1$ range & $p_2$ range & $k$ range 
		& $z_{1,\max}$ & $z_{1,\min}$ & $z_{2,\max}$ & $z_{2,\min}$ \\
		\hline
		1 & $q_-<p_1<q_+$ & $E_q-p_1<p_2<q_+$ & $0<k<p_1-q_-$
		& $z_{1,u}$ & $z_{1,l}$ & $z_{2,u}$ & $z_{2,l}$ \\[4pt]
		4 & $q_-<p_1<q_+$ & $p_2>q_+$ & $k>p_1-q_-$
		& $z_{1,u}$ & $-1$ & $1$ & $z_{2,l}$ \\[4pt]
		5 & $p_1>q_+$ & $q_-<p_2<q_+$ & $p_1-q_+<k<p_1-q_-$
		& $1$ & $z_{1,l}$ & $z_{2,u}$ & $-1$ \\[4pt]
		8 & $p_1>q_+$ & $p_2>q_+$ & $k>p_1-q_-$
		& $1$ & $-1$ & $1$ & $-1$ \\
		\hline\hline
	\end{tabular}
	\caption{Momentum ranges and angular endpoints for $q\bar q$ annihilation at $m=0$, with $k=p_1+p_2-E_q$.}
	\label{tab_angular_range_qqbar_anni}
\end{table}

At fixed momenta in each region, $s_i=(Q-P_i)^2 = 2qp_i(z_i-d_i)<0$ for sufficiently small $m$. Hence $z_i-d_i<0$ throughout the angular interval and $\lambda_i=-1$ in Eq.~\eqref{eq:angular_integral_1st}. With the angular endpoints shown in Table~\ref{tab_angular_range_qqbar_anni}, the angular integrals of propagators are 
\begin{align} \label{single_angular_integrations_qqbar_anni}
	I(\frac{1}{z_1-d_1}) &\simeq \frac{-2\pi p_1}{E_q - p_1} \ln\abs{B_r}, \nonumber\\
	I(\frac{1}{z_2-d_2}) &\simeq \frac{-2\pi p_2}{E_q - p_2} \ln\abs{C_r}, \nonumber\\
	I(\frac{1}{(z_1-d_1)(z_2-d_2)}) &\simeq \frac{4\pi p_1 p_2 q}{M^2 k} \ln \abs{A_r},
\end{align}
with $B_r,C_r,A_r$ listed in Table~\ref{tab:angular_log_arguments_qqbar_anni}. Inserting these integrals into the cross term contribution to Eq.~\eqref{eq:rate_moving_original_Anni}, we obtain Eq.~\eqref{eq:rate_cross_Anni_moving}.
\begin{table}[htbp]
	\centering
	\small	
	\setlength{\tabcolsep}{4pt}
	\renewcommand{\arraystretch}{1.2}
	\begin{tabular}{c c c c}
		\hline\hline
		Region & $B_r$ & $C_r$ & $A_r$ \\
		\hline\noalign{\smallskip}
		1
		& $ \frac{4k^2(E_q-p_1)}{p_2 m^2} $
		& $ \frac{4k^2(E_q-p_2)}{p_1 m^2} $
		& $  \frac{M^4 k^4} {m^4 p_1 p_2 (E_q-p_1)(E_q-p_2)} $
		\\ 
		
		4
		& $  \frac{4k(E_q-p_1)(p_1-q_-)} {m^2 q_+} $
		& $ \frac{k q_-}{p_1(p_2-q_+)}$
		& $  \frac{M^2 k^2 (p_1-q_-)} {m^2 p_1 (p_2-q_+)(E_q-p_1)} $
		\\ 
		
		5
		& $  \frac{k q_-} {p_2(p_1-q_+)} $
		& $ \frac{4k(E_q-p_2)(p_2-q_-)} {m^2 q_+} $
		& $  \frac{M^2 k^2 (p_2-q_-)} {m^2 p_2 (p_1-q_+)(E_q-p_2)} $
		\\ 
		
		8
		& $  \frac{q_-(p_1-q_-)} {q_+(p_1-q_+)} $
		& $  \frac{q_-(p_2-q_-)} {q_+(p_2-q_+)} $
		& $  \frac{(p_1-q_-)(p_2-q_-)} {(p_1-q_+)(p_2-q_+)} $
		\\
		\noalign{\smallskip}
		\hline\hline
	\end{tabular}
	\caption{Logarithmic arguments for the angular integrals in
		$q\bar q$ annihilation, to leading order in $m^2$.}
	\label{tab:angular_log_arguments_qqbar_anni}
\end{table}

For the propagator ratios in the single-diagram squares, we replace $E_q-p_1-p_2$ by $-k$ in Eqs.~\eqref{eq:integral_z1_over_z2_reformed} and~\eqref{eq:integral_z2_over_z1_reformed}. The resulting angular integrals are
\begin{align} 
	I(\frac{z_1-d_1}{z_2-d_2}) &\simeq \frac{- p_2}{ 2 p_1}I(1) + \frac{ -k M^2}{2 p_1 q (E_q -p_2)} I(\frac{1}{z_2-d_2}) + \frac{p_2(p_1+k)(q^2-p_2^2)}{2 p_1(E_q-p_2)} I(\frac{1}{\abs{\vec{q}-\vec{p}_2}^2}), \\
	I(\frac{z_2-d_2}{z_1-d_1}) &\simeq \frac{-p_1}{2 p_2} I(1) + \frac{-kM^2}{ 2p_2 q (E_q-p_1)}I(\frac{1}{z_1-d_1}) + \frac{p_1 (p_2+k)(q^2-p_1^2)}{ 2p_2 (E_q-p_1)} I(\frac{1}{\abs{\vec{q}-\vec{p}_1}^2}).
\end{align}
The endpoint differences in Eq.~\eqref{def_EFG_abso}, evaluated on the $q\bar{q}$ annihilation domain, result in $E_r,F_r,G_r$ as listed in Table~\ref{tab_EFG_qqbar_anni}. With the angular logarithms above, Eqs.~\eqref{eq:rate_square_Anni_moving_sing} and~\eqref{eq:rate_square_Anni_moving_regu} are obtained.

\begin{table}[htbp]
	\centering
	\small
	\setlength{\tabcolsep}{4pt}
	\renewcommand{\arraystretch}{1.2}
	\begin{tabular}{cccc}
		\hline\hline\noalign{\smallskip}
		Regions & $E_r$ & $F_r$ & $G_r$ \\
		\noalign{\smallskip}\hline\noalign{\smallskip}
		1  
		& $-2k$  
		& $\frac{2k}{p_2^2 - k^2}$  
		& $\frac{2k}{p_1^2 - k^2}$  \\
		
		4  
		& $2(q_- - p_1)$	   
		& $\frac{2(q_- - p_1)}{(k-p_2)(q+p_1)}$  
		& $\frac{2(q_- - p_1)}{(p_1+k)(q-p_2)}$  \\
		
		5 
		& $2 (q_- - p_2)$ 
		& $\frac{2 (q_- - p_2)}{(p_2+k)(q-p_1)}$  
		& $\frac{2 (q_- - p_2)}{(k-p_1)(p_2+q)}$ \\
		
		8  
		& $-2q$      
		& $\frac{2q}{p_1^2-q^2}$    
		& $\frac{2q}{p_2^2-q^2}$   \\
		\noalign{\smallskip}\hline\hline
	\end{tabular}
	\caption{Regular momentum combinations $E_r,F_r,G_r$
		for $q\bar q$ annihilation.}

	\label{tab_EFG_qqbar_anni}
\end{table}

For the $m^2/s_1^2$ term, the collinear endpoint is now the upper bound $z_{1,u}$ (Eq.~\eqref{singularities_endpoints_qqbar_anni}) in regions 1 and 4. At $m=0$, one again has $\vec q-\vec p_1=(E_q-p_1)\hat p_2$. Now $E_q-p_1-p_2=-k$, so the numerator $|\vec q-\vec p_2|^2(\cos\beta\cos\rho-d_1) \big|_{z_2=J} = -q p_2 k(1-J^2)/p_1$. Since $H=1+m^2/[2p_2(E_q-p_1)]$, the remaining $z_2$ integral~\eqref{integral_double_pole_remaining} has the same leading term $2/[(H^2-1)(1-J^2)]$ as for gluon absorption.
The double-pole limit thus has the form of Eq.~\eqref{eq:real_double_pole_limit}. Now, $\chi_r^{(1)}=1$ for $r=1,4$ and $\chi_r^{(2)}=1$ for $r=1,5$, with each indicator vanishing elsewhere. Finally, Eq.~\eqref{eq:rate_square_Anni_moving_regu,m2} is obtained.

\subsection{Compton scattering }
\label{appendix:moving_rate_Comp}
The amplitude for Compton scattering, $q(P_1)+g(K)\to q(P_2)+\gamma^*(Q)$, is given by crossing $P_2\to-P_2$ in that of  the gluon absorption process. The propagator denominators are $u=(K-P_2)^2=(Q-P_1)^2 = 2 qp_1 (z_1-d_1)$ and $s=(P_1+K)^2=(Q+P_2)^2 = -2 qp_2 (z_2-d_2)$, where $ d_1 = \frac{ Q^2-2 E_qp_1 }{ -2 qp_1} $ and $ d_2 = \frac{ Q^2 + 2 E_qp_2 }{ 2 qp_2} >1 $. Since $s\geq M^2$, only the $u$ channel can reach a pole. The single-diagram squares and their interference are
\begin{align}\label{eq:amplitude_sqd_Comp}
	\sum|\ml M_{\rm Comp}|^2_{\rm square}
	&=8C\left[-\frac{s}{u}-\frac{u}{s}
	+m^2M^2\left(\frac1{s^2}+\frac1{u^2}\right)\right],\nonumber\\
	\sum|\ml M_{\rm Comp}|^2_{\rm cross}
	&=16C(M^2+m^2)\frac{s+u-M^2-m^2}{su}.
\end{align}
The explicit $m^2$ terms in the interference numerator vanish after angular integration in the limit $m^2\to0$. The $m^2/u^2$ term in the square contribution will be considered below.
The momentum conservation now reads $\vec q+\vec p_2=\vec p_1+\vec k$, so the counterparts of the last two triple products in Eq.~\eqref{changing_basis_1} are
\begin{align}\label{changing_basis_2}
	-\gamma(z_1,\cos\beta,\cos\rho)p_1^2 \abs{ \vec{q}+\vec{p}_2 }^2 q^2 = [\vec{p}_1\cdotp( \vec{q} + \vec{p}_2 )\times\vec{q}]^2 &= V^2,  \nonumber\\
	-\gamma(z_2,\cos\beta',\cos\rho')p_2^2 \abs{ \vec{q}-\vec{p}_1 }^2 q^2 = [\vec{p}_2\cdotp( \vec{q} - \vec{p}_1 )\times\vec{q}]^2 &= V^2, 
\end{align}
where the unprimed angles are defined by
\begin{align} \label{angular_variables_2}
	&\cos\beta = \hat{q}\cdotp\widehat{q+p_2} = \frac{\vec{q}\cdotp(\vec{q}+\vec{p}_2)}{q \abs{\vec{q}+\vec{p}_2}} = \frac{(\vec{q}+\vec{p}_2)^2 +q^2 - p_2^2}{2 q \abs{\vec{q}+\vec{p}_2}}, \nonumber\\
	&\cos\rho = \hat{p}_1\cdotp\widehat{q+p_2} = \frac{\vec{p}_1 \cdotp (\vec{q}+\vec{p}_2)}{p_1 \abs{\vec{q}+\vec{p}_2}} = \frac{(\vec{q}+\vec{p}_2)^2 + p_1^2 - k^2}{2 p_1 \abs{\vec{q}+\vec{p}_2}}.
\end{align}
The primed angles are defined by $\cos\beta'=\hat q\cdot\widehat{q-p_1}$ and $\cos\rho'=\hat p_2\cdot\widehat{q-p_1}$, with $\vec q-\vec p_1=\vec k-\vec p_2$.
Equation~\eqref{changing_basis_2} then gives three equivalent forms of the angular measure,
\begin{align} \label{angular_integral_2}
	\ud \Omega = \frac{2 \ud z_1 \ud z_2}{\sqrt{-\gamma(z_1,z_2,\cos\alpha)}} = \frac{2 p_2 \ud z_1 \ud z_2}{\abs{\vec{q}+\vec{p}_2} \sqrt{-\gamma(z_1,\cos\beta,\cos\rho)}} = \frac{2 p_1 \ud z_1 \ud z_2}{\abs{\vec{q}-\vec{p}_1} \sqrt{-\gamma(z_2,\cos\beta',\cos\rho')}}.
\end{align}
The triangle inequalities for $|\vec q-\vec p_1|$ and $|\vec q+\vec p_2|$ imply
\begin{align}
	z_{1,u/l} = \frac{ (p_2 \mp k )^2 -q^2 -p_1^2}{-2q p_1}, \qquad \ma{and} \qquad	z_{2,u/l} = \frac{ (p_1 \pm k )^2 -q^2 -p_2^2}{ 2q p_2}.
\end{align}
Determined by Eqs.~\eqref{determine_subregions} and~\eqref{determine_boundaris}, the phase space now comprises kinematic regions $2,4,6,8$ as shown in Fig.~\ref{subfig:phase_space_Comp} and Table~\ref{tab_angular_range_Comp_q}. In regions 2 and 4, the upper endpoint is $z_{1,\max}=z_{1,u}$. For small gluon mass, its displacement from the pole at $u\to0$ is
\begin{align}
 z_{1,u}-d_1 = \frac{(k-p_2) m^2}{2qp_1k}+\ml O(m^4).
 \label{eq:compton_upper_mass_shift}
\end{align}
Here $k-p_2\to E_q-p_1>0$ in the interiors of regions 2 and 4 and thus $z_{1,\min}<d_1<z_{1,u}$ at small $m$.

\begin{table}[htbp]
	\centering
	\begin{tabular}{c c c c c c c c}
		\hline\hline
		Region & $p_1$ range & $p_2$ range & $k$ range &  $z_{1,\max}$ & $z_{1,\min}$ & $z_{2,\max}$ & $z_{2,\min}$ \\
		\hline
		2 & $q_-<p_1<q_+$ & $0<p_2<p_1-q_-$ & $E_q-p_1<k<q_+$ &  $z_{1,u}$ & $z_{1,l}$ & $1$ & $-1$ \\ 
		4 & $q_-<p_1<q_+$ & $p_2>p_1-q_-$ & $k>q_+$ 
		& $z_{1,u}$ & $-1$ & $1$ & $z_{2,l}$ \\ 
		6 & $p_1>q_+$ & $p_1-q_+<p_2<p_1-q_-$ & $q_-<k<q_+$  
		& $1$ & $z_{1,l}$ & $1$ & $z_{2,l}$ \\ 
		8 & $p_1>q_+$ & $p_2>p_1-q_-$ & $k>q_+$ 
		& $1$ & $-1$ & $1$ & $-1$ \\
		\hline\hline
	\end{tabular}
	\caption{Momentum ranges and angular endpoints for Compton scattering off a quark at $m=0$, with $k=E_q-p_1+p_2$.}
	\label{tab_angular_range_Comp_q}
\end{table}

The angular integrals are evaluated analogously as those discussed in~\ref{appendix:moving_rate_Abso} and~\ref{appendix:moving_rate_Anni},
\begin{align}
	I(\frac{1}{z_1-d_1}) &\simeq \frac{-2\pi p_1}{(E_q - p_1)} \ln\abs{B_r}, \nonumber\\
	I(\frac{1}{z_2-d_2}) &\simeq \frac{2\pi p_2}{(E_q+p_2)} \ln\abs{C_r}, \nonumber\\
	I(\frac{1}{(z_1 -d_1)(z_2 -d_2)}) &\simeq \frac{4\pi p_1 p_2 q}{M^2 k} \ln \abs{A_r},
\end{align}
with $B_r,C_r,A_r$ listed in Table~\ref{tab:angular_log_arguments_Compton}. The logarithms $\ln B_r$ and $\ln A_r$ depend on regulator only in regions 2 and 4,.
For the ratios $-u/s$ and $-s/u$ in Eq.~\eqref{eq:amplitude_sqd_Comp}, we separate the single-pole terms as in gluon absorption and obtain
\begin{align}
	I(\frac{z_1-d_1}{z_2-d_2}) &\simeq \frac{p_2}{ 2 p_1}I(1) + \frac{ k M^2}{2 p_1 q (E_q + p_2)} I(\frac{1}{z_2-d_2}) + \frac{-p_2(p_1-k)(q^2-p_2^2)}{2 p_1(E_q+p_2)} I(\frac{1}{\abs{\vec{q}+\vec{p}_2}^2}), \\
	I(\frac{z_2-d_2}{z_1-d_1}) &\simeq \frac{p_1}{2 p_2} I(1) + \frac{-kM^2}{ 2p_2 q (E_q-p_1)}I(\frac{1}{z_1-d_1}) + \frac{p_1 (p_2+k)(q^2-p_1^2)}{ 2p_2 (E_q-p_1)} I(\frac{1}{\abs{\vec{q}-\vec{p}_1}^2}).
\end{align}
For the remaining regular terms, the integrals over $|\vec q-\vec p_1|$ or $|\vec q+\vec p_2|$ reduce to
\begin{align}
	I(1) &= \frac{2\pi}{q} \abs{\vec{q}+\vec{p}_2}\big|_{z_{2,\text{min}}}^{z_{2,\text{max}}} = \frac{2\pi}{q} E_r, \nonumber\\
	I(\frac{1}{\abs{\vec{q}-\vec{p}_1}^2}) &= \frac{2\pi}{q} \frac{1}{\abs{\vec{q}-\vec{p}_1}} \bigg|_{z_{1,\text{min}}}^{z_{1,\text{max}}} =\frac{2\pi}{q} F_r, \nonumber\\
	I(\frac{1}{\abs{\vec{q}+\vec{p}_2}^2}) &= \frac{2\pi}{-q} \frac{1}{\abs{\vec{q}+\vec{p}_2}} \bigg|_{z_{2,\text{min}}}^{z_{2,\text{max}}} =\frac{2\pi}{-q} G_r, 
\end{align}
with these values shown in Table~\ref{tab:EFG_Compton}. With these angular integrals, the cross term in Eq.~\eqref{eq:amplitude_sqd_Comp} contributes the rate integral in Eq.~\eqref{eq:rate_cross_Comp_moving}, while the propagator ratios contribute the integrals in Eqs.~\eqref{eq:rate_square_Comp_moving_sing} and~\eqref{eq:rate_square_Comp_moving_regu}.
\\

\begin{table}[htbp]
	\centering
	\small
	\setlength{\tabcolsep}{4pt}
	\renewcommand{\arraystretch}{1.2}
	\begin{tabular}{c c c c}
		\hline\hline
		Region & $B_r$ & $C_r$ & $A_r$ \\
		\hline\noalign{\smallskip}
		2
		& $  \frac{4p_2(E_q-p_1)}{m^2} $
		& $  \frac{q_+ q_-}{(p_2+q_+)(p_2+q_-)} $
		& $  \frac{ (4 q_+ q_-) p_2 k^2 }{ m^2(E_q-p_1) (p_2+q_-)(p_2+q_+) } $
		\\ 
		
		4
		& $ \frac{4k(E_q-p_1)(p_1-q_-)} {m^2 q_+} $
		& $ \frac{k q_-} {p_1(p_2+q_+)} $
		& $ \frac{M^2 k^2 (p_1-q_-)} {m^2 p_1 (p_2+q_+)(E_q-p_1)} $
		\\ 
		
		6
		& $ \frac{p_2 q_-}{k (p_1-q_+)} $
		& $ \frac{p_1 q_-} {k(p_2 + q_+)} $
		& $ \frac{p_1 p_2} {(p_1-q_+)(p_2+q_+)} $
		\\ 
		
		8
		& $ \frac{q_-(p_1-q_-)}{q_+(p_1-q_+)} $
		& $ \frac{q_-(p_2+q_-)} {q_+(p_2+q_+)} $
		& $ \frac{(p_1-q_-)(p_2+q_-)} {(p_1-q_+)(p_2+q_+)} $
		\\
		\noalign{\smallskip}
		\hline\hline
	\end{tabular}
	\caption{Logarithmic arguments for the angular integrals in the Compton scattering process, to leading order in $m^2$.}
	\label{tab:angular_log_arguments_Compton}
\end{table}

\begin{table}[htbp]
	\centering
	\small
	\setlength{\tabcolsep}{8pt}
	\renewcommand{\arraystretch}{1.2}
	\begin{tabular}{c c c c}
		\hline\hline
		Region & $E_r$ & $F_r$ & $G_r$ \\
		\hline\noalign{\smallskip}
		
		2
		& $ 2p_2 $
		& $ \frac{2p_2}{k^2-p_2^2} $
		& $ -\frac{2p_2}{q^2-p_2^2} $ \\ 
		
		4
		& $ 2(p_1-q_-) $
		& $ \frac{2(p_1-q_-)} {(k-p_2)(p_1+q)} $
		& $ -\frac{2(p_1-q_-)} {(q+p_2)(k-p_1)} $ \\ 
		
		6
		& $ 2(k-q_-) $
		& $ \frac{2(k-q_-)} {(p_1-q)(p_2+k)} $
		& $ -\frac{2(k-q_-)} {(q+p_2)(p_1-k)} $ \\ 
		
		8
		& $ 2q $
		& $ \frac{2q}{p_1^2-q^2} $
		& $ -\frac{2q}{p_2^2-q^2} $ \\
		\noalign{\smallskip}
		\hline\hline
	\end{tabular}
	\caption{Regular momentum combinations for Compton scattering off a quark. The definitions are $I(1)=2\pi E_r/q$, $I(1/|\vec q-\vec p_1|^2)=2\pi F_r/q$, and $I(1/|\vec q+\vec p_2|^2)=-2\pi G_r/q$.}
	\label{tab:EFG_Compton}
\end{table}

For the explicit $m^2/u^2$ term, we use the Hadamard finite part $\operatorname{FP}(u^{-2})=\operatorname{Re}(u+i0)^{-2}$. At fixed $m>0$, the ordinary integral diverges because the pole lies inside the interval, as follows from Eq.~\eqref{eq:compton_upper_mass_shift}. With the angular measure in Eq.~\eqref{angular_integral_2}, we first integrate over $z_2$ using the primed $n=0$ case of Eq.~\eqref{eq:angular_integral_1st} and obtain
\begin{align}
 m^2\operatorname{FP} I\!\left(\frac{1}{u^2}\right)
 =\frac{2\pi p_1 m^2}{(2qp_1)^2}\operatorname{FP}
 \int
 \frac{\ud z_1}{|\vec q-\vec p_1|(z_1-d_1)^2}.
\end{align}
At the upper endpoint in regions 2 and 4, $z_{1,u}\to d_1$ and $|\vec q-\vec p_1|\to E_q-p_1$ as $m\to0$. The finite-part primitive of $(z_1-d_1)^{-2}$ is $-1/(z_1-d_1)$. The lower endpoint stays separated from $d_1$, while the upper endpoint gives
\begin{align}
 \lim_{m^2\to0}m^2\operatorname{FP} I\!\left(\frac{1}{u^2}\right)
 =-\frac{2\pi p_1}{(2qp_1)^2 (E_q-p_1)}
 \lim_{m^2\to0}\frac{m^2}{z_{1,u}-d_1}
 =-\frac{\pi k}{q(E_q-p_1)^2},
\end{align}
with $r=2, 4$.
The $m^2/u^2$ contribution vanishes in regions 6 and 8. Since $s=(Q+P_2)^2\geq M^2$, $m^2 I(1/s^2)$ vanishes in all four regions. These limits give the finite-part contribution in Eq.~\eqref{eq:rate_square_Comp_moving_regu,m2}.

\subsection{Vacuum part of gluon absorption}
\label{appendix:moving_rate_Vacuum}
Here we present the details of extracting the vacuum part of the gluon absorption process as discussed in Sec.~\ref{subsec:sum_real_vacuum}.
For $x=1-s_1/M^2$, $y=1-s_2/M^2$, and $\beta=m^2/M^2$, the three-body measure in the dilepton rest frame is $\ud\Phi_3=[M^2/(128\pi^3)]\,\ud x\,\ud y\,\ud\Omega_1^*/(4\pi)$~\cite{Schwartz:2014sze}. In this frame, $Q^{*\mu}=(M,\vec 0)$ and the medium four-velocity is $u^{*\mu} = (\frac{E_q}{M},0,0,\frac{-q}{M} )$. From the definition $s_1=(Q-P_1)^2=M^2-2Q\cdotp P_1$, one obtains $P_1^{*0}=Mx/2$ and thereby $P_1 \cdotp u = P_1^*\cdotp u^* = \frac{x}{2} (E_q + q\cos\theta)$, where $\theta$ is the polar angle of $\vec p_1^*$.
The detailed-balance relation in Eq.~\eqref{eq:thermal_dist_3-1_detailed_balance} can be generalized to
\begin{align} \label{detailed_balance_relation_Q_rest}
	n_F(P_1\cdotp u) n_F(P_2\cdotp u) n_B(K \cdotp u) = n_F(P_1\cdotp u) n_F((Q-P_1)\cdotp u) \left[ 1 + n_B(K\cdotp u) - n_F(P_2\cdotp u)\right].
\end{align} 
Taking the constant ``1'' in the square bracket in Eq.~\eqref{detailed_balance_relation_Q_rest}, the angular average of the remaining product of two Fermi distributions is
\begin{align}
	W(x) &= \int\frac{\ud \Omega_1^*}{4\pi} n_F(P_1\cdot u) n_F((Q-P_1)\cdot u) \nonumber\\
	&= \frac12 \int_{-1}^{1} \ud z\, n_F(\frac x2(E_q+qz)) n_F(E_q - \frac x2(E_q+qz)) \nonumber\\
	&= \frac{1}{xq} \int_{xq_-}^{xq_+} \ud p_1 \, n_F(p_1) n_F(E_q-p_1),
\end{align}
where $z=\cos\theta$ and the integration variable in the last line is replaced by $p_1 = \frac x2 (E_q+qz)$.

We move on to evaluate the vacuum rate of gluon absorption in Eq.~\eqref{eq:rate_abso_vac} with $H_1$ defined in Eq.~\eqref{eq:amplitude_sqd_Abso}. First the integration over $y$ reads
\begin{align} \label{eq:dy_H1}
	&\int \ud y H_1 = \int_{1-x-\beta}^{1-\beta/(1-x)} \ud y \left[ \frac{1-y}{1-x} +  \frac {2(1+\beta)} {(1-x) (2-x-y) } - \frac{2}{1-x} -\frac{\beta}{(1-x)^2} \right] \nonumber\\
	=& \frac{(x+\beta)^2 - \frac{\beta^2}{(1-x)^2}}{2 (1-x)} - \left[\frac{2}{1-x} + \frac{\beta}{(1-x)^2} \right] \left( x+\beta - \frac{\beta}{1-x} \right) + \frac{2(1+\beta)}{1-x} \ln\frac{(1+\beta) (1-x)}{(1-x)^2 + \beta}.
\end{align}
We write $W(x)\equiv W(1)+ [W(x)-W(1)]$. Since $W(1)$ is independent of $x$, its contribution involves the integral
\begin{align}\label{eq:abso_vac_kernel_integral}
	\int_0^{1-\beta}\ud x\, \int_{1-x-\beta}^{1-\beta/(1-x)} \ud y H_1 
	=\frac12\left[\ln^2\beta+3\ln\beta+5-\frac{\pi^2}{3}\right],\qquad \beta\to0.
\end{align}
Thus Eq.~\eqref{eq:rate_abso_vac_1} is obtained. For the term proportional to $W(x)-W(1)$, the limit of Eq.~\eqref{eq:dy_H1} at fixed $x<1$ is
\begin{align}
	\int \ud y H_1 = \frac 12 \left[ \frac{4}{1-x} \ln\frac{1}{1-x} +3-x -\frac{3}{1-x} \right],
\end{align}
which yields Eq.~\eqref{eq:rate_abso_vac_2}. Since $W(x)-W(1)=\ml O(1-x)$ near $x=1$, the integrand in Eq.~\eqref{eq:rate_abso_vac_2} is at most logarithmically singular and is integrable.

\subsection{Thermal part of real processes}
\label{appendix:moving_rate_real_thermal}

Starting from Eq.~\eqref{eq:rate_3to1_thermal} in Sec.~\ref{subsec:sum_real_thermal}, we evaluate the thermal part of the production rate from the gluon absorption. Let $I$ denote the angular integral for the physical process and kinematic region under consideration, as in Appendix~\ref{appendix:moving_rate_Abso}. Equation~\eqref{eq:rate_3to1_thermal} becomes
\begin{align} \label{eq_appen:rate_3to1_thermal}
	R_{\rm Abso}^{T} &= 16 C \int \ud\Phi_3 \left\{ n_F(p_1)n_F(E_q-p_1)  [n_B(k) -n_F(p_2)] H_1\right\}, \nonumber\\
	&=\frac{A}{2\pi}\sum_{r=1}^{8}\int_{\ml D_r}\ud p_1\,\ud p_2\,
	 n_F(p_1)n_F(E_q-p_1)  [n_B(k) -n_F(p_2)]\,I(H_1).
\end{align}
For $q\bar{q}$ annihilation, the thermal weight satisfies
\begin{align}
 F_{\rm Anni} &= n_F(p_1)n_F(E_q-p_1)[n_B(k)+n_F(p_2)] \nonumber\\
 &= n_F(p_2)n_F(E_q-p_2)[n_B(k)+n_F(p_1)].
\end{align} 
Here $k=p_1+p_2-E_q$ in the massless limit. As in Eq.~\eqref{eq:amplitude_sqd_Abso}, the squared amplitude also can be written as $8C(H_1+H_2)$. The two terms contribute equally after exchanging $p_1$ and $p_2$ in the integrated $H_2$ term, so the full rate integral for $q\bar{q}$ annihilation is
\begin{align}  \label{eq_appen:rate_qqbar_anni}
 R_{\rm Anni}
 &=\frac{A}{2\pi}\sum_{r\in\{1,4,5,8\}}\int_{\ml D_r}\ud p_1\,\ud p_2\,
 n_F(p_1)n_F(E_q-p_1)[n_B(k)+n_F(p_2)] \,I(H_1),
\end{align}
where $H_1$ follows by crossing $K\to-K$ in that of the gluon absorption.

The angular integrals of the propagator ratio and the explicit double pole in $H_1$ (Eq.~\eqref{eq:amplitude_sqd_Abso}) have already been investigated in~\ref{appendix:moving_rate_Abso} and~\ref{appendix:moving_rate_Anni}. For the interference term $s_3/[s_1(s_1+s_2)] \simeq M^2/[s_1(s_1+s_2)] - 1/s_1$, we have already obtained the single-pole integral $I(1/s_1)\propto\ln|B_r|$ and we need to compute the angular integral of $1/[s_1(s_1+s_2)]$.
By noting $s_1+s_2=2qp_2[z_2-(d_2-s_1/(2qp_2))]$ and using the third measure of Eq.~\eqref{angular_integral} and the primed $n=1$ case of Eq.~\eqref{eq:angular_integral_1st} to integrate over $z_2$, we obtain
\begin{align} \label{eq_appen:rate_3to1_thermal_angular_integral}
	I \left(\frac{1}{s_1(s_1+s_2)}\right) =\frac{\lambda_2\pi p_1}{q p_2}
	\int \frac{\ud z_1}{s_1\,|\vec q-\vec p_1|\,\sqrt{\gamma(d_2-s_1/(2qp_2),\cos\beta',\cos\rho')}},
\end{align}
where $\lambda_2=\ma{sgn}(s_1+s_2) =\ma{sgn} (s_1)$ is positive for gluon absorption and negative for $q\bar q$ annihilation. At $m=0$, the radicand satisfies
\begin{align}
	(2q p_2)^2 |\vec q-\vec p_1|^2
	\gamma\!\left(d_2-\frac{s_1}{2qp_2},\cos\beta',\cos\rho'\right)
	&\bigg|_{m=0}=s_1^2\bigl[y^2+4p_1p_2-M^2\bigr],
\end{align}
where $y(s_1)=M^2k/s_1+\lambda_2(p_2-p_1)$. Changing the integration variable from $s_1$ to $y$, while retaining the regulator in the collinear endpoints (Eqs.~\eqref{singularities_endpoints} and~\eqref{singularities_endpoints_qqbar_anni}), we obtain
\begin{align}
 I\left(\frac{1}{s_1(s_1+s_2)}\right) &\simeq \frac{\pi}{qM^2 k}\, \left.\ln\left|\frac{y+\sqrt{y^2+4p_1p_2-M^2}}{M}\right|
 \right|_{y(s_{1,\max})}^{y(s_{1,\min})}\nonumber\\
 &=\frac{\pi}{qM^2 k}\,\ln|D_r|, 
 \label{eq:single_leg_D_endpoints}
\end{align}
where $s_{1,\min/\max}=2qp_1(z_{1,\min/\max}-d_1)$. 
The values of the logarithmic arguments $D_r$ are listed in Table~\ref{tab:thermal_single_leg_D}.

As a check, since $1/[s_1(s_1+s_2)]+1/[s_2(s_1+s_2)]=1/(s_1s_2)$, the sum of $\ln|D_r|$ and the logarithm for the exchanged momenta ($p_1\leftrightarrow p_2$) in the reflected region ($2\leftrightarrow7$ and $4\leftrightarrow5$ for gluon absorption, $4\leftrightarrow5$ for $q\bar{q}$ annihilation) equals the full $\ln|A_r|$ as presented in Tables~\ref{tab:angular_log_arguments_3to1} and~\ref{tab:angular_log_arguments_qqbar_anni}. In Eqs.~\eqref{eq_appen:rate_3to1_thermal} and~\eqref{eq_appen:rate_qqbar_anni}, we have already included the exchanged leg in the overall factor of two. For Compton scattering, we use the full production rate presented in Sec.~\ref{subsec:Comp_scattering}.

\begin{table}[htbp]
 \centering
 \small
 \begin{tabular}{c c c}
 \hline\hline
 Region & $D_r$ for gluon absorption & $ D_r$ for $q\bar q$ annihilation\\
 \hline
 1 & $\frac{M^2 k^2}{m^2 p_2(E_q-p_1)}$ & $\frac{M^2 k^2}{m^2p_2(E_q-p_1)}$\\
 2 & $\frac{M^2 p_2 k^2}{m^2 (E_q-p_1)(q_+q_{-} - p_1p_2)}$ & ---\\
 3 & $\frac{M^2 k^2}{m^2(E_q-p_1)(q_+-p_1)}$ & ---\\
 4 & $\frac{M^2 k^2(q_+-p_1)}{m^2(E_q-p_1)(q_+q_--p_1p_2)}$
   & $\frac{M^2 k^2(p_1-q_-)}{m^2(E_q-p_1)(p_1p_2-q_+q_-)}$\\
 5 & $\frac{q_+q_--p_1p_2}{p_2(q_--p_1)}$
   & $\frac{p_1p_2-q_+q_-}{p_2(p_1-q_+)}$\\
 6 & $\frac{p_2}{q_--p_1}$ & ---\\
 7 & $\frac{q_+q_--p_1p_2}{(q_--p_1)(q_+-p_1)}$ & ---\\
 8 & $\frac{q_+-p_1}{q_--p_1}$ & $\frac{p_1-q_-}{p_1-q_+}$\\
 \hline\hline
 \end{tabular}
 \caption{Logarithmic arguments $D_r$ for the $H_1$ interference term. Here $k=E_q-p_1-p_2$ for gluon absorption and $k=p_1+p_2-E_q$ for $q\bar{q}$ annihilation.}
 \label{tab:thermal_single_leg_D}
\end{table}

For numerical integration we separate the mass logarithm at the reference scale $M$. For $X_r=D_r,B_r$, define
\begin{align}
	\ln|\widehat X_r|=\lim_{m\to0}
	\left[\ln|X_r|-\chi_r^{(1)}\ln\frac{M^2}{m^2}\right].
	\label{eq:single_leg_finite_logs}
\end{align}
Here $\chi_r^{(1)}=1$ in regions $1,2,3,4$ for gluon absorption and regions $1,4$ for $q\bar{q}$ annihilation, and vanishes elsewhere. In Sec.~\ref{subsec:Cancellation_thermal}, we combine the infrared logarithms of the real processes with those of the virtual corrections and demonstrate the cancellation of thermal IR singularities. After the subtraction in Eq.~\eqref{eq:single_leg_finite_logs}, the finite part of the angular integral of $H_1$ is
\begin{align}
 \left.\frac{q}{\pi}I(H_1)\right|_{\rm finite}
 &=2M^2\left[\frac{\ln|\widehat D_r|}{k}
       \mp\frac{\ln|\widehat B_r|}{E_q-p_1}\right]\nonumber\\
 &\quad+E_r+\frac{(p_2\mp k)(q^2-p_1^2)}{E_q-p_1}F_r
 +\frac{M^2 k}{(E_q-p_1)^2}\bigl[\ln|\widehat B_r|-\chi_r^{(1)}\bigr],
 \label{eq:thermal_single_leg_finite_kernel}
\end{align}
where the upper and lower signs apply to gluon absorption and $q\bar q$ annihilation, respectively. When $(q/\pi)I(H_1)$ is used in Eqs.~\eqref{eq_appen:rate_3to1_thermal} and~\eqref{eq_appen:rate_qqbar_anni}, the prefactor of the rate is given by $A/(2q)$.

\section{Derivations of NLO virtual corrections}
In~\ref{appendix:moving_rate_Vert_gluon} and \ref{appendix:moving_rate_Vert_quark}, we present the relevant angular integrals for the thermal part of the vertex corrections. In~\ref{appendix:moving_rate_SE} we calculate the thermal part of self-energy corrections. The vacuum terms are evaluated in the dimensional regularization scheme $(D=4-2\epsilon)$ and presented in \ref{appendix:virtual_vacuum}.

\subsection{Vertex correction from cutting the gluon propagator}
\label{appendix:moving_rate_Vert_gluon}
The interference term $\sum\ml M_{\ma{Vert},g}\mlo^*$ in Eq.~\eqref{eq:amplitude_vert_g} can be written as
 \begin{align} \label{eq:amplitude_vert_g_reformed}
 	\sum \ml{M}_{\ma{Vert},g}\mlo^* &\simeq 8C \left[ \frac{M^4}{(P_1+K)^2 (P_2-K)^2} - \frac{M^2}{(P_1+K)^2} \right. \nonumber\\
	&\hspace{2.2cm}\left. - \frac{M^2}{(P_2-K)^2} +1 \right] + (K\to-K),
 \end{align}
where the $\ml O(m^2)$ terms in the numerator whose contributions vanish as $m\to0$ have been omitted. For the first square-bracket part in Eq.~\eqref{eq:amplitude_vert_g_reformed}, we define $z_i=\hat p_i\cdot\hat k$ for $i=1,2$ and the denominators are then
\begin{align}
	(P_1+K)^2 &= 2P_1\cdotp K+m^2 = -2 p_1 k(z_1-d_1)\nonumber\\
	(P_2-K)^2 &= -2P_2\cdotp K+m^2 = 2 p_2 k (z_2-d_2),
\end{align}
where $d_1=(2p_1E_k+m^2)/(2p_1k)$ and $d_2=(2p_2E_k-m^2)/(2p_2k)$. In these variables the solid-angle measure in Eq.~\eqref{eq:rate_vert_g_T} becomes
\begin{align}
	\ud \Omega_{k} = \ud\cos\theta_k \ud\phi_k = \frac{2 \ud z_1 \ud z_2}{\sqrt{-\gamma(z_1,z_2,\cos\alpha)}},
\end{align}
with $\gamma(x,y,z) =x^2+y^2+z^2-2xyz-1$ and $\cos\alpha = \hat{p}_1\cdotp\hat{p}_2 = 1-\frac{M^2}{2p_1 p_2}$.
As in Appendix~\ref{appendix:moving_rate_Abso}, write $I(f)=\int\ud\Omega_k\,f$. With $\vec p_i$ as the polar axis, $I(1/(z_i-d_i))=2\pi\ln|(d_i-1)/(d_i+1)|$. For fixed $k>0$ away from $k=p_2$, the leading small-$m$ terms are
\begin{align}
	I(\frac{1}{z_1-d_1}) &\simeq -2\pi \ln \abs*{\frac{4 k^2 p_1 }{ m^2(p_1+k) }} \nonumber\\
	I(\frac{1}{z_2 - d_2}) &\simeq -2\pi \ln \abs*{\frac{4k^2p_2}{m^2(p_2 - k)}} .
\end{align}
For the product of the propagators, first take $d_1,d_2>1$ and combine the denominators with a Feynman parameter $x$. The polar axis can then be chosen along $x\hat p_1+(1-x)\hat p_2$. Integrating over the solid angle and setting $t=x/(1-x)$, we obtain 
\begin{align}
	I(\frac{1}{(z_1-d_1)(z_2-d_2)})
	&=4\pi\int_0^\infty\frac{\ud t}{(d_1^2-1)t^2+2(d_1d_2-\cos\alpha)t+d_2^2-1} \nonumber\\
	&=\frac{2\pi}{\sqrt{\gamma(d_1,d_2,\cos\alpha)}}\,
	\ln\abs*{\frac{d_1d_2-\cos\alpha+\sqrt{\gamma(d_1,d_2,\cos\alpha)}}{d_1d_2-\cos\alpha-\sqrt{\gamma(d_1,d_2,\cos\alpha)}}}.
\end{align}
When $-1<d_2<1$, the absolute value in the logarithm specifies the real part obtained by continuation in $d_2$, corresponding to the angular principal value. At fixed $k>0$ away from $k=p_2$, the small-$m$ expansion yields
\begin{align} \label{eq:angular_integral_vertex_z1z2}
	I(\frac{1}{(z_1-d_1)(z_2-d_2)}) \simeq \frac{4\pi p_1 p_2}{M^2} \ln\abs*{ \frac{M^4 k^4}{ m^4 p_1 p_2 (p_1+k) (k-p_2)}}.
\end{align}

Inserting the single- and double-propagator angular integrals into Eq.~\eqref{eq:rate_vert_g_T} and including the $K\to-K$ term, we obtain Eqs.~\eqref{eq:rate_vert_g_moving_sing} and~\eqref{eq:rate_vert_g_moving_regu}. For the latter, we have used the symmetry $p_1\leftrightarrow E_q-p_1$.

\subsection{Vertex correction from cutting the quark propagator}
\label{appendix:moving_rate_Vert_quark}

For cutting quark propagator with $K^2=0$, we display the $(K\to-K)$ component of Eq.~\eqref{eq:amplitude_vert_q} first, so its two denominators involve $(P_1+K)^2-m^2$ and $(Q+K)^2$. Using $P_2=Q-P_1$ and $P_1\cdot Q=M^2/2$, the amplitude interference $\sum \ml{M}_{\ma{Vert},q}\mlo^*$ is expressed as
\begin{align} \label{eq:amplitude_vert_q_reformed}
	&\sum \ml{M}_{\ma{Vert},q}\mlo^* \nonumber\\
	\simeq&-8C\left[ -\frac{2P_1\cdotp K-m^2}{2K\cdotp Q+M^2 } +1 - \frac{2 M^2}{2K\cdotp Q+M^2} \right. \nonumber\\
	&\hspace{1.2cm}\left. + \frac{M^2}{2P_1\cdotp K-m^2} -\frac{ M^4}{(2P_1\cdotp K-m^2)(2K\cdotp Q+M^2)} \right] \nonumber\\
	&+ ( K\to -K ),
\end{align}
where we have omitted $\ml O(m^2)$ terms in the numerator that vanish in the massless limit.
With $z=\hat p_1\cdot\hat k$ and $z'=\hat q\cdot\hat k$, the two denominators are
\begin{align}
	&(P_1 + K)^2 - m^2 = 2P_1\cdotp K-m^2 = -2p_1k(z-d),\nonumber\\
	&(K+Q)^2 = 2K\cdotp Q +M^2 = -2qk(z'-d'),
\end{align}
where $d=\frac{2p_1k-m^2}{2p_1k}$ and $d'=\frac{M^2 + 2E_qk}{2qk}$.
The on-shell condition $(Q-P_1)^2=0$ fixes the angle, i.e., $\cos\theta_1=\hat p_1\cdot\hat q=(2E_qp_1-M^2)/(2qp_1)$.
The angular measure in Eq.~\eqref{eq:rate_vert_q_T} is $\ud\Omega_k=2\,\ud z\,\ud z'/\sqrt{-\gamma(z,z',\cos\theta_1)}$.
At fixed $z'$, the azimuthal average of $z$ about $\vec q$ is $z'\cos\theta_1$. Thus $I((z-d)/(z'-d'))=4\pi\cos\theta_1+(d'\cos\theta_1-d)I(1/(z'-d'))$. For the product of the propagators, we use the Feynman parameterization of Appendix~\ref{appendix:moving_rate_Vert_gluon} with axes $\hat p_1,\hat q$. The resulting angular integrals for the displayed amplitude interference~\eqref{eq:amplitude_vert_q_reformed} are
\begin{align}
	I(\frac{z-d}{z'-d'})
	&\simeq 2\pi \left[ 2\cos\theta_1 - (d'\cos\theta_1 -1) \ln\abs*{\frac{(E_q+q) (E_q+2 k-q)}{(E_q-q) (E_q+2 k+q)}}\right], 
	\nonumber
	\\
	I( \frac{1}{z'-d'} )
	&=-2\pi\ln\abs*{\frac{(E_q+q) (E_q+2 k-q)}{(E_q-q) (E_q+2 k+q)}}, 
	\nonumber 
	\\
	I (\frac{1}{z-d})
	&\simeq -2\pi\ln\abs*{\frac{4p_1k}{m^2}}, 
	\nonumber
	\\
	I(\frac{1}{(z-d)(z'-d')}) 
	&\simeq \frac{-4\pi q p_1 k}{(k+p_1)M^2} \ln \abs*{\frac{m^2 p_1 (E_q+2 k-q) (E_q+2 k+q)}{4 M^2 k (k+p_1)^2}}. 
	\label{vertex_q_integrals}
\end{align}

Inserting the angular integrals for Eq.~\eqref{eq:amplitude_vert_q_reformed} into the rate in Eq.~\eqref{eq:rate_vert_q_T} and including the $K\to-K$ component, the IR singular and regular parts are obtained and shown in Eqs.~\eqref{eq:rate_vert_q_moving_sing} and \eqref{eq:rate_vert_q_moving_regu}, respectively. For $q_-<p_1<q_+$, the singular part of the $(K\to-K)$ term is odd in $k-p_1$ near $k=p_1$. The principal value in Eq.~\eqref{eq:rate_vert_q_moving_sing} applies to the full $k$ integrand, including the logarithm.

\subsection{Self-energy corrections}
\label{appendix:moving_rate_SE}
Here we derive the thermal self-energy corrections, starting with cutting the gluon propagator in Eq.~\eqref{eq:rate_SE_g}.
Three-momentum conservation fixes $\vec p_2=\vec q-\vec p_1$ and $p_2=|\vec q-\vec p_1|=\sqrt{q^2+p_1^2-2qp_1\cos\theta_1}$. We keep $p_1^0$ independent of $p_1$ until the derivative has acted and, in particular, $P_1$ is kept off shell in the function $f_g$ defined in Eq.~\eqref{eq:amplitude_SE_g}.
Since $p_1^0>0$, $-\delta'[(p_1^0)^2-p_1^2]=-(2p_1^0)^{-1}\partial_{p_1^0}\delta[(p_1^0)^2-p_1^2]$ and $\delta[(p_1^0)^2-p_1^2]=\delta(p_1^0-p_1)/(2p_1)$.
With the help of these identities, the rate integral can be written as
\begin{align} \label{eq:simplification_rate_SE_g}
	R_{\ma{SE},g}^T =& \frac{1}{16 (2\pi)^4} \int \frac{\ud k \ud\Omega_{k} k^2}{E_k} n_B(E_k) \int \ud p_1 \ud\cos\theta_1 \nonumber\\ &\times\int \ud p_1^0 \left( -\frac{\ud}{\ud p_1^0} \delta(p_1^0 - p_1) \right) \frac{p_1 f_g(p_1^0,\vec{p}_1) }{p_1^0 \abs*{\vec{q}-\vec{p}_1}} n_F(p_1^0) n_F(\abs*{\vec{q}-\vec{p}_1})  \delta(p_1^0 + \abs*{\vec{q}-\vec{p}_1} - E_q).
\end{align}
Writing $\mathcal A(p_1^0,\vec p_1)=p_1 f_g(p_1^0,\vec p_1)n_F(p_1^0)n_F(p_2)/(p_1^0p_2)$ and $\chi=p_1^0+p_2-E_q$, the integration by parts in $p_1^0$ at fixed $\vec p_1$ differentiates both $\mathcal A$ and the energy-conserving $\delta$-function,
\begin{align} \label{eq:simplification2_rate_SE_g}
	&\int \ud p_1^0  \delta(p_1^0 - p_1) \frac{\ud}{\ud p_1^0} \left[ \mathcal A(p_1^0,\vec{p}_1)  \delta(\chi) \right]\nonumber\\
	=& \left[  \delta(\chi)  \frac{\ud}{\ud p_1^0} \mathcal A(p_1^0,\vec{p}_1) \right]_{p_1^0=p_1} + \int \ud p_1^0 \delta(p_1^0 - p_1) \mathcal A(p_1^0,\vec{p}_1) \delta'(\chi) \nonumber\\
	=&\left[  \delta(\chi)  \frac{\ud}{\ud p_1^0} \mathcal A(p_1^0,\vec{p}_1) \right]_{p_1^0=p_1} + \left[ \mathcal A(p_1^0, \vec{p}_1) \frac{- p_2}{q p_1}\frac{\ud}{\ud \cos\theta_1} \delta(\chi) \right]_{p_1^0=p_1}.
\end{align}
A similar treatment was reported in Ref.~\cite{Altherr:1989yn}.
In the last line we used $z_1=\cos\theta_1$ and $\partial\chi/\partial z_1=-qp_1/p_2$ to convert $\delta'(\chi)$ into an angular derivative.
The integral over $z_1$ of the first term of Eq.~\eqref{eq:simplification2_rate_SE_g} reads
\begin{align} \label{eq:SE_moving_1st_deri}
	\int \ud z_1 \left[  \delta (\chi)  \frac{\ud}{\ud p_1^0} \mathcal A(p_1^0,\vec{p}_1) \right]_{p_1^0=p_1} = \frac{E_q-p_1}{q p_1} \left[   \frac{\ud}{\ud p_1^0} \mathcal A(p_1^0,\vec{p}_1) \right]_{p_1^0=p_1, \, p_2 = E_q-p_1},
\end{align}
where the root is $z_1=(2E_qp_1-M^2)/(2qp_1)$. For the second term of Eq.~\eqref{eq:simplification2_rate_SE_g}, the integration by parts over $z_1$ gives
\begin{align}  \label{eq:SE_moving_2nd_deri}
	&\int \ud z_1  \left[ \mathcal A(p_1, \vec{p}_1) \frac{- p_2}{q p_1}\frac{\ud}{\ud z_1} \delta(\chi_{p_1^0=p_1}) \right] \nonumber\\
	=& \left[  \mathcal A(p_1, \vec{p}_1) \frac{- p_2}{q p_1}  \delta(\chi_{p_1^0=p_1})  \right]_{z_1=-1}^{z_1=1} + \frac{E_q-p_1}{q p_1} \left[ \frac{\ud}{\ud z_1} \left(\mathcal A(p_1, \vec{p}_1) \frac{p_2}{q p_1}  \right)  \right]_{ p_2 = \abs*{\vec{q}-\vec{p}_1} = E_q-p_1}.
\end{align}
The first term on the last line of Eq.~\eqref{eq:SE_moving_2nd_deri} retains the two endpoints, $z_1=\pm1$ at $p_1=q_\pm$. Inserting $f_g$ of Eq.~\eqref{eq:amplitude_SE_g} into Eq.~\eqref{eq:SE_moving_1st_deri}, the term containing the collinear logarithm takes the form
\begin{align} \label{eq_Appen:SE_moving_sing}
	R_{\ma{SE},g}^{T,\ma{sing}} &=\frac{A}{2 \pi} \int_{q_-}^{q_+} \ud p_1 \int_{m}^{\infty}  k\, \ud E_k\, \ud\Omega_{k}\, n_B(E_k) \nonumber\\
	&\times \frac{n_F(p_1)n_F(E_q-p_1)}{q}\left[\frac{-2K\cdot Q}{2P_1\cdot K+m^2}+(K\to-K)\right],
\end{align}
where we have included the equal contribution from the antiquark leg.
Similar to the angular integration performed in~\ref{appendix:moving_rate_Vert_gluon} and~\ref{appendix:moving_rate_Vert_quark}, we obtain
\begin{align}
	\int \ud\Omega_k\,\frac{-2K\cdot Q}{2P_1\cdot K+m^2}
	&\simeq -\frac{2\pi q}{p_1}\left[2\cos\theta_1+\frac{M^2}{2p_1q}\ln\abs*{\frac{4k^2p_1}{m^2(p_1+k)}}\right].
\end{align}
Adding the $K\to-K$ term and using the on-shell value of $\cos\theta_1$, we obtain Eq.~\eqref{eq:SE_g_moving_sing}.

Combining the remaining terms of Eq.~\eqref{eq:SE_moving_1st_deri} with Eq.~\eqref{eq:SE_moving_2nd_deri}, we obtain the regular contribution
\begin{align} \label{eq_Appen:SE_moving_regu}
	R_{\ma{SE},g}^{T,\ma{reg}} = 2A &\int_{q_-}^{q_+} \ud p_1 \int_{0}^{\infty}  k \,\ud k\,n_B(k)  \nonumber\\
	\times& \left\{\frac{M^2}{2 q} \frac{\ud}{\ud p_1} \left[ \frac{1}{p_1} n_F(p_1) n_F(E_q-p_1) \right] +\frac{M^2}{2 p_1^2 q } n_F(p_1)  n_F(E_q-p_1) \right\},
\end{align}
where we have also included the contribution from the antiquark self-energy correction.

For the quark cut, we carry out the same procedure and obtain the singular term in Eq.~\eqref{eq:SE_q_moving_sing}. The regular term follows from Eq.~\eqref{eq_Appen:SE_moving_regu} by replacing $n_B(k)$ with $ n_F(k)$. Equation~\eqref{eq:SE_g+q_moving_regu} is the sum of the two regular terms.

\subsection{Vacuum part of virtual corrections}
\label{appendix:virtual_vacuum}
Here we spell out the details of how the UV divergences in the vacuum part of virtual corrections are manifested and regularized in the dimensional regularization scheme. 

First for the vertex correction the pertinent integrals have been defined in Eqs.~\eqref{I_triangle}--\eqref{I_bubble_12}, whose integration measure is now written as $\mu^{2\epsilon} \ud^D K/(2\pi)^D$, with $D=4-2\epsilon$ and $\bar{\mu}^2 = 4\pi\mu^2 e^{-\gamma_E}$ in the dimensional regularization scheme. To evaluate Eq.~\eqref{I_triangle}, we first write its integrand in terms of a Feynman parameterization
\begin{align}
	\frac{1}{D_0 D_1 D_2} = 2\int_{0}^{1} \ud x\ud y\ud z\frac{\delta(1-x-y-z)} {(xD_0 + y D_1 +zD_2)^3	},
\end{align}
where $( xD_0 + y D_1 +zD_2 ) = (K + y P_1 - zP_2)^2 - (xm^2 - yz M^2)$. Then with the help of the standard loop integral~\cite{Schwartz:2014sze}
\begin{align} \label{eq:Dimen_Regula_formula}
	\mu^{2\epsilon} \int\frac{\ud^D\ell}{(2\pi)^D} \frac1{(\ell^2-\Delta+i0 )^n}
	= \frac{i(-1)^n}{(4\pi)^{2-\epsilon}} \left( \frac{ \bar\mu^{2} e^{\gamma_E} }{4\pi}  \right)^{\epsilon}
	\frac{\Gamma(n-2+\epsilon)}{\Gamma(n)} (\Delta-i0)^{2-n-\epsilon},
\end{align}
Eq.~\eqref{I_triangle} is re-written as
\begin{align}
	I_{012} &= \frac{ \bar\mu^{2\epsilon} e^{\gamma_E\epsilon}}{8 \pi^2} \Gamma(1+\epsilon) \ma{Re} \int_{0}^{1}\ud x\ud y\ud z \delta(1-x-y-z) (x m^2 - yz M^2 -i0)^{-1-\epsilon} \nonumber\\
	&= \frac{ \bar\mu^{2\epsilon} e^{\gamma_E\epsilon} }{8 \pi^2} \Gamma(1+\epsilon) \ma{Re} \int_{0}^{1}\ud y \int_{0}^{1-y} \ud z \left[ (1-y)m^2 - (m^2+yM^2)z - i0 \right]^{-1-\epsilon} \nonumber\\
	&= \frac{ \bar\mu^{2\epsilon} e^{\gamma_E\epsilon} }{8 \pi^2} \Gamma(1+\epsilon) \ma{Re} \int_{0}^{1}\ud y \frac{ [-M^2y(1-y)-i0]^{-\epsilon} -[m^2(1-y)-i0]^{-\epsilon} }{\epsilon(m^2+yM^2)}.
\end{align}
For $a>0$, we use $(a-i0)^{-\epsilon}=a^{-\epsilon}$, $(-a-i0)^{-\epsilon}=a^{-\epsilon}e^{i\pi\epsilon}$ and $a^\epsilon=1+\epsilon\ln a+\ml O(\epsilon^2)$.
The two terms in the numerator coincide at $\epsilon=0$, so the apparent $1/\epsilon$ pole cancels. Integrating over $y$, we obtain
\begin{align}
	I_{012} &=\frac1{8\pi^2M^2}
	\left[
	\ln \beta\ln\frac{1+\beta}{\beta}
	-\operatorname{Li}_2\left(-\frac1\beta\right)
	\right]+ \ml O(\epsilon) \nonumber\\
	&=\frac1{8\pi^2M^2}
	\left[
	-\frac12\ln^2\beta+\frac{\pi^2}{6}
	+\ln \beta\ln(1+\beta)+\operatorname{Li}_2(-\beta)
	\right]+\ml O(\epsilon),
\end{align}
where $\beta=m^2/M^2$ and we have reproduced the double logarithmic IR divergence. The last two terms vanish in the limit $\beta\to0$, which yields Eq.~\eqref{eq:master_triangle_vac_UV}.

Similarly the integrand of Eq.~\eqref{I_bubble} is Feynman parameterized as
\begin{align}
	\frac{1}{D_0 D_1} = \int_{0}^{1} \ud x \frac 1  { [ x D_0 + (1-x) D_1 ]^2	},
\end{align}
where $(xD_0 + (1-x) D_1 ) = [K+(1-x)P_1]^2-xm^2$. Using Eq.~\eqref{eq:Dimen_Regula_formula}, we obtain
\begin{align}
	I_{01} &= -\frac{1}{8\pi^2} e^{\gamma_E\epsilon} \bar\mu^{2\epsilon}\Gamma(\epsilon)
	\ma{Re} \int_0^1dx\,(xm^2-i0)^{-\epsilon} \nonumber\\
	&= -\frac1{8\pi^2}
	e^{\gamma_E\epsilon}
	\frac{\Gamma(\epsilon)}{1-\epsilon}
	\left(\frac{\bar\mu^2}{m^2}\right)^\epsilon \nonumber\\
	&= -\frac1{8\pi^2} \left[ \frac{1}{\epsilon} + \ln \frac{\bar{\mu}^2} {m^2} +1\right] + \ml O(\epsilon),
\end{align}
where we have used $e^{\gamma_E\epsilon} \Gamma(\epsilon)= \frac1\epsilon + \ml O(\epsilon)$, $\frac{1}{1-\epsilon} = 1+\epsilon+\ml O(\epsilon^2)$ and $\left( \frac{ \bar\mu^2}{ m^2}\right)^\epsilon = 1+\epsilon \ln \frac{ \bar\mu^2}{m^2} +\ml O(\epsilon^2)$.
 
To evaluate Eq.~\eqref{I_bubble_12}, we replace the integration variable by $L=P_1+K$ and thus the denominator becomes $(L^2+i0)((Q-L)^2+i0)$.
Introducing the Feynman parameterization $ xL^2+(1-x)(Q-L)^2 = [L-(1-x)Q]^2+x(1-x)M^2 $ and applying Eq.~\eqref{eq:Dimen_Regula_formula}, we obtain
\begin{align}
	I_{12} &= -\frac{1}{8\pi^2} e^{\gamma_E\epsilon} \bar\mu^{2\epsilon} \Gamma(\epsilon) \ma{Re} \int_0^1 \ud x\,[-M^2x(1-x)-i0]^{-\epsilon}\nonumber\\
	&=-\frac1{8\pi^2}
	\left[
	\frac1{\epsilon}
	+\ln\frac{\bar\mu^2}{M^2}+2
	\right]+ \ml O(\epsilon),
\end{align}
where we have used $\int_0^1dx\,x^{-\epsilon}(1-x)^{-\epsilon} = \frac{\Gamma(1-\epsilon)^2}{\Gamma(2-2\epsilon)}
=1+2\epsilon + \ml O(\epsilon^2)$.

For the tadpole term $I_g[1]$ in Eq.~\eqref{eq:virtual_vac_kernel}, we have
\begin{align}
	I_g[1] 	&= \int \mu^{2\epsilon} \frac{\ud^D K}{(2\pi)^D} (2\pi) \delta (K^2-m^2) \nonumber\\
	&=-\frac{m^2}{8\pi^2}
	\left(\frac{\bar\mu^2}{m^2}\right)^\epsilon
	\frac{e^{\gamma_E\epsilon}\Gamma(\epsilon)}{1-\epsilon}\nonumber\\
	&= -\frac{m^2}{8\pi^2} \left[
	\frac1{\epsilon} +\ln\frac{\bar\mu^2}{m^2}+1 \right]+ \ml O (\epsilon).
\end{align}
For the massless quark tadpole, we replace the integration variable by $L=P_1+K$ with $l= \abs{\vec l} = \abs{\vec p_1 + \vec k}$ and obtain 
\begin{align}
	I_q[1] =&\int \mu^{2\epsilon} \frac{\ud^D K }{(2\pi)^D} (2\pi)\,\delta((P_1+K)^2) \nonumber\\
	=&\frac{\mu^{2\epsilon}\Omega_d}{(2\pi)^d}
	\int_0^\infty dl\,l^{d-2},
\end{align}
where $\Omega_d=2\pi^{\frac d2}/\Gamma(\frac d2)$ is the solid angle in $d$ spatial dimensions and the radial integral is scaleless and vanishes in the dimensional regularization scheme.

We move on to handle the vacuum integral in Eq.~\eqref{eq:se_bubble_vacuum} from self-energy corrections. With the integration variable $K$ replaced by $L=P_1+K$, the denominator and numerator become $(L^2+i0)((P_1-L)^2 -m^2 + i0)$ and $2P_1\cdotp P_2 \, P_1\cdotp L - P_1^2 \, P_2\cdotp L$, respectively. First we consider the integral,
\begin{align} \label{integral_vacuum_se}
	\mu^{2\epsilon}
	\int\frac{d^DL}{(2\pi)^D}
	\frac{L^\mu}{(L^2+i0)[(P_1-L)^2-m^2+i0]} .
\end{align}
Introduce the Feynman parameterization 
\begin{align}
	\frac 1{(L^2+i0)[(P_1-L)^2-m^2+i0]} = \int_0^1\ud x\, \frac1{ \left[ (L-xP_1)^2-xm^2+x(1-x)P_1^2+i0 \right]^2}.
\end{align} 
After the shift $L\to L+xP_1$, the term odd in $L$ integrates to zero. Using Eq.~\eqref{eq:Dimen_Regula_formula}, Eq.~\eqref{integral_vacuum_se} is transformed to
\begin{align}
	&\frac{iP_1^\mu}{16\pi^2}
	(4\pi\mu^2)^\epsilon\Gamma(\epsilon)
	\int_0^1dx\,x
	\left[
	xm^2-x(1-x)P_1^2-i0
	\right]^{-\epsilon}.
\end{align}
The factors in the numerator then contract to yield $\left[ 2 P_1\cdotp P_2 P_{1\mu} - P_1^2 P_{2,\mu} \right] P_1^\mu = P_1^2\,  P_1\cdotp P_2$. Finally Eq.~\eqref{eq:se_bubble_vacuum} is reduced to
\begin{align} \label{eq:se_bubble_vac}
	-\frac{(1-\epsilon)^2}{16\pi^2} P_1^2\,  P_1\cdotp P_2 \left[ \frac{1}{\epsilon} + \ln \frac{\bar\mu^2}{m^2} + \frac{1}{2} - 2\int_0^1 \ud x \,x \ln\abs*{1-\frac{(1-x)P_1^2}{m^2}}+\ml O(\epsilon) \right].
\end{align} 
At fixed $m^2>0$ near $P_1^2=0$, $2\int_0^1dx\,x \ln\left(1-\frac{(1-x)P_1^2}{m^2}\right) = \ml O\left(\frac{P_1^2}{m^2}\right)$. Because Eq.~\eqref{eq:se_bubble_vac} contains an overall factor of $P_1^2$, this term first contributes at order $\ml O [(P_1^2)^2] $, leading to Eq.~\eqref{eq:se_bubble_vacuum_result}.

\bibliography{VirtualPhoton}
\end{document}